\documentclass[a4paper,fleqn]{cas-dc}
\usepackage[numbers,sort&compress]{natbib}
\usepackage{placeins}
\providecommand{\abstractlabel}[1]{{\fontsize{11}{13}\selectfont\itshape #1}\enspace}
\providecommand{\abstractgap}{\par\vspace{3pt}}

\providecommand{\abstractlabel}[1]{{\fontsize{10.5}{12}\selectfont\itshape #1}\hspace{0.6em}}
\providecommand{\abstractgap}{\par\vspace{3pt}\noindent}
\renewcommand{\abstractgap}{\par\vspace{3pt}\noindent}
\hypersetup{colorlinks=false,hidelinks}
\usepackage{needspace}
\renewcommand{\topfraction}{0.93}
\renewcommand{\bottomfraction}{0.85}
\renewcommand{\textfraction}{0.05}
\renewcommand{\floatpagefraction}{0.78}

\usepackage{bibunits}
\usepackage{longtable,tabularx}
\usepackage{capt-of}
\usepackage{fancyhdr}
\usepackage{iftex}
\hypersetup{unicode=true}
\expandafter\def\csname FigurePage-main-1.pdf\endcsname{1}
\expandafter\def\csname FigurePage-main-2.pdf\endcsname{2}
\expandafter\def\csname FigurePage-main-3.pdf\endcsname{3}
\expandafter\def\csname FigurePage-main-4.pdf\endcsname{4}
\expandafter\def\csname FigurePage-main-5.pdf\endcsname{5}
\expandafter\def\csname FigurePage-main-6.pdf\endcsname{6}
\expandafter\def\csname FigurePage-main-7.pdf\endcsname{7}
\expandafter\def\csname FigurePage-si-1.pdf\endcsname{8}
\expandafter\def\csname FigurePage-si-2.pdf\endcsname{9}
\expandafter\def\csname FigurePage-si-3.pdf\endcsname{10}
\expandafter\def\csname FigurePage-si-4.pdf\endcsname{11}
\expandafter\def\csname FigurePage-si-5.pdf\endcsname{12}
\expandafter\def\csname FigurePage-si-6.pdf\endcsname{13}
\expandafter\def\csname FigurePage-si-7.pdf\endcsname{14}
\expandafter\def\csname FigurePage-si-8.pdf\endcsname{15}
\expandafter\def\csname FigurePage-si-9.pdf\endcsname{16}
\expandafter\def\csname FigurePage-si-10.pdf\endcsname{17}
\expandafter\def\csname FigurePage-si-11.pdf\endcsname{18}
\expandafter\def\csname FigurePage-si-12.pdf\endcsname{19}
\expandafter\def\csname FigurePage-si-13.pdf\endcsname{20}
\expandafter\def\csname FigurePage-si-14.pdf\endcsname{21}
\expandafter\def\csname FigurePage-si-15.pdf\endcsname{22}
\expandafter\def\csname FigurePage-si-16.pdf\endcsname{23}
\expandafter\def\csname FigurePage-si-17.pdf\endcsname{24}
\expandafter\def\csname FigurePage-si-18.pdf\endcsname{25}
\expandafter\def\csname FigurePage-si-19.pdf\endcsname{26}
\expandafter\def\csname FigurePage-si-20.pdf\endcsname{27}
\expandafter\def\csname FigurePage-si-21.pdf\endcsname{28}
\expandafter\def\csname FigurePage-si-22.pdf\endcsname{29}
\expandafter\def\csname FigurePage-si-23.pdf\endcsname{30}
\expandafter\def\csname FigurePage-si-24.pdf\endcsname{31}
\newcommand{\MainGraphic}[2][]{\includegraphics[page=\csname FigurePage-main-#2\endcsname,#1]{figures.pdf}}
\newcommand{\SIGraphic}[2][]{\includegraphics[page=\csname FigurePage-si-#2\endcsname,#1]{figures.pdf}}

\newcounter{suppvideo}
\renewcommand{\thesuppvideo}{S\arabic{suppvideo}}
\newcommand{\SIvideo}[1]{%
  \refstepcounter{suppvideo}\label{#1}%
  \subsection*{Video \thesuppvideo}}
\newcommand{\Ca}{\mathit{Ca}}
\newcommand{\SIPi}{\mathit{\Pi}}
\newcommand{\SITheta}{\mathit{\Theta}}
\newcommand{\SIGamma}{\mathit{\Gamma}}

\newcommand{\Dh}{D_{\mathrm h}}
\newcommand{\Lb}{L_{\mathrm b}}
\newcommand{\Ub}{U_{\mathrm b}}
\newcommand{\Dend}{D_{\mathrm{end}}}
\newcommand{\Aenv}{A_{\mathrm{env}}}
\newcommand{\Weq}{W_{\mathrm{eq}}}
\newcommand{\dd}{\mathrm d}
\newcommand{\SIvec}[1]{\boldsymbol{#1}}
\newcommand{\SIfig}[3]{%
 \begin{figure}[htbp]\centering
 \SIGraphic[width=\linewidth,height=0.76\textheight,keepaspectratio]{#1}
 \caption{#2}\label{#3}\end{figure}}

\newcommand{\SItitle}{Interfacial detachment of adherent cancer cell layers
\texorpdfstring{\\}{ }by elongated bubbles in confined channels}
\newcommand{\SIauthors}{Shoto Sekiguchi\textsuperscript{a},
Yuta Kurashina\textsuperscript{a}, Kei Morikawa\textsuperscript{b},
Yoshiyuki Tagawa\textsuperscript{a,*}}
\newcommand{\SIshortauthors}{Sekiguchi et al.}

\newcommand{\SIaffiliations}{%
\textsuperscript{a}Department of Mechanical Systems Engineering,
Tokyo University of Agriculture and Technology,
2-24-16 Naka-cho, Koganei, Tokyo 184-8588, Japan.\par\medskip
\textsuperscript{b}Department of Respiratory Medicine,
St. Marianna University School of Medicine,
2-16-1 Sugao, Kawasaki, Kanagawa 216-8511, Japan.}
\newcommand{\SIcorresponding}{Yoshiyuki Tagawa,
\href{mailto:tagawayo@cc.tuat.ac.jp}{tagawayo@cc.tuat.ac.jp}}

\newcommand{\SIfigsmall}[3]{%
 \begin{figure}[htbp]\centering
 \SIGraphic[width=0.86\linewidth,height=0.68\textheight,keepaspectratio]{#1}
 \caption{#2}\label{#3}\end{figure}}

\ExplSyntaxOn
\cs_set:Npn \__first_footerline:
  {\group_begin:\small\sffamily\__short_authors: :~
   \rmfamily\itshape Preprint\group_end:}
\ExplSyntaxOff

\makeatletter
\newcommand{\StartSupplement}{%
  \clearpage
  \onecolumn
  \setlength{\paperheight}{297mm}%
  \setlength{\paperwidth}{210mm}%
  \ifPDFTeX\pdfpageheight=297mm\pdfpagewidth=210mm\fi
  \newgeometry{margin=25mm,headheight=14pt,headsep=8mm,footskip=12mm}%
  \setcounter{page}{1}%
  \setcounter{section}{0}\setcounter{subsection}{0}\setcounter{subsubsection}{0}%
  \setcounter{figure}{0}\setcounter{table}{0}\setcounter{equation}{0}%
  \setcounter{footnote}{0}\setcounter{suppvideo}{0}%
  \renewcommand{\thesection}{S\arabic{section}}%
  \renewcommand{\thesubsection}{\thesection.\arabic{subsection}}%
  \renewcommand{\thesubsubsection}{\thesubsection.\arabic{subsubsection}}%
  \renewcommand{\thefigure}{S\arabic{figure}}%
  \renewcommand{\thetable}{S\arabic{table}}%
  \renewcommand{\theequation}{S\arabic{equation}}%
  \renewcommand{\thepage}{S\arabic{page}}%
  \renewcommand{\theHsection}{SI.\arabic{section}}%
  \renewcommand{\theHsubsection}{SI.\arabic{section}.\arabic{subsection}}%
  \renewcommand{\theHsubsubsection}{SI.\arabic{section}.\arabic{subsection}.\arabic{subsubsection}}%
  \renewcommand{\theHfigure}{SI.\arabic{figure}}%
  \renewcommand{\theHtable}{SI.\arabic{table}}%
  \renewcommand{\theHequation}{SI.\arabic{equation}}%
  \renewcommand{\theHfootnote}{SI.\arabic{footnote}}%
  \renewcommand{\refname}{Supplementary references}%
  \renewcommand{\normalsize}{\@setfontsize\normalsize{10.95}{13.6}%
    \abovedisplayskip 11pt plus3pt minus6pt
    \abovedisplayshortskip 0pt plus3pt
    \belowdisplayshortskip 6.5pt plus3.5pt minus3pt
    \belowdisplayskip\abovedisplayskip}%
  \renewcommand{\small}{\@setfontsize\small{10}{12}}%
  \renewcommand{\footnotesize}{\@setfontsize\footnotesize{9}{11}}%
  \renewcommand{\large}{\@setfontsize\large{12}{14}}%
  \renewcommand{\Large}{\@setfontsize\Large{14.4}{18}}%
  \linespread{1.08}\normalsize
  \setlength{\parindent}{1em}\setlength{\parskip}{0.35em}%
  \pretocmd{\thebibliography}{\linespread{1}\selectfont\setlength{\parskip}{0pt}}{}{}%
  \renewcommand{\section}{\@startsection{section}{1}{\z@}%
    {-3.5ex plus -1ex minus -.2ex}{2.3ex plus .2ex}{\normalfont\Large\bfseries}}%
  \renewcommand{\subsection}{\@startsection{subsection}{2}{\z@}%
    {-3.25ex plus -1ex minus -.2ex}{1.5ex plus .2ex}{\normalfont\large\bfseries}}%
  \renewcommand{\subsubsection}{\@startsection{subsubsection}{3}{\z@}%
    {-3.25ex plus -1ex minus -.2ex}{1.5ex plus .2ex}{\normalfont\normalsize\bfseries}}%
  \renewcommand{\topfraction}{0.92}\renewcommand{\bottomfraction}{0.85}%
  \renewcommand{\textfraction}{0.06}\renewcommand{\floatpagefraction}{0.80}%
  \setcounter{topnumber}{3}\setcounter{totalnumber}{5}%
  \setlength{\@fptop}{0pt}\setlength{\@fpsep}{18pt}%
  \setlength{\@fpbot}{0pt plus 1fil}%
  \setlength{\tabcolsep}{7pt}\renewcommand{\arraystretch}{1.18}%
  \setcounter{tocdepth}{2}\setcounter{secnumdepth}{2}%
  \renewenvironment{figure}[1][tbp]{\@float{figure}[##1]}{\end@float}%
  \renewenvironment{table}[1][tbp]{\@float{table}[##1]}{\end@float}%
  \renewcommand{\figurename}{Figure}\renewcommand{\tablename}{Table}%
  \def\fnum@figure{\figurename~\thefigure}%
  \def\fnum@table{\tablename~\thetable}%
  \long\def\@makecaption##1##2{%
    \vskip\abovecaptionskip
    {\small\sbox\@tempboxa{\textbf{##1.} ##2}%
    \ifdim\wd\@tempboxa>\hsize
      \textbf{##1.} ##2\par
    \else\global\@minipagefalse\hb@xt@\hsize{\hfil\box\@tempboxa\hfil}\fi}%
    \vskip\belowcaptionskip}%
  \let\CombinedOriginalAddContentsLine\addcontentsline
  \renewcommand{\addcontentsline}[3]{%
    \ifstrequal{##1}{toc}{\CombinedOriginalAddContentsLine{stoc}{##2}{##3}}%
                         {\CombinedOriginalAddContentsLine{##1}{##2}{##3}}}%
  \renewcommand{\tableofcontents}{\section*{Contents}\@starttoc{stoc}}%
  \pagestyle{fancy}\fancyhf{}%
  \fancyhead[L]{\small Supplementary material}%
  \fancyhead[R]{\small\SIshortauthors}\fancyfoot[C]{\thepage}%
  \renewcommand{\headrulewidth}{0.3pt}\renewcommand{\footrulewidth}{0pt}%
  \fancypagestyle{plain}{\fancyhf{}\fancyfoot[C]{\thepage}\renewcommand{\headrulewidth}{0pt}}%
  \graphicspath{{figures/supplement/}}%
}
\makeatother

\begin{document}
\hypersetup{pdfauthor={Shoto Sekiguchi, Yuta Kurashina, Kei Morikawa, Yoshiyuki Tagawa},
  pdfsubject={Main manuscript and supplementary material}}
\renewcommand{\lastpage}{\pageref*{main-text-lastpage}}
\graphicspath{{figures/main/}}
\begin{bibunit}[elsarticle-num]

\let\WriteBookmarks\relax
\def\floatpagepagefraction{.8}
\def\textpagefraction{.1}
\shorttitle{Cell-layer detachment by elongated bubbles}
\shortauthors{Sekiguchi et al.}
\title[mode=title]{Interfacial detachment of adherent cancer cell layers by elongated bubbles in confined channels}
\author[1]{Shoto Sekiguchi}[orcid=0009-0003-7804-0379]
\credit{Conceptualization, Methodology, Software, Validation, Formal analysis, Investigation, Data curation, Visualization, Project administration, Funding acquisition, Writing -- original draft, Writing -- review \& editing}
\author[1]{Yuta Kurashina}
\credit{Resources, Writing -- review \& editing}
\author[2]{Kei Morikawa}
\credit{Conceptualization, Writing -- review \& editing}
\author[1]{Yoshiyuki Tagawa}[orcid=0000-0002-0049-1984]
\cormark[1]\ead{tagawayo@cc.tuat.ac.jp}
\ead[url]{https://sites.google.com/view/tagawalab}
\credit{Conceptualization, Supervision, Project administration, Funding acquisition, Writing -- review \& editing}
\affiliation[1]{organization={Department of Mechanical Systems Engineering, Tokyo University of Agriculture and Technology},addressline={2-24-16 Naka-cho},city={Koganei},statesep={},state={Tokyo},postcode={184-8588},country={Japan}}
\affiliation[2]{organization={Department of Respiratory Medicine, St. Marianna University School of Medicine},addressline={2-16-1 Sugao},city={Kawasaki},statesep={},state={Kanagawa},postcode={216-8511},country={Japan}}
\cortext[1]{Corresponding author}
\nonumnote{Abbreviations: BALF, bronchoalveolar lavage fluid; DMEM, Dulbecco's modified Eagle medium; EDTA, ethylenediaminetetraacetic acid; FBS, fetal bovine serum; PBS, phosphate-buffered saline; PDMS, polydimethylsiloxane; RMS, root mean square; SI, Supplementary Information. Main symbols: $t$, experimental time; $N$, bubble passage number; $U_{\mathrm{b}}$, bubble speed; $L_{\mathrm{b}}$, bubble length; $W,H,D_{\mathrm{h}}$, channel width, height, and hydraulic diameter; $\mu,\sigma,\rho$, liquid viscosity, surface tension, and density; $Ca,Bo$, capillary and Bond numbers; $\eta_N$, local detachment efficiency; $A_{\mathrm{env}},D_{\mathrm{end}},W_{\mathrm{eq}}$, main-region area, length, and equivalent width; $h$, spatial-bin width; $\lambda_{A,h}$, newly detached area per unit length; $Q$, quadratic contour residual; $D_g$, reference-relative contour difference; $\Delta A$, reference-to-detachment change in RMS shape difference; $\rho_Q$, Spearman rank correlation; $\mathit{\Pi}_N$, cumulative input index; $r=L_{\mathrm{b}}/D_{\mathrm{h}}$, relative bubble length; $a,c,m,p$, fitted exponents; $\mathit{\Pi}_{\mathrm{c}},C_D$, response-scale coefficients.}
\begin{abstract}[]
\abstractlabel{Hypothesis}Repeated passage of elongated bubbles over a mechanically coupled cell layer may produce a nonlinear detachment response as the spatial distribution of attached and detached regions evolves. Local detachment efficiency and the length of the main detached region may be described using a common index of bubble conditions and passage number but distinct response laws.\abstractgap
\abstractlabel{Experiments}Initially confluent A549 cell layers in square channels were subjected to repeated bubble passages. High-speed imaging and before--after image analysis characterized sheet detachment and rear-interface shape. Local and wide-field measurements quantified responses across bubble-speed, bubble-length, and channel-size series.\abstractgap
\abstractlabel{Findings}Cell layers detached as multicellular sheets and were trapped and transported near the rear interface. Reference-state comparisons and within-bubble spatial correlations showed an association between rear-interface contour changes and detachment. In the bubble-speed series, increasing capillary number reduced mean local efficiency after ten passages from approximately 58\% to 24\%. After ten passages, mean main-region area and length for approximately 3.3~mm bubbles were approximately 1.8--2.0 times those for 1.8~mm bubbles, with little change in equivalent width. Later passages yielded larger interval-averaged area and length increments per bubble, with area increases predominantly associated with streamwise extension. A cumulative index combining capillary number, relative bubble length, and passage number described mean local efficiency and mean main-region length through separate semi-empirical response laws. Delayed main-region formation in 2.0~mm channels revealed limits to this description. These results relate local interfacial interactions to the spatiotemporal development of collective cell-layer detachment.
\end{abstract}
\begin{highlights}
\item Elongated bubbles detach confluent cell layers as multicellular sheets
\item Rear-interface shape changes accompany spatially localized detachment
\item Longer bubbles mainly extend detached regions along the flow direction
\item Later passages yield larger interval-averaged detachment increments
\item A common cumulative input describes distinct local and wide-field responses
\end{highlights}
\maketitle

\Needspace{10\baselineskip}
\section{Introduction}
\label{sec:introduction}

Moving gas--liquid interfaces offer a means of removing material attached to channel walls, but detachment of a mechanically coupled cell layer involves more than the removal of independently adhered objects. Local failure changes the geometry of the remaining attachments and may alter the loading encountered by later interfaces. Resolving how these local events develop into extensive removal is therefore an interfacial-mechanics problem with relevance to cell recovery. For example, analyses of cells in bronchoalveolar lavage fluid (BALF) for lung-cancer diagnosis can be limited by the number of tumor cells recovered \citep{Morikawa2025,Lin2023,Zhang2024,Borm2025}. Non-enzymatic methods have also been investigated for recovering cultured cells because enzyme treatment can affect cell surfaces and the extracellular matrix \citep{Zheng2013,Patel2013,Kurashina2019}. In cell-sheet-based regenerative medicine, the morphology of the recovered layer matters alongside the recovery yield \citep{Matsuura2014,Imashiro2020}. Here, we focus on the mechanical and geometric responses of adherent-layer detachment that underlie such cell-recovery processes.

A dense adherent cell layer is not simply a collection of cells attached independently to a substrate. Rather, it is a mechanically coupled thin layer that transmits forces through cell--substrate adhesions, cell--cell junctions, the cytoskeleton, and the extracellular matrix. Cell adhesion is a dynamic process involving the force-dependent binding and unbinding of adhesion molecules, cytoskeletal reorganization, and signaling, rather than a static interaction characterized by a single adhesion force \citep{Evans2007}. Studies of cell sheets on curved substrates have shown that substrate curvature, cellular contractility, and adhesion strength affect the failure location. Local stress concentrations can then develop into collective detachment accompanied by large deformation \citep{Yamashita2016,Matsuzawa2023}. Under shear flow, adherent cells may also detach through partial peeling, depending on the states of the cytoskeleton and focal adhesions, rather than disappearing from the substrate in a single event \citep{Fuhrmann2014}. Detachment of a dense cell layer therefore cannot be described solely by whether the applied force exceeds the adhesion force of an individual cell. Instead, it must be considered as collective adhesive failure: local bond rupture changes the force transmission within the layer and the loading of the remaining attachments, potentially expanding the detached region.

Mechanical loading by flow provides one means of driving such adhesive failure. Studies using single-phase flows have characterized how cell--substrate adhesion and detachment depend on the wall shear stress and exposure duration \citep{Huber2018}. D\'ecav\'e et al.\ distinguished the threshold stress for detachment onset from the detachment rate above that threshold, and interpreted the dynamics as peeling involving the rupture of adhesive bonds \citep{Decave2002}. Rupprecht et al.\ likewise showed that the distribution of detachment thresholds within a cell population and the detachment rate after the threshold is reached characterize the responses of different cell types \citep{Rupprecht2012}. In bubble-containing flows, local and transient forces associated with bubble growth, collapse, departure, and gas--liquid interface motion become available in addition to steady hydrodynamic forces. Liquid jets, shock waves, and surrounding flows generated by oscillating or collapsing cavitation bubbles contribute to the removal of biological deposits \citep{Vyas2019}. Ohl et al.\ demonstrated circular regions of adherent HeLa-cell detachment produced by wall jets from cavitation bubbles collapsing near a surface \citep{Ohl2006}. Other studies have reported detachment of algae and adherent cells by flows around microbubbles growing and departing from substrates \citep{Vandereydt2025}, as well as recovery of adherent cancer cells using flow and bubbles in a rotating culture system \citep{CortesSanchez2023}. These studies illustrate detachment involving flows generated by bubble motion. 

When a gas--liquid interface contacts an attached object, capillary forces arising from surface tension can also drive detachment. Studies of particle and bacterial removal by moving gas--liquid interfaces have identified interface speed, surface tension, the number of bubble passages, deposit size and shape, and substrate wettability as factors affecting removal efficiency \citep{Noordmans1997,GomezSuarez1999a,GomezSuarez1999b,GomezSuarez2001a,GomezSuarez2001b}. At low interface speeds, drainage of the intervening liquid film may permit the formation of a three-phase contact line and the action of capillary forces. This mechanism has been examined through mechanical models based on film thickness and contact angle \citep{Kondjoyan2009}, studies of particle wettability and repeated passages \citep{Sharma2008,Aramrak2011}, and investigations of substrate wettability, surface topography, and interface travel direction in bacterial removal \citep{Kriegel2019}. Mechanical detachment by bubbles thus requires consideration of both bubble-induced local flows and film-dependent capillary action, in relation to bubble shape and the relative positions of the interface and attached objects.

The present study concerns elongated bubbles that are confined by a narrow channel cross-section and translate with a finite streamwise length. The front and rear menisci and the liquid film between the bubble and the wall generate distinct flow fields and mechanical effects. Conditions under which large velocity gradients in the intervening film produce higher wall shear stresses than those in single-phase flow have been reported \citep{Lochovsky2012}. For long bubbles moving through circular tubes, the volume of liquid left behind depends on the bubble speed, liquid viscosity, and surface tension \citep{Taylor1961}. When the capillary number is low and inertial effects are negligible, the flat-film thickness scales with the tube radius and the $2/3$ power of the capillary number, $Ca=\mu U_{\mathrm{b}}/\sigma$. A region of rapidly varying film thickness connects the dynamic meniscus at the bubble end to the flat film \citep{Bretherton1961}. In rectangular channels, substantial liquid remains in the corners in addition to the thin films over the flat walls, making the film thickness and flow non-uniform across the cross-section \citep{Wong1995a,Chen2015}. Studies of square and rectangular channels have shown transverse redistribution of the wall films, axial liquid transport through the corners, and local films within interfacial undulations near the rear meniscus that are thinner than those in the flat-film region \citep{Magnini2017a,Magnini2017b,Magnini2020,Magnini2022}. 

Whereas the wall imposes a no-slip condition, tangential stress at a clean gas--liquid interface is small. Flow in the flat film therefore cannot generally be treated as simple Couette flow. Nevertheless, transverse liquid redistribution and steep pressure and velocity variations near the front and rear menisci can localize the loading of attached objects. Interpreting detachment by finite-length bubbles requires distinguishing film flow and pressure loading after passage of the front interface, transverse drainage, and local film thinning and interface deformation near the rear. Bubble length $L_{\mathrm{b}}$ also sets the interval $L_{\mathrm{b}}/U_{\mathrm{b}}$ between arrival of the front and rear interfaces, thereby changing the time available for the film and cell layer to respond before the rear interface arrives.

Studies in which bubbles move over biological deposits in narrow channels help connect these film structures to detachment. Initial bacterial attachment is reversible, and attached bacteria may be removed by hydrodynamic shear or passage of a gas--liquid interface. With time, however, reorientation of cell-surface structures and an increasing number of attachment points can strengthen adhesion, followed by biofilm formation involving extracellular polymer production \citep{Carniello2018}. Khodaparast et al.\ repeatedly passed elongated bubbles through fibronectin-coated rectangular channels containing initially attached \textit{Staphylococcus aureus}. They showed substantial bacterial removal by three-phase contact lines formed after film rupture at low $Ca$, whereas a continuous film persisted at higher $Ca$ and removal decreased \citep{Khodaparast2017}. Liquid retained in the corners also produced a non-uniform bacterial distribution across the channel after bubble passage. Additional removal became small beyond a certain number of passages. In early \textit{Pseudomonas aeruginosa} biofilms, Jang et al.\ showed that moving contact lines formed by local film rupture collected bacteria and preferentially created cleared holes in regions containing less extracellular polymer \citep{Jang2017}. These findings indicate that the spatial distribution of adhesion conditions affects the locations of local detachment. 

Yamaguchi et al.\ repeatedly passed a semi-infinite bubble interface over dense pulmonary epithelial cell layers and distinguished declining barrier function while cell coverage was maintained from a subsequent loss of coverage. The response depended on the initial state of the layer \citep{Yamaguchi2022}. Together, these studies show that attachment state and layer structure affect the response to interface passage. However, differences in adhesion structure, bubble loading history, and measured outcomes mean that the reported removal trends alone do not establish how local detachment develops into extensive removal in the cell layers considered here.

The question addressed here is how localized sheet detachment by finite-length elongated bubbles develops into the formation and expansion of extensive detached regions under repeated passage. This requires relating local events during front- and rear-interface passage to changes in the arrangement of the remaining cell layer and isolated detachment regions, defined here as spatially separated detached areas within the local field of view. Beyond comparing the individual effects of speed, bubble length, and passage number, we ask how far the distinct responses measured locally and over a wider field can be described by a common input index.

We investigate the spatiotemporal development of detachment by repeatedly passing elongated bubbles over initially confluent A549 cell layers in square channels. High-speed imaging and before--after image analysis characterize sheet detachment and capture near the rear interface, and evaluate the spatial correspondence between contour changes and new detachment. We then quantify local detachment efficiency and the number of isolated detachment regions together with wide-field main-region area, length, and width across bubble-speed, bubble-length, and channel-size series, and compare increments during early and late passages. Finally, a common cumulative input calibrated from local detachment efficiency is applied to a separate response law for mean main-region length to examine the scope and limits of this semi-empirical description.

\Needspace{10\baselineskip}
\section{Materials and methods}\label{sec:methods}

\Needspace{6\baselineskip}
\subsection{Cell culture and preparation of cell-lined channels}

Human alveolar basal epithelial adenocarcinoma A549 cells (RCB0098, RIKEN BioResource Research Center, Tsukuba, Japan) were used as the adherent cells. The cells were provided by RIKEN BRC through the National BioResource Project of MEXT, Japan. The cells were cultured in Dulbecco's modified Eagle medium (DMEM; glucose 1.0~g/L; Gibco 11885-084; Thermo Fisher Scientific, Waltham, MA, USA) supplemented with 10\% fetal bovine serum (FBS; Netherlands origin, Cosmo Bio Co., Ltd., Tokyo, Japan) and 1\% penicillin--streptomycin solution (FUJIFILM Wako Pure Chemical Corp., Osaka, Japan). Cultures were maintained at 37~$^\circ$C, 5\% CO$_2$, and approximately 95\% humidity in a CO$_2$ incubator (MCO-170AICUV, PHC Corp., Tokyo, Japan). At 70--80\% confluence, the cells were washed with phosphate-buffered saline (PBS) and treated with 0.25\% trypsin--1~mmol/L ethylenediaminetetraacetic acid (EDTA) solution (FUJIFILM Wako Pure Chemical Corp.) for approximately 3~min in the CO$_2$ incubator. Serum-containing growth medium was then added to stop the trypsin treatment, and the cells were collected for passaging or channel seeding. Cells at passages 17--30 were used.

Channels were fabricated by bonding a polydimethylsiloxane (PDMS) component containing a rectangular groove to a flat glass substrate. The PDMS base and curing agent (SILPOT 184, Dow Toray Co., Ltd., Tokyo, Japan) were mixed at a mass ratio of 10:1 and poured into an acrylic mold with a raised rectangular rib defining the channel geometry. The mixture was then degassed using a vacuum pump (GLD-202BB, ULVAC KIKO Inc., Miyazaki, Japan). The PDMS was cured at 100~$^\circ$C for approximately 1~h and removed from the mold, yielding a component with a recessed rectangular channel groove. The PDMS component and a 1.0~mm-thick glass substrate (Kowa Glass, Japan) were plasma-treated (PIB-20, Vacuum Device Inc., Ibaraki, Japan) and brought into contact immediately afterward. The channel length was 40~mm. The reference channel had a square cross-section with width $W=1.0$~mm and height $H=1.0$~mm. Channels with $W=H=0.4$, 1.0, and 2.0~mm were used to examine the effect of channel size.

The glass substrate was coated with type I collagen before cell seeding. An acidic type I collagen solution (I-AC, 5~mg/mL, KOKEN Co., Ltd., Tokyo, Japan) was diluted 10-fold with sterile 1~mmol/L HCl (FUJIFILM Wako Pure Chemical Corp.) to a final concentration of 0.5~mg/mL. Dilution was performed under ice-cooled conditions. The channel was filled with the collagen solution and left in the CO$_2$ incubator for 1~h, then washed several times with PBS (pH 7.4).

For seeding into the channels, the collected cells were centrifuged at 1000~rpm for 3~min and resuspended in fresh growth medium. Viable cells were counted using trypan blue (FUJIFILM Wako Pure Chemical Corp.) staining and a hemocytometer. Cell suspensions were prepared at concentrations of $7.0\times10^{5}$, $2.8\times10^{5}$, and $1.4\times10^{5}$~cells/mL for channels with heights of 0.4, 1.0, and 2.0~mm, respectively, and introduced into the corresponding channels. Adjusting the suspension concentration inversely with channel height provided approximately the same number of seeded cells per unit glass-bottom area, $2.8\times10^{4}$~cells/cm$^2$. The seeded channel was left in the CO$_2$ incubator for approximately 4~h to promote initial attachment. The channel was then placed in a culture vessel filled with medium and cultured for approximately 48~h including the initial attachment period. Before the experiment, phase-contrast microscopy was used to confirm that the adherent cell layer had reached confluence and covered the channel bottom.

Each trial consisted of repeated passages of bubbles under the same condition through one cell-lined channel. Channels awaiting experiments were kept in culture medium in the CO$_2$ incubator until immediately before their respective experiments. Experiments within each series were performed consecutively, and all trials were generally completed within 18~h of starting the experiment on the first channel.

\Needspace{6\baselineskip}
\subsection{Experimental setup and conditions}\label{sec:conditions}

\begin{figure*}[pos=!htbp]
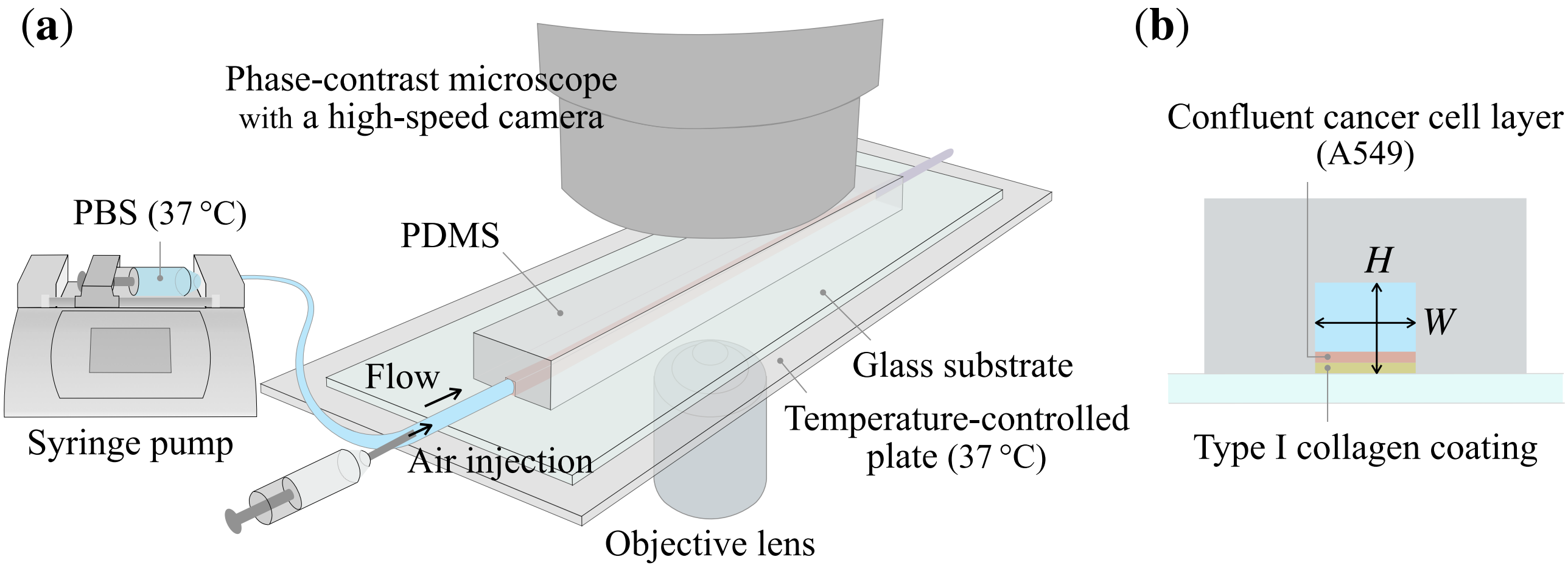

\centering\MainGraphic[width=.98\linewidth,height=.65\textheight,keepaspectratio]{1.pdf}
\caption{Experimental apparatus and cell-lined channel. (a) Liquid supply, upstream air injection to generate finite-length bubbles, and high-speed phase-contrast imaging. (b) Schematic cross-section of a square channel with a type I collagen-coated glass bottom and an initially confluent A549 cell layer.}
\label{Fig1}
\end{figure*}

The experimental apparatus comprised a cell-lined channel, a liquid supply system, a bubble generator, temperature control, and an imaging system (Fig.~\ref{Fig1}). The channel was mounted horizontally on an inverted phase-contrast microscope (ECLIPSE Ti2-E, Nikon Corp., Tokyo, Japan), with a microscope temperature-control plate (TPi-TCSX, Tokai Hit Co., Ltd., Shizuoka, Japan) set to 37~$^\circ$C. The working fluid was phosphate-buffered saline without Ca$^{2+}$ or Mg$^{2+}$ (PBS$^{-/-}$; Smart Buffer PBS, 09-2051-100, TOHO, Japan). PBS was prepared by dissolving one tablet in 100~mL of purified water, followed by sterilization. The same PBS was used for washing during culture procedures and for the detachment experiments. In both cases, it was prewarmed to 37~$^\circ$C before use. Immediately before each experiment, the growth medium in the channel was replaced with PBS using a syringe pump (PHD ULTRA, Harvard Apparatus). The first bubble was passed within a few minutes after the exchange, and the same pump supplied PBS during bubble passage. The order of experimental conditions was randomized, and the elapsed time from PBS exchange to completion of the prescribed bubble passages was matched across conditions. Ohnuma et al.\ showed that Mg$^{2+}$ concentration affected cell--fibronectin adhesion, whereas Ca$^{2+}$ concentration affected cell--cell adhesion, in human pluripotent stem cells cultured on fibronectin-coated surfaces \citep{Ohnuma2014}. Such differences in adhesion state may affect both detachment from the substrate and the extent to which cells remain connected during detachment. Here, the presence of divalent cations was not varied independently. PBS$^{-/-}$ was used in all detachment experiments to evaluate cell-layer detachment as a function of bubble conditions.

Elongated bubbles were generated by injecting air into the tubing upstream of the channel. The PBS$^{-/-}$ supply was temporarily stopped, an air segment of the prescribed length was introduced using an air syringe connected to the tubing, and the PBS$^{-/-}$ supply was restarted. The inner diameter of the air-injection tubing was the same across experiments. The injected air volume was adjusted through the length of the air segment in the tubing. For the bubble-length experiments, this segment length was varied to adjust the bubble length within the channel. As the injected air moved through the tubing and channel, confinement by the channel cross-section produced a finite-length elongated bubble with a front interface, a body, and a rear interface. The distance along the flow path from the air-injection point to the high-speed imaging location was approximately 200~mm. This location was approximately 6~mm downstream of the tip of the nozzle inserted into the channel. For repeated passages, the next bubble was generated after the preceding bubble had passed the observation region. This procedure was repeated until the prescribed passage number $N$ was reached.

The cell layer and bubble interfaces during passage were recorded using the phase-contrast microscope equipped with a high-speed camera (Phantom VEO-E310L, NOBBYTECH Ltd., Tokyo, Japan). Local interfacial dynamics were observed at 10,000~fps with image dimensions of 640$\times$480~pixels. A 10$\times$ objective was used for the 0.4~mm channels, and a 4$\times$ objective was used for the 1.0 and 2.0~mm channels. For the bubble-speed and bubble-length series in 1.0~mm channels, calibration against the internal channel width gave a pixel size of approximately 4.88~\textmu{}m/pixel (205~pixels/mm). The high-speed image sequences were used to compare interface passage with the temporal response of the cell layer. The Scan Large Image function in NIS-Elements AR (Nikon Corp.) was used to evaluate the streamwise distribution of detached regions after bubble passage. A field extending from the upstream to the downstream part of the channel was specified, and still images were acquired at successive positions using the motorized stage. Overlapping regions in neighboring images were aligned using Image Registration and stitched using Blending to produce a wide-field image. The bubble-free control is described in Section S1.2 of the Supplementary Information (SI).
% The 4.88 um/pixel calibration applies to Exp1/Exp2, not all channel sizes or wide-field images.

Bubble speed $U_{\mathrm{b}}$ was determined from the change in interface position over time in the images. Bubble length $L_{\mathrm{b}}$ was defined as the streamwise distance between the leading tip of the front interface and the trailing end of the rear interface at the same instant. When both interfaces were visible simultaneously, their separation was measured directly. When they did not fit within the field of view, the length was estimated from the position--time relationships of the front and rear interfaces. The hydraulic diameter and hydraulic radius of a rectangular channel were defined as $D_{\mathrm{h}}=2WH/(W+H)$ and $R_{\mathrm{h}}=D_{\mathrm{h}}/4$, respectively. For the square channels used here, $D_{\mathrm{h}}=W=H$. Representative liquid properties of viscosity $\mu=1.00$~mPa\,s, surface tension $\sigma=71.2$~mN/m, and density $\rho=1005$~kg/m$^3$ were used to calculate the dimensionless groups. The condition comparisons and scaling analysis below use the representative speeds and lengths in Table~\ref{tab:conditions}.

\begin{table*}[pos=htbp]
\caption{Representative experimental conditions and numbers of independent channels. Each row represents one condition. The sample size $n$ denotes the number of channels, not bubbles or images.}
\label{tab:conditions}
\centering\small
\begin{tabular}{lrrrrr}
\toprule
Series & $D_{\mathrm{h}}$ [mm] & $U_{\mathrm{b}}$ [mm/s] & $L_{\mathrm{b}}$ [mm] & $Ca$ & $n$\\
\midrule
Bubble speed & 1.0 & 4 & 1.9 & $5.6\times10^{-5}$ & 6\\
     & 1.0 & 28 & 1.9 & $3.9\times10^{-4}$ & 6\\
     & 1.0 & 51 & 1.9 & $7.2\times10^{-4}$ & 6\\
     & 1.0 & 63 & 1.9 & $8.8\times10^{-4}$ & 6\\
Bubble length & 1.0 & 3 & 1.8 & $4.2\times10^{-5}$ & 5\\
     & 1.0 & 3 & 3.3 & $4.2\times10^{-5}$ & 5\\
     & 1.0 & 48 & 1.8 & $6.7\times10^{-4}$ & 5\\
     & 1.0 & 48 & 3.3 & $6.7\times10^{-4}$ & 5\\
Channel size & 0.4 & 75 & 0.8 & $1.1\times10^{-3}$ & 6\\
     & 1.0 & 75 & 1.7 & $1.1\times10^{-3}$ & 6\\
     & 2.0 & 75 & 3.9 & $1.1\times10^{-3}$ & 6\\
\bottomrule
\end{tabular}
\end{table*}

The effect of bubble speed was evaluated at $D_{\mathrm{h}}=1.0$~mm and $L_{\mathrm{b}}\simeq1.9$~mm using four representative bubble speeds: $U_{\mathrm{b}}=4$, 28, 51, and 63~mm/s. Six channels were used for each condition, with 10 bubbles passed through each channel. The effect of representative bubble length was evaluated in $D_{\mathrm{h}}=1.0$~mm channels using four conditions combining $L_{\mathrm{b}}\simeq1.8$ and 3.3~mm with $U_{\mathrm{b}}\simeq3$ and 48~mm/s. Five channels were used for each condition, again with 10 bubble passages per channel.

The effect of channel size was evaluated using square channels with $D_{\mathrm{h}}=0.4$, 1.0, and 2.0~mm. At a representative speed of $U_{\mathrm{b}}\simeq75$~mm/s, the representative lengths at each channel size were $L_{\mathrm{b}}\simeq0.8$, 1.7, and 3.9~mm. The corresponding values of $L_{\mathrm{b}}/D_{\mathrm{h}}$ were 2.0, 1.7, and 1.95, providing approximately comparable bubble lengths relative to channel size. Six channels were used for each condition. The bubble-speed, bubble-length, and channel-size series comprised 24, 20, and 18 independent channels, respectively (62 channels in total). These series are labeled \textit{Ca} series, Length series, and Size series, respectively, in the figures. Wide-field measurements were compared at $N=0$, 5, and 10. The 2.0~mm channels were also evaluated at $N=15$, but early--late comparisons used the common range $N=0$--10 for all series.

\FloatBarrier
\Needspace{6\baselineskip}
\subsection{Quantification of detachment and spatial evolution}\label{sec:measurements}

The relationship between the rear interface and detachment was examined from the projected interface contour and cell-edge motion in the high-speed images. Persistent cell separation and displacement were distinguished from transient deformation and changes in brightness or focus. For 24 channels in the bubble-speed series and 20 in the bubble-length series, rear-interface shapes in reference intervals without new detachment were compared with those during bubble passages within the intervals of maximum increase in detachment efficiency (Fig.~\ref{Fig3}(c)). The intensity boundary between the dark band of the rear interface and the bright region inside the bubble was tracked and evaluated in coordinates corrected for wall inclination. The spatial calibration was 205~pixel/mm, and the evaluation range extended $\pm35$~pixels from the transverse center (0.341~mm, 71 points). Translation was corrected by subtracting the transverse mean position of each contour. The root-mean-square (RMS) shape difference relative to a common reference contour was calculated for the reference state, $A_{\mathrm{ref}}$, and during ongoing detachment, $A_{\mathrm{det}}$. Their difference, $\Delta A=A_{\mathrm{det}}-A_{\mathrm{ref}}$, was used as an index of the shape change within the same channel. Variation within the reference state was retained as $A_{\mathrm{ref}}$, rather than fixed at zero. Contour extraction and shape comparison with the reference interval are described in SI Section S2.1.

For spatial correspondence analysis, one bubble passage per channel was selected by referring to the detachment-efficiency trajectory and video, so that both the newly detached region and rear-interface contours could be evaluated. To evaluate spatial correspondence within the same bubble, a new-detachment mask $M_{\mathrm{new}}(x,y)$ was constructed from cell images before and after passage and checked against the original images to distinguish near-wall noise, residual cells, and unobservable regions. The measurable streamwise range was divided into 13 equal-width bins. For a range $[x_{\mathrm{obs,min}},x_{\mathrm{obs,max}}]$, the width was $h=(x_{\mathrm{obs,max}}-x_{\mathrm{obs,min}})/13$. The bin centers were $x_k=x_{\mathrm{obs,min}}+(k-1/2)h$, with $k=1,\ldots,13$. The newly detached area in each bin was divided by $h$ to obtain $\lambda_{A,h}$. The contour metric was the quadratic residual $Q(t)$, defined as the RMS deviation of the current contour $x_{\mathrm{c}}(y_j,t)$ from its least-squares quadratic fit $\widehat{x}_2(y_j,t)$:
\begingroup\color{black}
\begin{equation}
\begin{aligned}
\lambda_{A,h}(x_k)&=\frac{1}{h}\int_{x_k-h/2}^{x_k+h/2}\int_{\mathit{\Omega}_y(x)} M_{\mathrm{new}}(x,y)\,\mathrm{d}y\,\mathrm{d}x,
\\[4pt]
Q(t)&=\left[\frac{1}{71}\sum_{j=1}^{71}\{x_{\mathrm{c}}(y_j,t)-\widehat{x}_2(y_j,t)\}^2\right]^{1/2}.
\label{eq:spatial_shape}
\end{aligned}
\end{equation}
\endgroup
Here, $\mathit{\Omega}_y(x)$ is the transverse evaluation range excluding the near-wall regions. The units of $\lambda_{A,h}$ are mm, whereas $Q$ is displayed in \textmu{}m. The metric $Q$ represents contour components that depart from translation, tilt, and quadratic curvature, rather than total deformation or force. Each contour was assigned to the bin corresponding to its streamwise position. The Spearman rank correlation $\rho_Q$ between the median $Q$ within each bin and $\lambda_{A,h}$ was then calculated for each channel. Ties were assigned average ranks. Correlations were calculated when at least five bins contained finite pairs and neither distribution was constant. In Fig.~\ref{Fig3}(b), the red line represents the before--after detachment distribution integrated over the full observable width, whereas the blue line shows a metric of the projected contour in the central region. Their comparison therefore evaluates correspondence along the flow direction, not an instantaneous detachment rate or detachment timing. A supplementary metric $D_g$ quantifies differences from a reference contour drawn from an interval without new detachment in the same channel. References were checked against the images, and correlations for both $Q$ and $D_g$ were obtained for all 44 channels (24 bubble-speed-series and 20 bubble-length-series channels). Spatial correspondence analysis and sensitivity to the evaluation settings are described in SI Sections S2.2--S2.3. The denser contour overlay used for display is separate from the 13-bin quantitative analysis: it contains measured contours sampled along the bubble trajectory.

Detachment was separately quantified within a local observation region and within the main detachment region extending along the channel. For the local images, adherent-cell regions were binarized by reference to the phase-contrast images, with adjustment of the threshold and analysis boundaries to exclude the channel walls. The local analysis region for the bubble-speed and bubble-length series measured 635~pixels in the streamwise direction and 190~pixels in the transverse direction (3098~\textmu{}m$\times$927~\textmu{}m). Letting $A_{\mathrm{adh},0}$ denote the initial adherent area and $A_{\mathrm{adh},N}$ the adherent area after $N$ bubbles, the local detachment efficiency is defined as
\begin{equation}
\eta_N=100\frac{A_{\mathrm{adh},0}-A_{\mathrm{adh},N}}{A_{\mathrm{adh},0}}.
\label{eq:eta_definition}
\end{equation}
The efficiency $\eta_N$ is given as a percentage. When expressed as a dimensionless quantity between 0 and 1, the efficiency is written as $\widehat{\eta}_N=\eta_N/100$. The increase in efficiency over a two-bubble interval, $\Delta\eta_{N\to N+2}=\eta_{N+2}-\eta_N$, was expressed in percentage points. The conditional detachment fraction relative to the adherent area remaining at the start of that interval is defined as
\begin{equation}
\Delta r_{N\to N+2}=100\frac{\eta_{N+2}-\eta_N}{100-\eta_N}.
\label{eq:delta_r}
\end{equation}

The number of isolated detachment regions is denoted by $n_{\mathrm{sec}}$. Detection of these regions and normalization of their number are described in SI Section S4.1.

For the wide-field images, the $x$-axis was aligned with the flow direction. The main detachment region extending continuously from upstream was distinguished from isolated detachment regions. Let $M(x,y)\in\{0,1\}$ denote its binary mask and $S_{\mathrm{p}}$ [pixel/mm] the spatial calibration factor. The main detachment area is defined as $A_{\mathrm{env}}=\sum_{x,y}M(x,y)/S_{\mathrm{p}}^2$. With $x_{\min}$ and $x_{\max}$ denoting the integer indices of the most upstream and downstream pixel columns of the region, respectively, its streamwise length and equivalent width are defined as
\begin{equation}
\begin{aligned}
D_{\mathrm{end}}&=\frac{x_{\max}-x_{\min}+1}{S_{\mathrm{p}}},\\[4pt]
W_{\mathrm{eq}}&=\frac{A_{\mathrm{env}}}{D_{\mathrm{end}}},\qquad
A_{\mathrm{env}}=D_{\mathrm{end}}W_{\mathrm{eq}}.
\label{eq:area_length_width_identity}
\end{aligned}
\end{equation}
Hereafter, $D_{\mathrm{end}}$ is referred to as the detachment length. It is the full span from the most upstream to the most downstream end of the main region, not the distance from a fixed origin to the downstream front. If no main region had formed, its area and length were assigned values of zero and included in the averages. In contrast, $W_{\mathrm{eq}}$ was undefined when $D_{\mathrm{end}}=0$ and was not assigned a value of zero. The main detachment area excludes isolated detachment regions and is therefore distinct from the total detached area. The wide-field observation region also differs from that used for local efficiency.

The local width was obtained from the number of detached pixels at each $x$ as $w_{\mathrm{det}}(x)=\sum_yM(x,y)/S_{\mathrm{p}}$. To compare shapes, position and width were normalized as $\xi=(x-x_{\min})/(x_{\max}-x_{\min})$ and $\omega(\xi)=w_{\mathrm{det}}(x)/W$, respectively. Each channel's profile was interpolated onto common $\xi$ coordinates before calculating the mean and standard deviation. Width profiles were aggregated only for channels in which a main region could be defined. Scalar comparisons across channel sizes used $A_{\mathrm{env}}/D_{\mathrm{h}}^2$ and $D_{\mathrm{end}}/D_{\mathrm{h}}$. Because position normalization removes differences in absolute length, width profiles were evaluated together with area and length.

To compare early and late passages, the interval-averaged increments were calculated for $X=A_{\mathrm{env}}$ or $D_{\mathrm{end}}$ as
\begin{equation}
g_{X,\mathrm{early}}=\frac{X_5-X_0}{5},\qquad
g_{X,\mathrm{late}}=\frac{X_{10}-X_5}{5}.
\label{eq:increments}
\end{equation}
Each quantity represents the mean increment over a five-bubble interval, rather than the instantaneous amount detached by an individual bubble. The main-region measure before bubble passage was set to $X_0=0$. Early and late values were paired within each channel; zero measurements were not excluded as missing values. The area-increment decomposition and channel inclusion criteria are described in SI Section S5.

\Needspace{6\baselineskip}
\subsection{Statistical analysis}\label{sec:analysis}

Unless otherwise stated, results are presented as the mean $\pm$ standard deviation across channels. The experimental unit was a single channel. Different values of $N$, time points, and images from the same channel were not counted as independent samples. No between-condition hypothesis tests were performed. Trends were described using means, variability, and paired increments. The bubble-speed and bubble-length series in 1.0~mm channels were used to estimate the scaling coefficients; the channel-size series was used to examine the range of applicability. Mean lengths for each condition included channels with zero measurements. A power law was fitted to the points with positive mean length. Points for which all channels had zero length were not included in the fit in logarithmic space. Model construction, estimation, and evaluation are described in SI Sections S6--S8.

Image quantification, numerical calculations, and figure preparation were performed in MATLAB (R2025b, MathWorks, Natick, MA, USA).
ChatGPT (OpenAI) was used to assist in developing and reviewing the analysis code. The authors verified the code and the calculated results.

\Needspace{10\baselineskip}
\section{Results and discussion}\label{sec:results_discussion}
\Needspace{6\baselineskip}
\subsection{Collective detachment and transport of cell layers by elongated bubbles}\label{sec:collective_detachment}

\begin{figure*}[pos=!htbp]
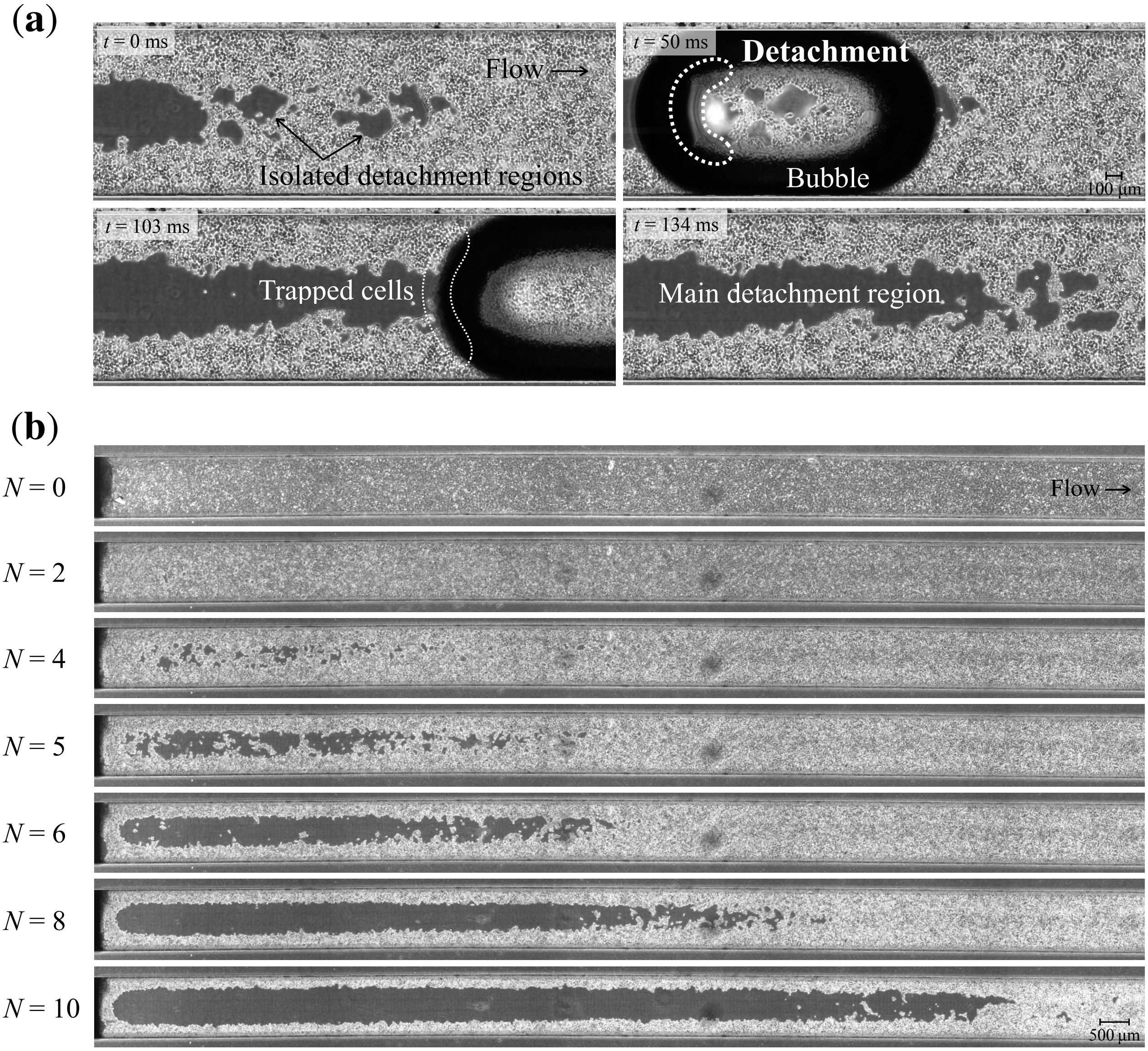

\centering\MainGraphic[width=.96\linewidth,height=.69\textheight,keepaspectratio]{2.pdf}
\caption{Detachment and wide-field propagation of an initially confluent cell layer under finite-length bubble passage. (a) Phase-contrast images before, during, and after passage of the same bubble. The panels run from upper left to upper right, then lower left to lower right. In (a) and Video S1, $t=0$ is the first recorded frame in which the leading tip of the front interface enters the left edge of the displayed field of view. Arrows indicate isolated detachment regions present before passage. The white dashed outlines indicate the detachment site at 50~ms and trapped cells at 103~ms. After passage, the main detachment region connected to the upstream side has expanded. (b) Wide-field images after repeated passages. From top to bottom, the cumulative bubble passage numbers are $N=0,2,4,5,6,8,10$. Flow is from left to right in both panels. Panels (a) and (b) show examples of a local time sequence and wide-field propagation obtained in different channels. Scale bars: (a) 100~\textmu{}m; (b) 500~\textmu{}m.}
\label{Fig2}
\end{figure*}

When elongated bubbles passed over the A549 cell layer, the layer detached from the substrate while retaining a multicellular sheet structure (Fig.~\ref{Fig2}(a)). In this example, a detachment region connected to the upstream side and isolated detachment regions were already present before the target bubble arrived. The cell layer detached during passage of the rear interface. Detached cells were then transported downstream while trapped near the rear interface. After passage, expansion and coalescence of the existing regions had extended the main detachment region in the flow direction. Video S1 shows the same recording as Fig.~\ref{Fig2}(a). These observations show that passage of a finite-length bubble can successively detach a cell layer from the substrate and transport the detached material. No detachment was observed in the bubble-free liquid-flow control within the tested conditions and observation region (SI Section S1.2). This control supports the importance of loading associated with bubble passage but does not distinguish capillary forces from local hydrodynamic forces.

Wide-field images acquired after bubble passage showed that the main detachment region connected to the upstream side extended in the flow direction as the passage number $N$ increased (Fig.~\ref{Fig2}(b)). In this example, the small detachment regions visible at $N=4$ subsequently expanded and coalesced, and a continuous main region was clear from $N=6$ onward. The boundaries of both local regions and the main region were irregular. Cells also remained locally within the expanded region. Detachment by repeated bubbles therefore did not consist of uniform area removal by each bubble. Instead, local detachment events overlapped with expansion of existing regions. The following sections distinguish changes in the attached area within a local field of view from growth of the main detachment region connected to the upstream side.

The sheet-like morphology is consistent with a contribution of cell-layer cohesion to the response to external loading. Collective adhesion failure in cell sheets has been reported under geometric confinement or local stress concentration within the layer \citep{Yamashita2016,Matsuzawa2023}. Cohesive biofilms can also be detached as intact structures by a gas--liquid interface \citep{Yan2018}. Those systems differ from the present experiments in their loading conditions and biological structure. Nevertheless, transmission of a local load through connections within the layer offers an explanation for detachment as a sheet rather than as individual cells. Here, we focus on the near-interface behavior associated with collective detachment and on changes in region shape during repeated passages.

\FloatBarrier
\Needspace{6\baselineskip}
\subsection{Association between cell detachment and the bubble rear interface}\label{sec:interfacial_mechanism}\label{sec:rear_interface}

\begin{figure*}[pos=!htbp]
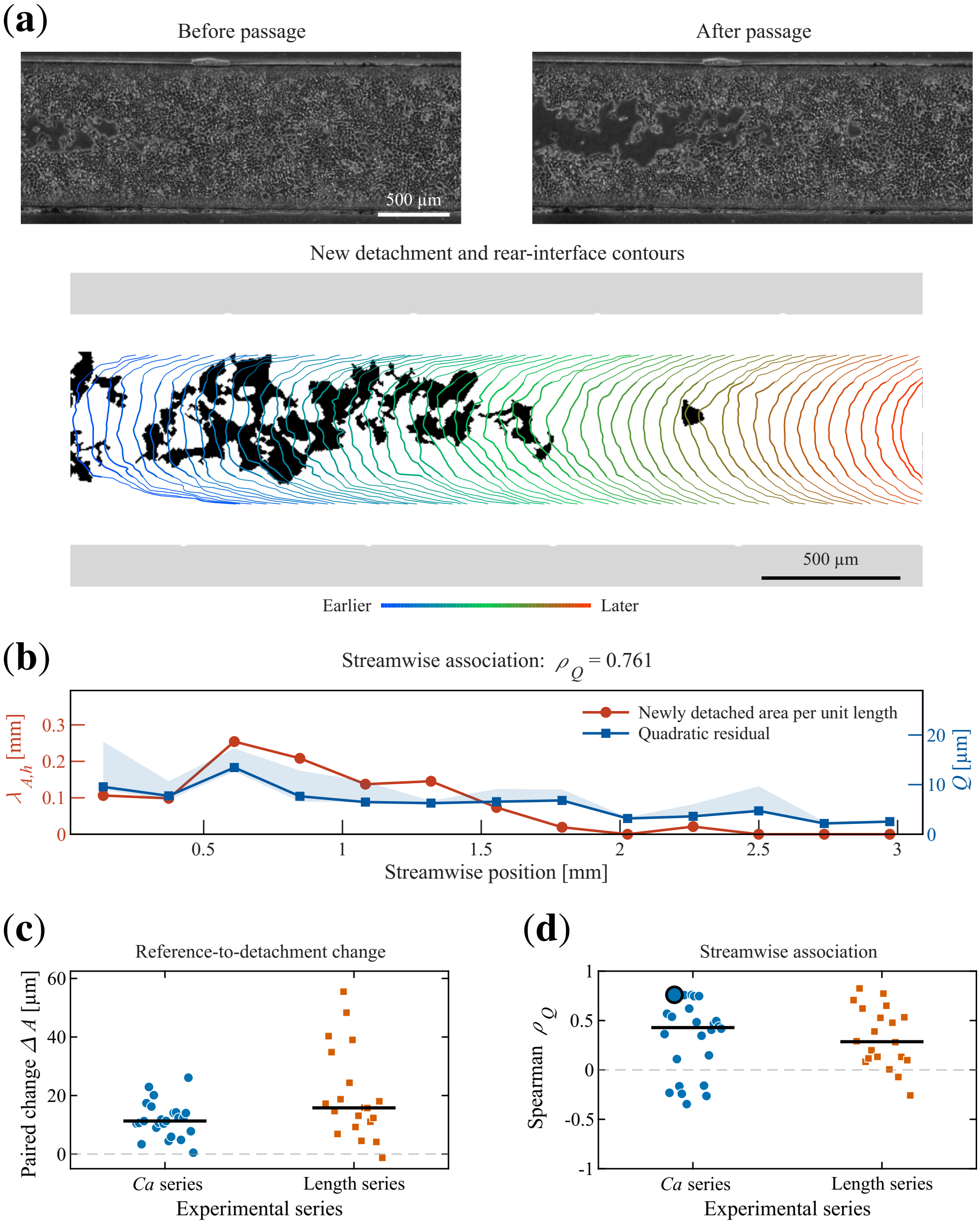

\centering\MainGraphic[width=.98\linewidth,height=.69\textheight,keepaspectratio]{3.pdf}
\caption{Relationship between cell detachment and rear-interface shape. (a) Representative example of detachment-associated rear-interface deformation: cell images before and after passage of the same bubble, and rear-interface contours overlaid on the newly detached regions (black). The 55 measured contours are the same display set used in Video S2; color progresses from blue through green to red along the passage. Thin lines retain the available upper and lower portions of the contours, and thick segments indicate the central 71-point region used for shape evaluation. Scale bars in the images and contour overlay: 500~\textmu{}m. Flow is from left to right, and the streamwise coordinate is corrected for wall inclination. Gray regions indicate areas excluded from the analysis. (b) Streamwise distributions of newly detached area per unit length $\lambda_{A,h}$ (red, left axis) and the quadratic residual $Q$ (blue, right axis). The expanded range in this example is $x=0.02$--3.09~mm, divided into 13 intervals of width $h\simeq0.236$~mm; $Q$ is the median within each interval. The blue band spans values obtained with contour-extraction thresholds of 80, 100, and 120; the band is not a confidence interval. The overlay in (a) and the profiles in (b) use the same corrected coordinates and horizontal extent. (c) Change in RMS shape difference from the reference state to ongoing detachment, $\Delta A=A_{\mathrm{det}}-A_{\mathrm{ref}}$. (d) Spearman rank correlation $\rho_Q$ between the spatial distributions within each channel. Each point in (c, d) represents one channel; black horizontal lines indicate medians. The bubble-speed and bubble-length series contain $n=24$ and $n=20$ channels, respectively. The highlighted point with a black outline in (d) is the existing point for the channel shown in (a, b), not an additional sample. The sign of the correlation indicates whether the profiles tend to vary in the same or opposite directions.}
\label{Fig3}
\end{figure*}

Fig.~\ref{Fig3}(a, b) shows an example of the spatial correspondence between local detachment and rear-interface deformation; Video S2 shows the same recording. Contours recorded during a bubble passage were overlaid on the regions newly detached between images acquired before and after that same passage. The contour deformed near the upstream detachment region, relaxed farther downstream, and deformed again near a smaller downstream detachment patch before relaxing once more. Comparison of the newly detached area per unit length $\lambda_{A,h}$ and the quadratic residual $Q$ at matched streamwise coordinates showed larger $Q$ near locations with greater local detachment. The Spearman rank correlation coefficient was $\rho_Q=0.761$ (Fig.~\ref{Fig3}(b)). The distribution of correlations across all channels is shown in Fig.~\ref{Fig3}(d).

Beyond this representative example, rear-interface shapes were compared within each channel between a reference interval without new detachment and ongoing detachment. The resulting changes in shape difference, $\Delta A$, were predominantly positive. The medians were 11.3~\textmu{}m for the bubble-speed series and 15.8~\textmu{}m for the bubble-length series (Fig.~\ref{Fig3}(c)). Across 44 channels, the within-bubble correlations between $\lambda_{A,h}$ and $Q$ included both positive and negative values, with an overall median of 0.398 (Fig.~\ref{Fig3}(d)). The state comparison indicates an increase in shape difference from the reference during the detachment events analyzed, whereas the spatial comparison indicates a tendency for the streamwise distributions of new detachment and local contour variation to correspond. Supplementary evaluation using reference contours is presented in SI Sections S2.2--S2.3. After accounting for experimental condition and rear-interface speed, longer bubbles remained associated with a larger RMS shape difference $A_{\mathrm{det}}$ relative to the reference contour, whereas the association with speed weakened substantially (SI Section S2.4). This association does not establish an independent causal effect of either operating variable.

These shape comparisons support an interpretation of the interface deformation as a transient response to mechanical interaction with the cell layer. In some time sequences, an indentation developed after the cell edge had moved. The maximum deformation therefore cannot itself be regarded as the cause of detachment onset. Moreover, spatial correlations based on pre- and post-passage detachment images establish neither coincidence of detachment and deformation times nor the direction of causality. We therefore assess near-rear-interface interaction by distinguishing the evidence provided by state differences, spatial distributions, and time-resolved images.

The liquid-film structure near the rear interface is important when considering this interaction. At the rear of a finite-length bubble, the transition from a flat film to a meniscus produces local variations in film thickness \citep{Bretherton1961,Magnini2017a,Magnini2017b}. Analyses of particles have shown that local thinning can permit interfacial contact and capillary forces that cannot be predicted from the flat-film thickness alone \citep{Magnini2017a}. An association between rear-interface passage and bacterial detachment has also been reported in confined channels \citep{Khodaparast2017}. However, attachment to an interface depends on wettability. Close proximity therefore does not necessarily imply contact \citep{Omota2006b,Kriegel2019}. Capture of the cell sheets by the interface in the present experiments shows that sustained interaction between the detached cell layer and the interface was possible.

If the interface contacts and holds a cell edge, a force arising from surface tension could be transmitted to the remaining substrate attachments and advance adhesion failure from that edge. Such a process would require sequential release of the remaining attachments, rather than simultaneous failure of adhesion across the entire layer. As in capillary peeling of cohesive biological layers \citep{Yan2018}, cell-layer cohesion and the presence of a free edge may govern transmission of local loads. An order-of-magnitude estimate of the surface-tension force under an assumed contact condition is given in SI Section S3.2. The estimate is intended to assess whether capillary action is a plausible contributor. The observed contours were not directly converted into forces.

The correspondence among cell-edge motion, interfacial capture, and contour changes supports a role for localized action near the rear interface in cell-layer detachment. However, the projected images do not determine the three-phase contact line, local film thickness, or three-dimensional curvature. Pressure and viscous stresses can also be transmitted through a liquid film. The results are therefore consistent with capillary action but do not establish direct contact or capillary-force dominance. Pressure gradients have also been identified as important in loading epithelial cells with moving menisci \citep{Bilek2003}. Local interfacial action in the present system must therefore be considered together with flow in the liquid film. A qualitative hypothesis linking interface deformation to loading of the cell layer is presented in SI Section S3.6.

\FloatBarrier
\Needspace{6\baselineskip}
\subsection{Effects of bubble and channel parameters on detachment amount}\label{sec:parameter_dependence}

\begin{figure*}[pos=!htbp]
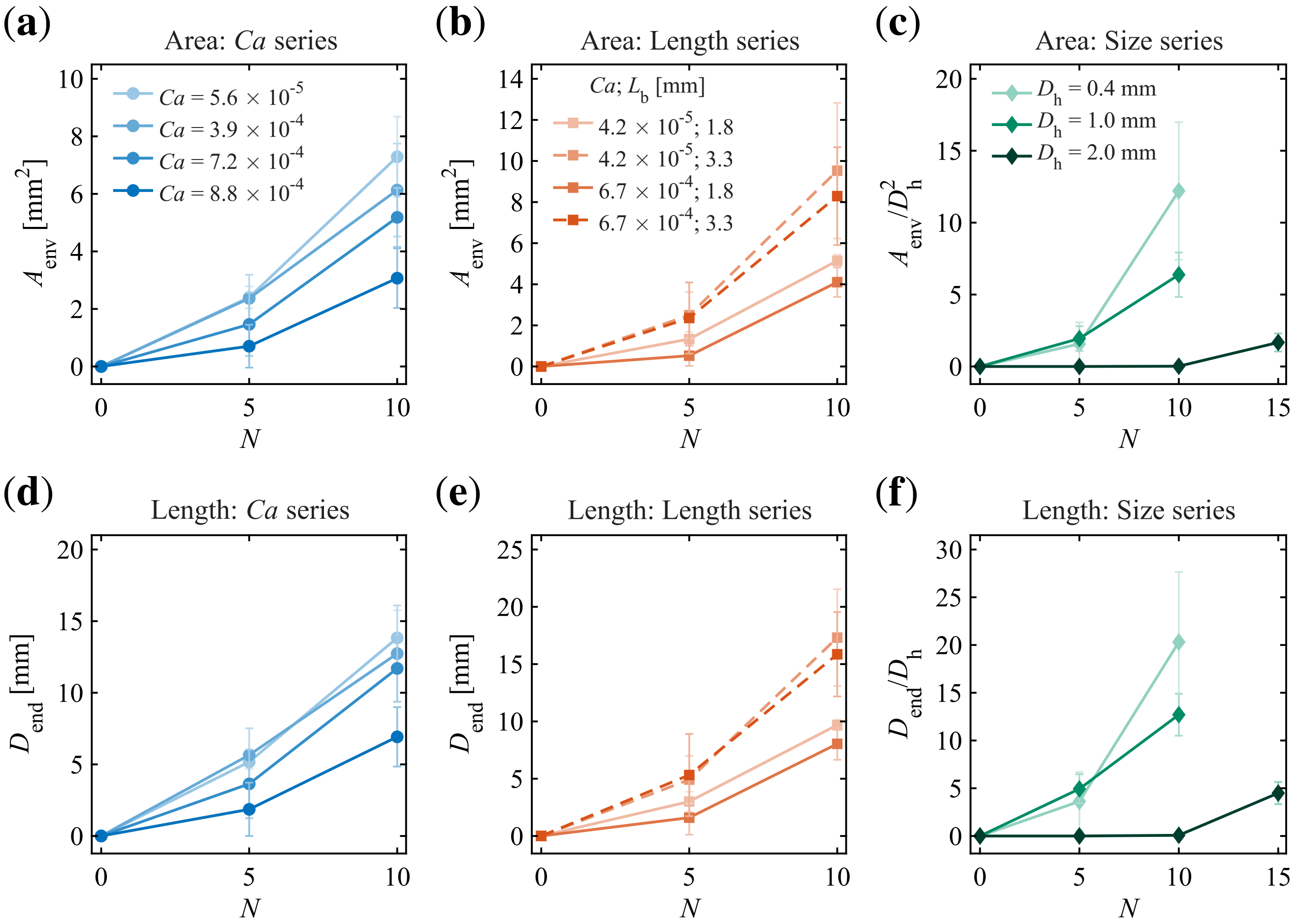

\centering\MainGraphic[width=\linewidth,height=.69\textheight,keepaspectratio]{4.pdf}
\caption{Effects of bubble conditions and channel size on the main detachment area and detachment length. (a, d) Bubble-speed series; (b, e) bubble-length series; (c, f) channel-size series. The upper and lower rows show area and length, respectively. For the channel-size series, area and length are normalized by $D_{\mathrm{h}}^2$ and $D_{\mathrm{h}}$, respectively. Solid and dashed lines in the bubble-length series indicate $L_{\mathrm{b}}=1.8$ and 3.3~mm, respectively. Points and error bars show the mean $\pm$ standard deviation. The number of independent channels per condition was $n=6$ in the bubble-speed and channel-size series and $n=5$ in the bubble-length series. Zero measurements are included in the means. The point at $N=15$ for the 2.0~mm channel represents the additional passage interval.}
\label{Fig4}
\end{figure*}

The effects of bubble conditions were compared using the main detachment area $A_{\mathrm{env}}$ and detachment length $D_{\mathrm{end}}$ (Fig.~\ref{Fig4}). In the bubble-speed series, both measures increased with passage number, but their magnitudes depended on $Ca$. As $Ca$ increased from $5.6\times10^{-5}$ to $8.8\times10^{-4}$, the mean area at $N=10$ decreased from approximately 7.3 to 3.1~mm$^2$. The mean length decreased from approximately 13.8 to 6.9~mm (Fig.~\ref{Fig4}(a, d)). The mean local detachment efficiencies under the same conditions were approximately 58\% and 24\%, respectively (SI Section S4.1). Thus, increasing bubble speed did not promote detachment over the range tested. Lower $Ca$ produced a larger detachment region.

Enhanced detachment at lower speeds has also been reported for particle and bacterial removal by moving interfaces \citep{GomezSuarez1999a,GomezSuarez1999b,GomezSuarez2001a,GomezSuarez2001b,Khodaparast2017,Kriegel2019}. At lower values of $Ca$, the liquid film between the bubble and wall is generally expected to become thinner, while slower passage increases the available interaction time at each location. Both effects could favor the close approach of the interface or adhesion failure. However, film thickness, velocity gradients, pressure, and interface shape are interdependent. A stress assumed to be proportional to flow speed alone is therefore insufficient to explain the present results. The observed $Ca$ dependence can be understood as a combined response to changes in the film and interface associated with the balance of viscosity and surface tension, together with changes in loading duration.

In the bubble-length series, increasing the representative bubble length from approximately 1.8 to 3.3~mm increased the mean area at $N=10$ by factors of approximately 1.85 and 2.02 at lower and higher $Ca$, respectively. The corresponding detachment-length ratios were approximately 1.79 and 1.97 (Fig.~\ref{Fig4}(b, e)). In contrast, the long-to-short-bubble ratios of the mean equivalent width at $N=10$ were only about 1.02 at low $Ca$ and 1.01 at high $Ca$ (SI Section S4.2, Fig.~S12). The increase in area with longer bubbles was therefore expressed mainly as streamwise elongation, rather than as uniform lateral expansion. Detachment during the passage of a long bubble is shown in Video S3.

At a fixed speed, a longer bubble increases the interval $L_{\mathrm{b}}/U_{\mathrm{b}}$ between the passage of the front and rear interfaces at a given location. The number of rear-interface passages at each location remains unchanged for a single bubble. The bubble-length effect therefore cannot be attributed simply to a greater number of rear-interface loading events. Liquid-film drainage and lateral redistribution, cell-layer deformation, or the accumulation of loading at substrate attachments may develop before the rear interface arrives. Time-dependent cell detachment under loading \citep{Decave2002,Rupprecht2012} and bubble-length-dependent film structures in rectangular channels \citep{Wong1995b,Magnini2020,Magnini2022} provide a basis for this interpretation. Video observations showed slight cell motion beneath the bubble body before the rear interface arrived. This motion alone does not establish weakening of cell--substrate adhesion. The greater detachment with longer bubbles may reflect not only longer exposure but also changes in loading associated with differences in the liquid film or rear-interface shape.

In the channel-size series, the area and length did not collapse after normalization by $D_{\mathrm{h}}^2$ and $D_{\mathrm{h}}$, respectively (Fig.~\ref{Fig4}(c, f)). At $N=10$, the mean normalized area and length were largest in the 0.4~mm channels, followed by the 1.0 and 2.0~mm channels. Videos S4, S1, and S5 show detachment examples at these respective sizes. In the 2.0~mm channels, the mean main-region length remained small through $N=10$, and clear expansion appeared after additional passages at $N=15$. At the same $Ca$, comparable relative film thickness implies a smaller absolute film thickness in smaller channels \citep{Magnini2022}. Because cell height need not scale with channel size, a smaller channel may allow the interface to approach the cell layer more closely. Film-thickness estimates and comparison with literature cell heights are presented in SI Section S3.1. These estimates suggest a possible contribution to the size dependence; they are not measurements of film thickness or evidence of direct contact in the present channels.

The relative contribution of gravity can be estimated from the Bond number, $Bo=\Delta\rho gD_{\mathrm{h}}^2/\sigma$. With a density difference of $\Delta\rho\simeq1005$~kg/m$^3$, the values of $Bo$ are approximately 0.022, 0.138, and 0.554 for $D_{\mathrm{h}}=0.4,1.0,2.0$~mm, respectively. All values are below unity, but buoyancy is less readily neglected in the 2.0~mm channel. The cell layer was located on the bottom wall. An upward displacement of the bubble could therefore thicken the bottom liquid layer and reduce the region where the rear interface approaches the cells sufficiently closely. This effect, together with changes in film thickness relative to cell height and in corner flow, could contribute to the delay in the 2.0~mm channel. However, the bottom film thickness and vertical bubble position were not measured directly. The channel-size dependence therefore cannot be attributed to buoyancy alone.

\FloatBarrier
\Needspace{6\baselineskip}
\subsection{Anisotropic spatial evolution of cell-detachment regions}\label{sec:spatial_evolution}\label{sec:spatial}

\begin{figure*}[pos=!htbp]
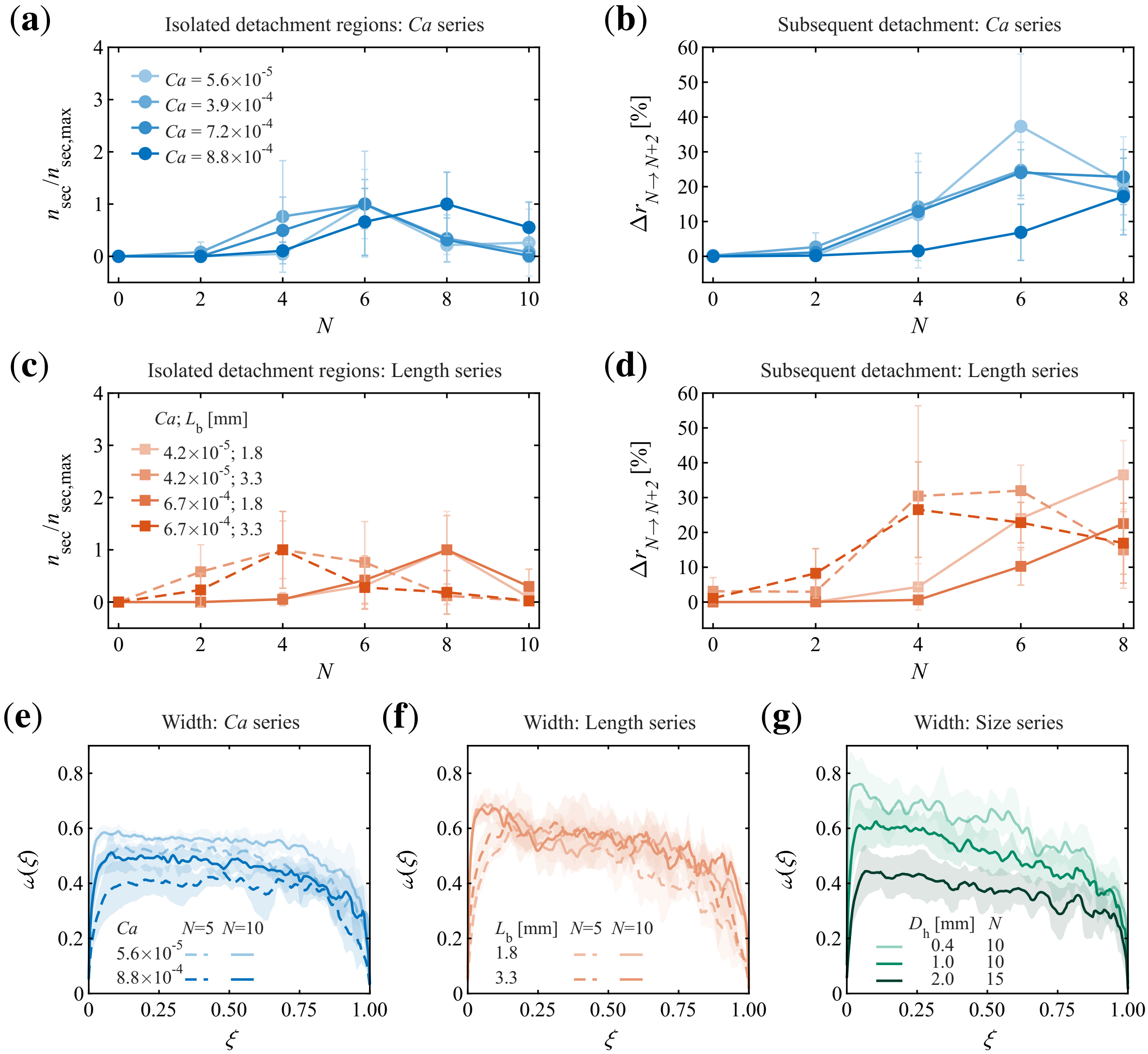

\centering\MainGraphic[width=\linewidth,height=.69\textheight,keepaspectratio]{5.pdf}
\caption{Appearance of isolated detachment regions and spatial morphology of the main detachment region. Normalized number of isolated detachment regions and conditional detachment fraction $\Delta r$ for (a, b) the bubble-speed series and (c, d) the bubble-length series. The value of $\Delta r$ at abscissa $N$ refers to the interval from $N$ to $N+2$. Solid and dashed lines in (c, d) indicate $L_{\mathrm{b}}=1.8$ and 3.3~mm, respectively. Normalized width distributions for (e) the minimum and maximum $Ca$ in the bubble-speed series, (f) the lower-$Ca$ conditions in the bubble-length series, and (g) the channel-size series. Dashed and solid lines in (e, f) indicate $N=5$ and $N=10$, respectively. Panel (g) shows $N=10$ for the 0.4 and 1.0~mm channels and $N=15$ for the 2.0~mm channel. Points and curves show means; error bars and bands show standard deviations. Widths were evaluated for channels in which a main region could be defined. In (e), $n=4$ for the maximum $Ca$ at $N=5$. Otherwise, $n=6$ for the bubble-speed and channel-size series and $n=5$ for the bubble-length series.}
\label{Fig5}
\end{figure*}

Local images showed the appearance of isolated detachment regions, followed by a decrease in the number of isolated components with further bubble passages (Fig.~\ref{Fig5}(a, c)). The conditional detachment fraction $\Delta r$, defined relative to the attached area remaining at the start of the next two-bubble interval, tended to increase after isolated detachment regions had appeared (Fig.~\ref{Fig5}(b, d)). The number of isolated regions was compared with $\Delta r$ to examine the sequence of local-region formation and increased detachment, rather than as a substitute for the detachment amount. As small regions grow and connect, or become incorporated into the main region, the number of isolated regions can decrease while the detached area increases. The observed sequence is consistent with contributions from two processes: local initiation and propagation from newly formed boundaries.

In early biofilms, the distribution of extracellular matrix has been associated with the locations where local detachment holes form \citep{Jang2017}. In the present A549 layers, local differences in cell--substrate adhesion or in the mechanical state of the cell layer may likewise have affected the locations of isolated detachment regions. When detachment begins at a limited number of sites, the newly formed free edges provide locations for subsequent loading. The present analysis shows correspondence between the appearance of isolated regions and detachment increments in condition averages. Individual isolated regions were not tracked as they merged with the main region, nor were local distributions of adhesion molecules measured. Local-efficiency calculation and connected-component analysis are described in SI Section S4.1.

To examine the direction of main-region growth, we compared normalized local width $\omega(\xi)$ against normalized streamwise position $\xi$ (Fig.~\ref{Fig5}(e, f)). The regions were wider upstream and tapered toward their downstream ends. In the bubble-speed series, relative width was smaller at higher $Ca$ at the same passage number. Under the low-$Ca$ conditions of the bubble-length series, changing bubble length at the same passage number had little effect on the basic shape of the width distribution. This agrees with the predominantly streamwise length effect described in Section~\ref{sec:parameter_dependence}. At a fixed bubble length, equivalent width also increased from $N=5$ to 10, but its fractional increase was smaller than that of detachment length. Thus, streamwise extension and transverse expansion did not occur in equal proportion. The coordinate $\xi$ is normalized using each region's endpoints, so equal $\xi$ values do not denote the same absolute position. Width profiles for all conditions in the bubble-speed and bubble-length series and normalized area centroids are presented in SI Section S4.3.

The channel-size comparison also showed larger relative widths in smaller channels at the stages displayed in Fig.~\ref{Fig5}(g). The 0.4 and 1.0~mm profiles are shown at $N=10$, whereas the 2.0~mm profile is shown at $N=15$ after additional passages. Thus, the comparison concerns width relative to channel size at these stages, rather than absolute width at a common passage number. The film-thickness and cell-height comparison in Section~\ref{sec:parameter_dependence} provides one possible basis for this size dependence.

Interfacial geometry may also affect the lateral extent of detachment. Magnini and Matar reported that the central thin-film region over a flat wall becomes wider at lower $Ca$ in square channels \citep{Magnini2020}. This trend is qualitatively consistent with the wider relative detachment profiles at lower $Ca$ in Fig.~\ref{Fig5}(e), although the thin-film width cannot be identified directly with the detached width. On the cell-layer side, partial detachment changes the locations of attachments that support the load. Stress concentration at the remaining attachments, as reported for cell sheets \citep{Yamashita2016,Matsuzawa2023}, may then change where subsequent detachment occurs. Combined with spatially heterogeneous adhesion, this offers an interpretation of a streamwise-elongated main region with irregular boundaries. Separating length and width is therefore useful for describing the spatial evolution that area alone cannot resolve.

\FloatBarrier
\Needspace{6\baselineskip}
\subsection{Passage-dependent detachment under repeated bubble loading}\label{sec:history_dependence}

\begin{figure*}[pos=!htbp]
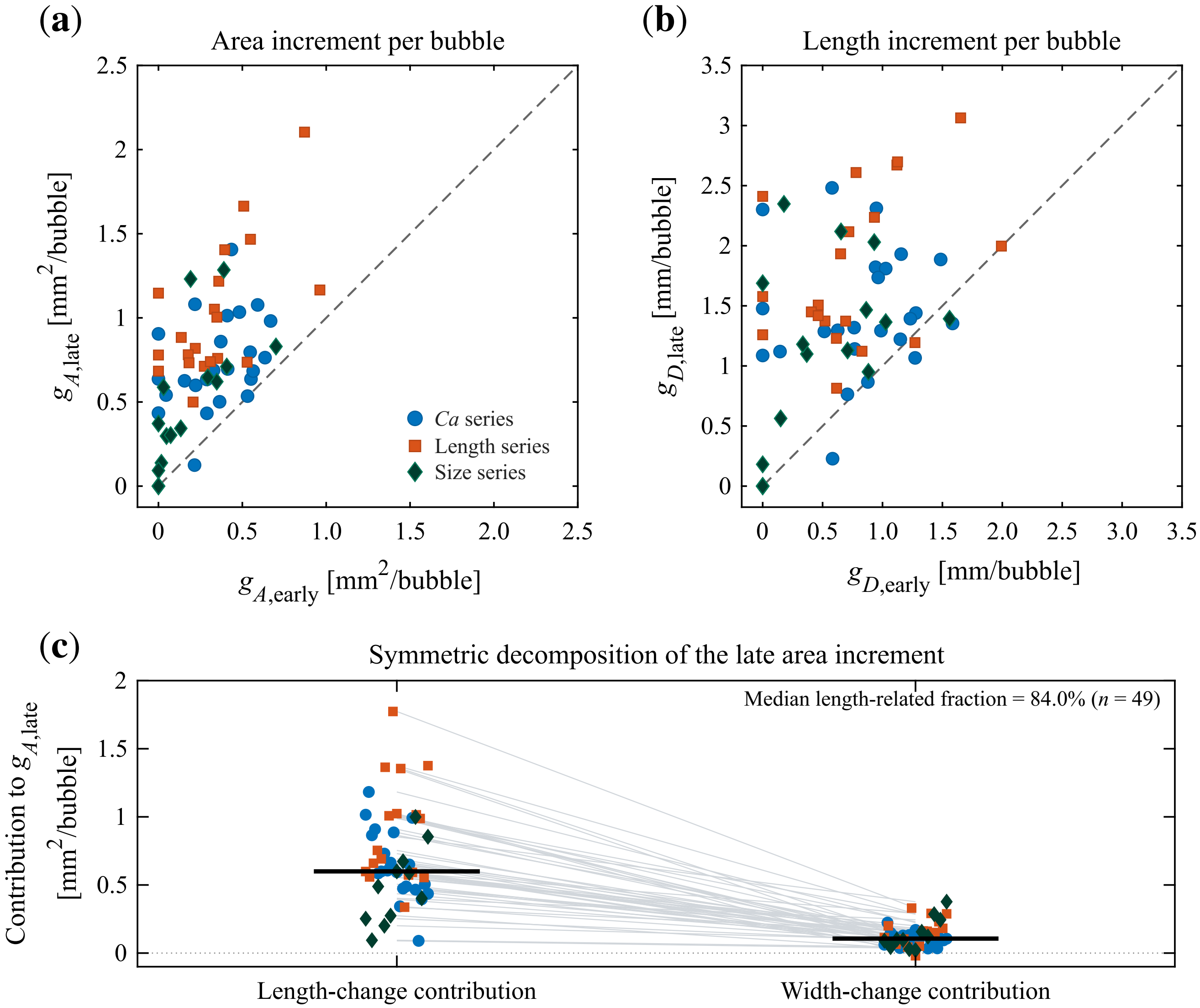

\centering\MainGraphic[width=\linewidth,height=.68\textheight,keepaspectratio]{6.pdf}
\caption{Changes in detachment increments under repeated bubble passages. Interval-averaged increments per bubble in (a) area and (b) length over the first five and subsequent five passages. Each point compares paired values from the same channel. Panels (a, b) include all 24 bubble-speed-series, 20 bubble-length-series, and 18 channel-size-series channels. Dashed lines indicate equality. (c) Length- and width-related components of the later area increment from Eq.~\eqref{eq:area_increment_decomposition}, each divided by 5. The analysis includes cases with a defined equivalent width at both passage numbers and a positive area increment: 21/24, 17/20, and 11/18 channels in the bubble-speed, bubble-length, and channel-size series, respectively. Thin gray lines connect the two components for the same channel. Thick black lines indicate the median of each component. Blue circles, orange squares, and green diamonds denote the bubble-speed, bubble-length, and channel-size series, respectively.}
\label{Fig6}
\end{figure*}

To test whether the detachment increment remained constant with bubble number, we compared the interval-averaged increment per bubble over the first five and subsequent five passages in the same channels (Fig.~\ref{Fig6}(a, b)). For both area and length, increments tended to be larger in the later interval. Thus, even under repeated passages of bubbles with the same conditions, the detachment region did not grow in simple proportion to passage number. The interval-averaged additional effect changed with the preceding passages. This change with passage history indicates the need to distinguish local detachment initiation from propagation of an established region. Among channels with a main region already present at $N=5$, later length increments exceeded earlier increments in 17 of 21 bubble-speed-series channels, 16 of 17 bubble-length-series channels, and 10 of 11 channel-size-series channels. The larger late increments were therefore not attributable solely to channels first forming a main region after $N=5$ (SI Section S5).

To determine whether the later area increase corresponded to streamwise elongation or lateral expansion, we used the identity in Eq.~\eqref{eq:area_length_width_identity}. Let $\Delta$ denote the value at $N=10$ minus that at $N=5$, and let an overbar denote the arithmetic mean of the values at these two passage numbers. The following relation then holds exactly:
\begin{equation}
\Delta A_{\mathrm{env}}=\overline{W}_{\mathrm{eq}}\Delta D_{\mathrm{end}}+\overline{D}_{\mathrm{end}}\Delta W_{\mathrm{eq}}.
\label{eq:area_increment_decomposition}
\end{equation}
The first term is the mean width multiplied by the change in length. The second term is the mean length multiplied by the change in equivalent width. Dividing the terms by 5 defines $g_{A,\mathrm{length}}$ and $g_{A,\mathrm{width}}$, respectively, so that $g_{A,\mathrm{late}}=g_{A,\mathrm{length}}+g_{A,\mathrm{width}}$. Figure~\ref{Fig6}(c) compares the two components within the same channels. For cases with a defined width at both passage numbers and a positive area increment, the median length-related fraction $\phi_D=g_{A,\mathrm{length}}/g_{A,\mathrm{late}}$ was 84.0\%. The later area increase therefore corresponded mainly to length growth. The results of the increment decomposition are presented in SI Section S5.

This decomposition is geometric. The main-region increments can include incorporation of previously isolated detachment regions as they become connected, and the components do not represent contributions to force or work. When width decreases, the width-related component becomes negative and the length-related fraction can exceed 100\%. Moreover, the length used here is the distance between the two ends of the main region. The first term should therefore not be identified solely with downstream-end displacement. Nevertheless, the larger contribution from length than from width agrees with the anisotropic propagation described in Section~\ref{sec:spatial_evolution}. The result shows that the later area increase was not produced solely by uniform lateral expansion of the entire region.

As discussed in Section~\ref{sec:spatial_evolution}, detachment changes the arrangement of remaining attachments and the transmission of subsequent loads. Propagation from existing boundaries is consistent with the wide-field images, larger late increments, and dominant length-related contribution. Spatial differences in effective resistance and the timing of main-region formation may also produce nonlinear increments. We therefore interpret the results as a change in response with passage number under repeated loading at fixed conditions, rather than evidence for an effect of reversing the order of different bubble conditions.

Tracking a single bubble showed that accumulation of trapped cells was followed by reduced additional detachment downstream (Video S6). Distinct from changes between repeated passages, this observation suggests two possible ways in which trapped cells could alter the action of the same bubble. First, trapped cells may intervene between the gas--liquid interface and the still-adherent layer. Second, film thickening associated with reduced interfacial mobility under Marangoni stresses has been reported for surfactant-laden bubbles \citep{Mori2024,Igarashi2025}; similar changes could occur here if surface-active components become nonuniformly distributed. These changes may reduce opportunities for the interface to contact and hold cell edges in the still-adherent layer, weakening the capillary-mediated progression discussed in Section~\ref{sec:interfacial_mechanism}. Surface coverage, surface-tension gradients, and changes in film thickness were not measured, so these mechanisms remain candidate explanations for the reduced additional detachment downstream. Changes in interfacial action caused by coverage and their implications for detachment progression are discussed in SI Sections S3.5--S3.6.

\FloatBarrier
\Needspace{6\baselineskip}
\subsection{Semi-empirical scaling of local detachment and propagation}\label{sec:scaling}

The preceding results motivate a semi-empirical description of local detachment efficiency and condition-mean main-region length. We first consider the bubble-speed and bubble-length series in the 1.0~mm channel, with cell type, culture conditions, and fluid held fixed. For this reduced description, dimensional analysis of the selected operating factors $U_{\mathrm{b}},L_{\mathrm{b}},D_{\mathrm{h}},\mu,\sigma,N$ allows $Ca$, the length ratio $r=L_{\mathrm{b}}/D_{\mathrm{h}}$, and $N$ to be selected as independent dimensionless variables. Dimensional analysis permits a description in terms of these variables but does not specify their functional combination or exponents. We therefore use $q_i=r_i^aCa_i^c$ as an approximation that represents the relative input of one bubble with a small number of coefficients over the experimental range. The cumulative index is defined as
\begin{equation}
\begin{aligned}
\mathit{\Pi}_N&=\sum_{i=1}^{N}q_i,\qquad q_i=\left(\frac{L_{\mathrm{b},i}}{D_{\mathrm{h}}}\right)^aCa_i^c,\\
&=N\left(\frac{L_{\mathrm{b}}}{D_{\mathrm{h}}}\right)^aCa^c\quad\text{(identical repeated conditions)}.
\end{aligned}
\label{eq:pi}
\end{equation}
The unit exponent of $N$ expresses an additive assumption in which each passage provides a comparable input. The assumption does not imply linear growth of the detachment amount. The dimensionless index $\mathit{\Pi}_N$ combines operating conditions; the index is not a measurement of work or damage.

The length ratio $r$ is also the ratio of the front-to-rear passage interval $L_{\mathrm{b}}/U_{\mathrm{b}}$ to the time $D_{\mathrm{h}}/U_{\mathrm{b}}$ required to travel one channel dimension. Thus, $r$ expresses the time available for changes in the film or cell layer before rear-interface arrival relative to the time required to travel one hydraulic diameter. The ratio is kinematic; its denominator is not interpreted as a cellular relaxation time. In contrast, $Ca$ describes the balance of viscous effects and surface tension. Changes in film thickness, interface shape, and loading duration provide routes through which $Ca$ can affect detachment. The exponents $a$ and $c$ are fitted sensitivities that summarize these effects over the experimental range. Input-variable comparisons and a conditional physical interpretation of the exponents are presented in SI Section S6.

\begin{figure*}[pos=!htbp]
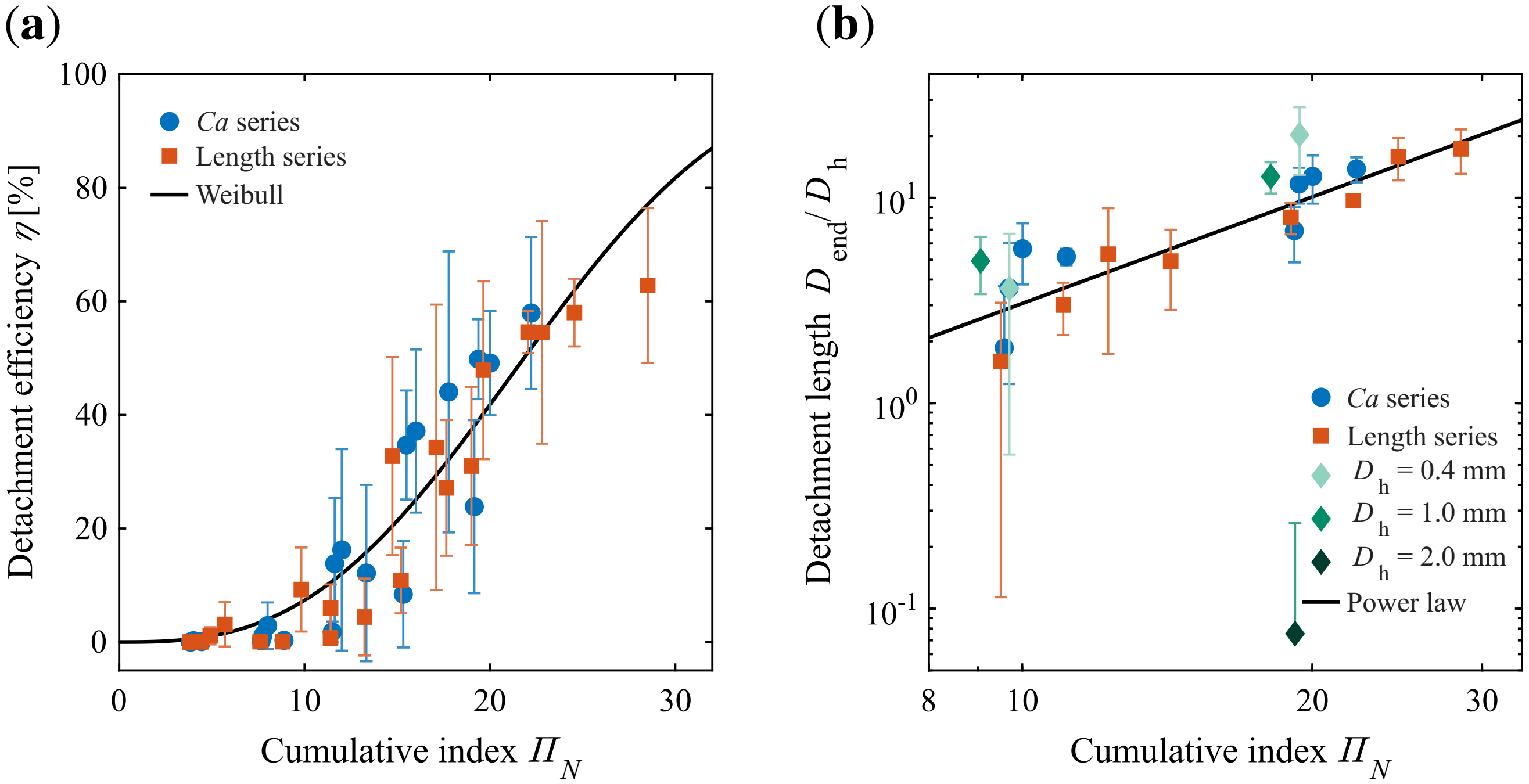

\centering\MainGraphic[width=\linewidth,height=.62\textheight,keepaspectratio]{7.pdf}
\caption{Semi-empirical scaling of local detachment efficiency and condition-mean main-region length. (a) Local detachment efficiency versus the cumulative index $\mathit{\Pi}_N$, with the Weibull-type function in Eq.~\eqref{eq:eta_model}. (b) Normalized detachment length and the power law in Eq.~\eqref{eq:length_model} on logarithmic axes. The input in (a), including the fitted $a,c$ and the unit exponent of $N$, was retained unchanged in (b); only $C_D$ and $p$ were fitted to the length response. The channel-size series was excluded from coefficient determination; values at $N=5,10$ are overlaid. Additional measurements at $N=15$ for the 2.0~mm channels are shown in SI Section S8.1. Points and error bars show the mean $\pm$ standard deviation. Zero measurements are included in the means. The zero mean for the 2.0~mm channels at $N=5$ is not shown on the logarithmic axis. In (b), only upper error bars are shown when the mean minus the standard deviation is zero or negative.}
\label{Fig7}
\end{figure*}

The local-efficiency response is characterized not only by an approach to an upper bound but also by a rise from a small initial response to larger increments under repeated passages. The increase in detachment fraction relative to the remaining area after isolated regions appear in Fig.~\ref{Fig5} is consistent with a possible change in response to subsequent loading as new boundaries form. We approximate this nonlinear area response phenomenologically using a distribution of effective detachment thresholds that incorporates local heterogeneity in susceptibility to detachment. The resulting description uses the Weibull-type function
\begin{equation}
\eta_N=100\left\{1-\exp\left[-\left(\frac{\mathit{\Pi}_N}{\mathit{\Pi}_{\mathrm{c}}}\right)^m\right]\right\},
\label{eq:eta_model}
\end{equation}
where $\eta_N$ is expressed as a percentage. The distribution here is an effective threshold distribution weighted by the initially attached area, not a measured distribution of individual-cell adhesion strengths or the probability of detachment occurring in a channel. The same function can also be obtained from an increment proportional to the undetached area and an input-dependent response coefficient (SI Section S7.1). Fitting the condition means for the bubble-speed and bubble-length series gave $a=0.423$, $c=-0.0538$, $\mathit{\Pi}_{\mathrm{c}}=24.9$, and $m=2.82$ (Fig.~\ref{Fig7}(a)). The signs $a>0$ and $c<0$ represent the observed increase in detachment for longer bubbles and lower $Ca$. The exponents $a$ and $c$ are logarithmic sensitivities of the single-passage input $q$ to $r$ and $Ca$, respectively. Their absolute magnitudes alone cannot be used to rank the importance of the corresponding factors. The scale $\mathit{\Pi}_{\mathrm{c}}$ corresponds to an efficiency of approximately 63.2\%. The condition $m>1$ represents a gradual response at small input followed by an increase in slope; the slope decreases as the upper bound is approached. The scale $\mathit{\Pi}_{\mathrm{c}}$ is not a sharp threshold for the first detachment event. Moreover, this fit alone cannot distinguish static threshold heterogeneity from passage-dependent changes in the adhesion state.

We next describe the condition-mean main-region length, including zero values for channels without a main region. This mean combines the fraction of channels with a formed region and the mean length among those channels. The entire input $\mathit{\Pi}_N=N(L_{\mathrm{b}}/D_{\mathrm{h}})^aCa^c$ was retained unchanged, including the fitted $a$ and $c$ and the prescribed unit exponent of $N$. Only the coefficients in the length-response law were fitted:
\begin{equation}
\frac{D_{\mathrm{end},N}}{D_{\mathrm{h}}}=C_D\mathit{\Pi}_N^p.
\label{eq:length_model}
\end{equation}
Fitting over the range with a positive mean main-region length gave $C_D=0.0578$ and $p=1.72$ (Fig.~\ref{Fig7}(b)). Zero-length measurements were retained when calculating the condition means. The coefficients were determined from positive condition means in logarithmic space. The exponent $p>1$ indicates that the length increment increases with input over this range. This trend agrees with the larger later increments in Fig.~\ref{Fig6}. Length was used instead of area to separate the contribution of width changes and to describe the predominantly streamwise propagation in this system. Consequently, the length response has effective logarithmic sensitivities $ap$ to $L_{\mathrm{b}}/D_{\mathrm{h}}$, $cp$ to $Ca$, and $p$ to $N$; these are response sensitivities, not independently measured adhesion or force exponents.

This description links local detachment efficiency and condition-mean main-region length through two response laws driven by a common input. Because local efficiency also includes expansion after initiation, the description does not assume two temporally separate stages. The common-input approach retains the input mapping calibrated from local efficiency while fitting a separate response law to condition-mean length. This approach provides a compact means of comparing operating-condition effects. Input candidates, alternative response functions such as the Hill function, sensitivity to the exponents and efficiency ceiling, parameter uncertainty, and leave-one-condition-out cross-validation are examined in SI Sections S6--S7. At $N=10$, the common model underestimates the contrast between the lowest- and highest-$Ca$ conditions in the bubble-speed series. The model provides a compact description of the aggregate response over the measured range, rather than a complete account of $Ca$ dependence at a fixed passage number or evidence that the three-variable input or Weibull-type function is uniquely superior. Applicability to sequences mixing different conditions and independence from passage order have not been tested.

The channel-size series was not used to determine the coefficients. Systematic deviations were present even for the 0.4 and 1.0~mm channels, while initial formation of the main region was particularly delayed in the 2.0~mm channel. For the latter channel, the mean $D_{\mathrm{end}}/D_{\mathrm{h}}$ was approximately 0.076 at $N=10$ and 4.49 after additional passages at $N=15$ (SI Section S8.1). The changes in buoyancy and film distribution discussed in Section~\ref{sec:parameter_dependence} are possible sources of channel-size dependence that cannot be represented by $r$ alone. The channel-size series used a higher $Ca$ than the bubble-speed and bubble-length series used for coefficient estimation. This comparison therefore extends the model beyond the calibration ranges of both channel size and $Ca$.

Separately, comparison of independent experimental groups with the same 1.0~mm channel geometry under similar flow conditions showed differences in mean local detachment efficiency and main-region length (SI Section S8.2). In general, cell adhesion depends on cation conditions and cytoskeletal state \citep{Fuhrmann2014,Ohnuma2014}. Changes in cell condition may therefore alter the response scale or exponents. The present scaling identifies both a common operating-condition dependence within the measured range and delays in main-region formation that this dependence does not capture. Those delays are important for assessing the range of applicability.

\FloatBarrier
\Needspace{10\baselineskip}
\section{Conclusions}\label{sec:conclusions}

This study describes the spatiotemporal development of cell-layer detachment under repeated passages of finite-length elongated bubbles. Initially confluent A549 layers detached as multicellular sheets, which were trapped near the rear interface and transported downstream. Reference-state comparisons and spatial correlations between new detachment and measured contours associate these events with localized interaction near the rear interface. They do not identify a unique force mechanism. Relative to studies of particle and bacterial removal by moving interfaces \citep{GomezSuarez2001a,GomezSuarez2001b,Khodaparast2017}, the present results connect local sheet detachment with the evolving geometry of extensive detached regions in a mechanically coupled adherent layer.

Lower $Ca$ and longer bubbles produced larger detachment areas and lengths over the tested range. The length effect appeared mainly as streamwise elongation, while formation of isolated detachment regions and the downstream-tapered main regions showed that removal was spatially nonuniform. Later passages produced larger interval-averaged increments, including within subsets whose main regions had already formed at $N=5$. The dominant length-related contribution to the later area increment is consistent with propagation from existing boundaries, although the observations do not isolate this mechanism from other sources of nonlinear response.

A common cumulative input combining capillary number, relative bubble length, and passage number described local efficiency and main-region length through separate semi-empirical laws. The complete input calibrated from local efficiency was retained for the length response. This provides a compact way to compare condition dependence without treating local initiation and wide-field propagation as strictly separate temporal stages. Deviations in the channel-size series, notably delayed main-region formation in 2.0~mm channels, identify limits to the description.

Direct interfacial contact, capillary-force dominance, and a predictive relation between contour shape and load remain unresolved. The effects of changing the order of different bubble conditions were not tested. The observations and semi-empirical description provide a basis for future comparisons of interface-driven detachment in adherent layers with different mechanical properties.

\Needspace{10\baselineskip}
\section*{Supplementary material}
The Supplementary Information provides supplementary methods and the bubble-free control (S1), rear-interface shape comparisons (S2), supplementary discussion of interfacial stresses and adhesion resistance (S3), local efficiency, isolated detachment regions, and normalized centroids (S4), passage-dependent increments, formation sensitivity, and geometric decomposition (S5), construction and comparison of cumulative indices (S6), response functions and parameter uncertainty (S7), and applicability across channel sizes and experimental groups (S8).

\printcredits
\Needspace{10\baselineskip}
\section*{Funding}
This work was supported by JSPS KAKENHI [grant numbers JP24KJ1024 and JP20H00223]; JST PRESTO [grant number JPMJPR21O5]; the JST Program for co-creating startup ecosystem [grant number JPMJSF2313]; the Japan Agency for Medical Research and Development (AMED) [grant number JP22he0422016]; and institutional funding for hypothesis verification from Tokyo University of Agriculture and Technology. The funders had no role in the study design, data collection, analysis or interpretation, preparation of the manuscript, or the decision to submit the article for publication.

\Needspace{10\baselineskip}
\section*{Declaration of competing interest}
Shoto Sekiguchi, Kei Morikawa, and Yoshiyuki Tagawa are named inventors on a pending patent application related to the technology described in this work. Yuta Kurashina declares that he has no known competing financial interests or personal relationships that could have appeared to influence the work reported in this paper.

\Needspace{10\baselineskip}
\section*{Declaration of generative AI and AI-assisted technologies in the manuscript preparation process}
During preparation of this manuscript, the authors used ChatGPT (OpenAI) to assist with improving the organization and wording, organizing literature information, and developing and reviewing analysis and plotting code. The authors reviewed and edited the output, verified the analysis results, and take responsibility for the content of the paper.
\Needspace{10\baselineskip}
\section*{Data availability}
Data will be made available on request.

\Needspace{10\baselineskip}
\section*{Acknowledgements}
The authors thank Kazuya U. Kobayashi (Nippon Institute of Technology) for discussions and advice during the initial planning of this study. They also thank Atsushi Takata (Institute of Science Tokyo) for assistance with cell culture and with documenting and sharing experimental procedures, Shun Koda for guidance on plasma bonding, and Ru Konno for guidance on large-area confocal imaging.

\putbib[references_main]

\label{main-text-lastpage}
\end{bibunit}
\StartSupplement
\begin{bibunit}[elsarticle-num]

\thispagestyle{plain}
\begin{center}
  \vspace*{8mm}
  {\Large\bfseries Supplementary material\par}
  \vspace{10mm}
  {\large\bfseries \SItitle\par}
  \vspace{9mm}
  {\normalsize \SIauthors\par}
  \vspace{7mm}
  {\small \SIaffiliations\par}
  \vspace{6mm}
  {\small *Corresponding author: \SIcorresponding\par}
\end{center}
\clearpage

\begingroup
\small\linespread{1.0}\selectfont
\setlength{\parskip}{0pt}
\tableofcontents
\endgroup
\clearpage

\Needspace{10\baselineskip}
\section{Supplementary methods and bubble-free controls}
\label{sec:si:methods}
\Needspace{6\baselineskip}
\subsection{Seeding conditions for different channel sizes}
Cell culture, collagen coating, and experimental preparation are described in Sections~2.1--2.2 of the main text. For the channel-size comparison, the cell suspension concentration was adjusted in inverse proportion to channel height to provide approximately the same number of seeded cells per unit bottom area (Table~\ref{tab:si:seeding}).

\begin{table}[htbp]\centering
\caption{Seeding conditions for each channel size. Concentrations refer to the cell suspensions introduced into the channels.}
\label{tab:si:seeding}
\begin{tabular}{@{}ccc@{}}\toprule
Channel height $H$ [mm]&Concentration $C$ [cells/mL]&Seeding density [cells/cm$^2$]\\\midrule
0.4&$7.0\times10^5$&$2.8\times10^4$\\
1.0&$2.8\times10^5$&$2.8\times10^4$\\
2.0&$1.4\times10^5$&$2.8\times10^4$\\\bottomrule
\end{tabular}
\end{table}
The channel volume $V$ and bottom area $S_{\mathrm b}$ satisfy $V=S_{\mathrm b}H$. The number of seeded cells per unit bottom area is therefore
\begin{equation}
\rho_{\mathrm{seed}}=\frac{CV}{S_{\mathrm b}}=CH,
\qquad C=\frac{\rho_{\mathrm{seed}}}{H}.
\label{eq:si:seeding}
\end{equation}

\Needspace{6\baselineskip}
\subsection{Comparison with bubble-free flow}
To examine the effect of bubble introduction, PBS flow with and without air bubbles was compared in cell-lined channels with a hydraulic diameter of 1~mm. The channel specifications and PBS prewarming temperature (37~$^\circ$C) were the same. The syringe-pump liquid delivery speed was set to 400~mm/s, with a preset delivery volume of approximately 1.4~mL and duration of approximately 3.5~s per bubble-equivalent operation. These settings were common to both conditions, each tested in 3 independent channels. The bubbly-flow comparison used channels from the bubble-speed-series condition with a representative bubble speed of approximately 51~mm/s. The horizontal axis in Fig.~\ref{fig:si:control} denotes the number of bubble passages for bubbly flow and the number of corresponding liquid delivery operations for bubble-free flow. Matched delivery settings do not imply identical instantaneous local flow fields.

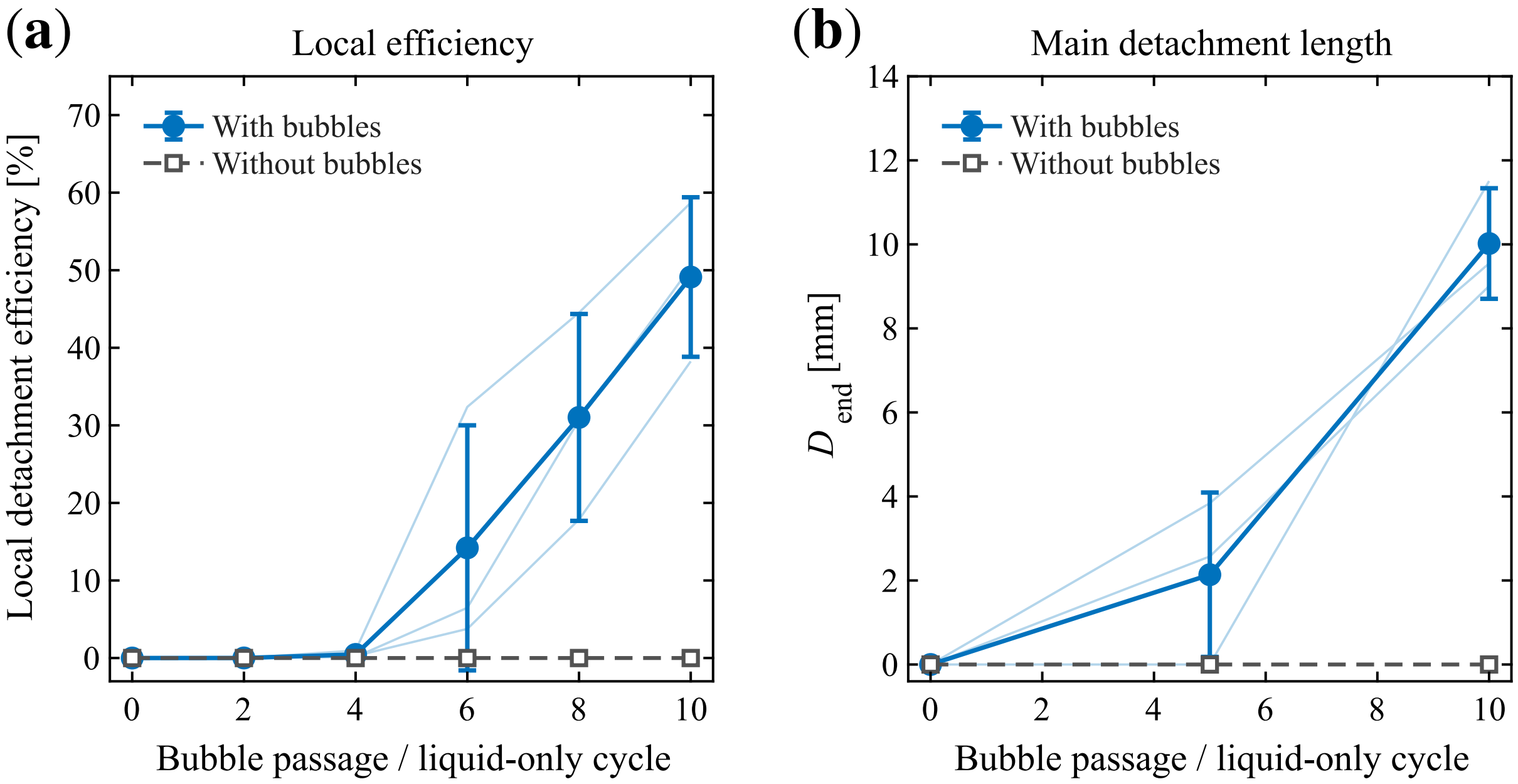
\SIfig{1.pdf}{Comparison of bubbly and bubble-free flow. (a) Local detachment efficiency and (b) length of the main detachment region. Thin lines represent individual channels, thick lines and symbols indicate means, and bars show standard deviations. Each condition comprises $n=3$ independent channels. The curves for the 3 bubble-free channels overlap at 0.}{fig:si:control}

In bubble-free flow, no detachment was observed under the tested delivery conditions and within the observation region. With bubbles, the local detachment efficiency and the length of the main detachment region increased with repeated operations. After 10 operations, these quantities reached $49.1\pm10.3\%$ and $10.0\pm1.3$~mm, respectively (mean $\pm$ standard deviation). This control demonstrates the effect of bubble introduction but does not separate the contributions of capillary and viscous effects.

% Standalone section fragment. Parent manuscript supplies SIfig and limitation.

\FloatBarrier
\Needspace{10\baselineskip}
\section{Rear-interface contour analysis}
\label{sec:si:interface}
\Needspace{6\baselineskip}
\subsection{Contour extraction and comparison with reference intervals}
For the condition comparisons below, $\Ca$ was calculated from the representative bubble speed, and $\Lb$ denotes the representative bubble length. Analyses using the flow characteristics of individual bubbles are presented in Section~\ref{sec:si:individualflow}.
The intensity boundary between the dark band at the rear interface and the bright region inside the bubble was tracked. The original TIFF images were smoothed using a Gaussian filter with a standard deviation of 1.4~pixels, and contours were extracted at a threshold of 100 on the unnormalized stored-image intensity scale. Coordinates were corrected for channel-wall tilt and converted to \textmu{}m using the spatial calibration of 205~pixels/mm for shape-difference calculations. The transverse evaluation range extended $\pm35$~pixels from the channel center, spanning approximately 0.341~mm and containing 71 points at 1-pixel intervals.

For each of the 24 channels in the bubble-speed series and 20 channels in the bubble-length series, an interval without new detachment was used as the reference and compared with a bubble passage within the interval of the largest increase in detachment efficiency. When two passages were available within that interval, the passage with the larger reference-relative root-mean-square shape difference in the preceding evaluation was used. Contours were compared at 12 image positions of the bubble rear: 200, 220, $\ldots$, and 420~pixels. If a measured position did not coincide with an evaluation position, contours from the two bracketing frames were linearly interpolated with respect to the rear position.

At position $i$, translation was removed by subtracting the transverse mean from the contour $x_i(y_j)$:
\begin{equation}
q_i(y_j)=x_i(y_j)-\frac{1}{71}\sum_{k=1}^{71}x_i(y_k).
\label{eq:si:alignedcontour}
\end{equation}
For each of the first 6 streamwise evaluation positions, the reference contour $r_i$ was obtained by averaging the reference contours $q_i^{(\mathrm r)}$ from the last 6 evaluation positions at each transverse coordinate. Conversely, the pointwise mean of the reference contours from the first 6 positions was used for each of the last 6 positions. The same $r_i$ was applied to both states. The shape difference and its paired change were defined as
\begin{equation}
A_g=\left[\frac{1}{12\times71}\sum_{i=1}^{12}\sum_{j=1}^{71}
\{q_i^{(g)}(y_j)-r_i(y_j)\}^2\right]^{1/2},
\qquad \Delta A=A_{\mathrm{det}}-A_{\mathrm{ref}}.
\label{eq:si:shapeA}
\end{equation}
Here, $g=\mathrm{ref},\mathrm{det}$ denotes the reference interval and detachment state, respectively. The root-mean-square measure $A_g$ includes both differences in the mean contour and fluctuations during passage. Channels, not contour points or evaluation positions, were treated as independent samples.

Across the 44 channels, the medians were $A_{\mathrm{ref}}=3.69~\text{\textmu}$m and $A_{\mathrm{det}}=17.94~\text{\textmu}$m. The median paired change was $\Delta A=12.36~\text{\textmu}$m (Fig.~\ref{fig:si:interface_paired}). In this comparison, shape differences tended to be larger during detachment than during the reference intervals. Interface shape during detachment may reflect both bubble-induced loading and resistance from the cell layer.
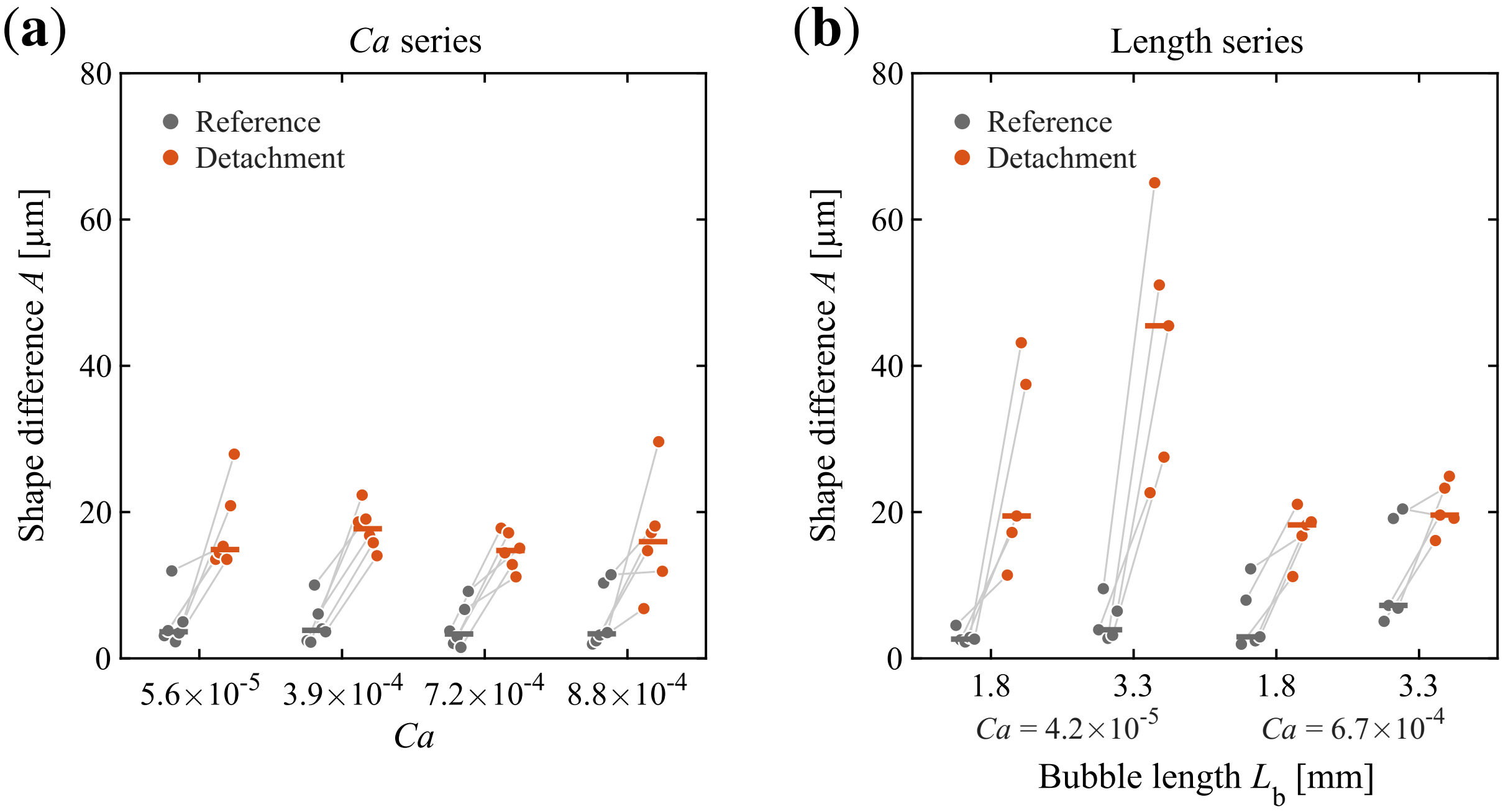
\SIfig{2.pdf}{Rear-interface shape difference $A$ in the reference interval and during detachment. (a) bubble-speed series and (b) bubble-length series. Gray and orange denote the reference and detachment states, respectively. Points represent individual channels, thin lines connect paired states within the same channel, and short horizontal lines indicate condition medians. Each condition comprises $n=6$ independent channels in the bubble-speed series and $n=5$ in the bubble-length series. Condition labels indicate representative $\Ca$ and bubble length.}{fig:si:interface_paired}

\FloatBarrier

\Needspace{6\baselineskip}
\subsection{Spatial correspondence between new detachment and the rear contour}
\label{sec:si:spatial_contour}
For the spatial correspondence analysis, one bubble passage was selected from each of the 24 channels in the bubble-speed series and 20 channels in the bubble-length series by referring to the detachment-efficiency evolution and videos, so that new detachment between the before-and-after images and the rear-interface contour could be evaluated. Regions of new cell loss were extracted from images before and after the same passage, and the new-detachment mask $M_{\mathrm{new}}$ was finalized by checking the original images.

Streamwise coordinates were corrected for channel-wall tilt. New-detachment area was integrated across the entire valid width, excluding regions adjacent to the walls. Using the new-detachment area $\Delta A_i^{\mathrm{loss}}$ within the streamwise bin $B_i=[a_i,a_i+h)$, the newly detached area per unit length was defined as
\begingroup\color{black}
\begin{equation}
\lambda_{A,h}(x_i)=\frac{\Delta A_i^{\mathrm{loss}}}{h},
\qquad x_i=a_i+\frac{h}{2}.
\label{eq:si:lossdensity}
\end{equation}
\endgroup
The measurable streamwise range of each channel was divided into 13 equal-width bins. The bin widths were 0.23385--0.23692~mm, reflecting slight differences in the wall-corrected observation domains. Bins were analyzed when their entire valid width was observable in both the before-and-after images; observable bins without new detachment were assigned $\lambda_{A,h}=0$. The unit of $\lambda_{A,h}$ is mm. Thin red lines show the same area-per-length measure at 1-pixel streamwise intervals ($1/205$~mm), using the same units and vertical axis as the 13-bin averages.

Contours were extracted with the settings described above, using 71 points over the central transverse range of $\pm35$~pixels. At each time $t$, a quadratic curve $\widehat{x}_2(y,t)$ was fitted to the contour $x_{\mathrm c}(y_j,t)$ by least squares. The root-mean-square residual was defined as
\begingroup\color{black}
\begin{equation}
Q(t)=\left[\frac{1}{71}\sum_{j=1}^{71}
\{x_{\mathrm c}(y_j,t)-\widehat{x}_2(y_j,t)\}^2\right]^{1/2}.
\label{eq:si:quadraticQ}
\end{equation}
\endgroup
This measure was expressed in \textmu{}m. The quadratic residual $Q$ measures contour components beyond translation, tilt, and broad curvature represented by the quadratic fit.

As a supplementary measure, the difference $D_g$ from a reference contour during a non-detaching interval in the same channel was calculated. Reference intervals contained no new detachment and at least six frames with all 71 central contour points extracted at the primary threshold of 100. Reference contours were established for all 44 channels by removing translation from each contour and taking the pointwise median.

Contours were aligned by subtracting their transverse mean after wall-tilt correction. With contour coordinates expressed in \textmu{}m and the set of eligible reference frames denoted by $\mathcal R$, the contour difference was calculated as
\begingroup\color{black}
\begin{align}
z_j(t)&=x_{\mathrm c}(y_j,t)-\frac{1}{71}\sum_{k=1}^{71}x_{\mathrm c}(y_k,t),\nonumber\\
g_j&=\underset{t\in\mathcal R}{\operatorname{median}}\,z_j(t),
\qquad r_j=g_j-\frac{1}{71}\sum_{k=1}^{71}g_k,\nonumber\\
D_g(t)&=\left[\frac{1}{71}\sum_{j=1}^{71}\{z_j(t)-r_j\}^2\right]^{1/2}.
\label{eq:si:gray_reference}
\end{align}
\endgroup
The same translation correction was applied to the current contour. Unlike $Q$, $D_g$ retains low-order differences from the reference contour.

Each frame was assigned to $B_i$ using the mean streamwise contour position obtained at the primary threshold of 100. Within each bin, the median $Q(t)$ or $D_g(t)$ among complete 71-point contours was compared with $\lambda_{A,h}$ for the same bin. A Spearman rank correlation coefficient, $\rho_Q$ or $\rho_{D_g}$, was calculated for each channel when at least 5 bins had finite paired values and neither distribution was constant. Tied values were assigned average ranks.
The detachment measure integrates the entire valid width in the before-and-after images, whereas the contour measures describe the central projected contour during passage. The comparison therefore concerns streamwise distributions. Detachment outside the central band need not produce a corresponding change in either contour measure.

Figures~\ref{fig:si:interface_spatial_examples}--\ref{fig:si:interface_spatial_Ca4} show one representative example of local detachment and rear-contour correspondence for each of the four $\Ca$ conditions in the bubble-speed series. The measures $Q$ and $D_g$ are displayed on the same \textmu{}m axis without separate normalization. The comparison across all 44 channels is presented in Section~\ref{sec:si:spatial_sensitivity}.
Contour evolution is shown using 55 measured contours selected along the bubble trajectory. The display extends to $\pm55$~pixels from the center where visible; quantitative evaluation uses the central 71 points within $\pm35$~pixels.

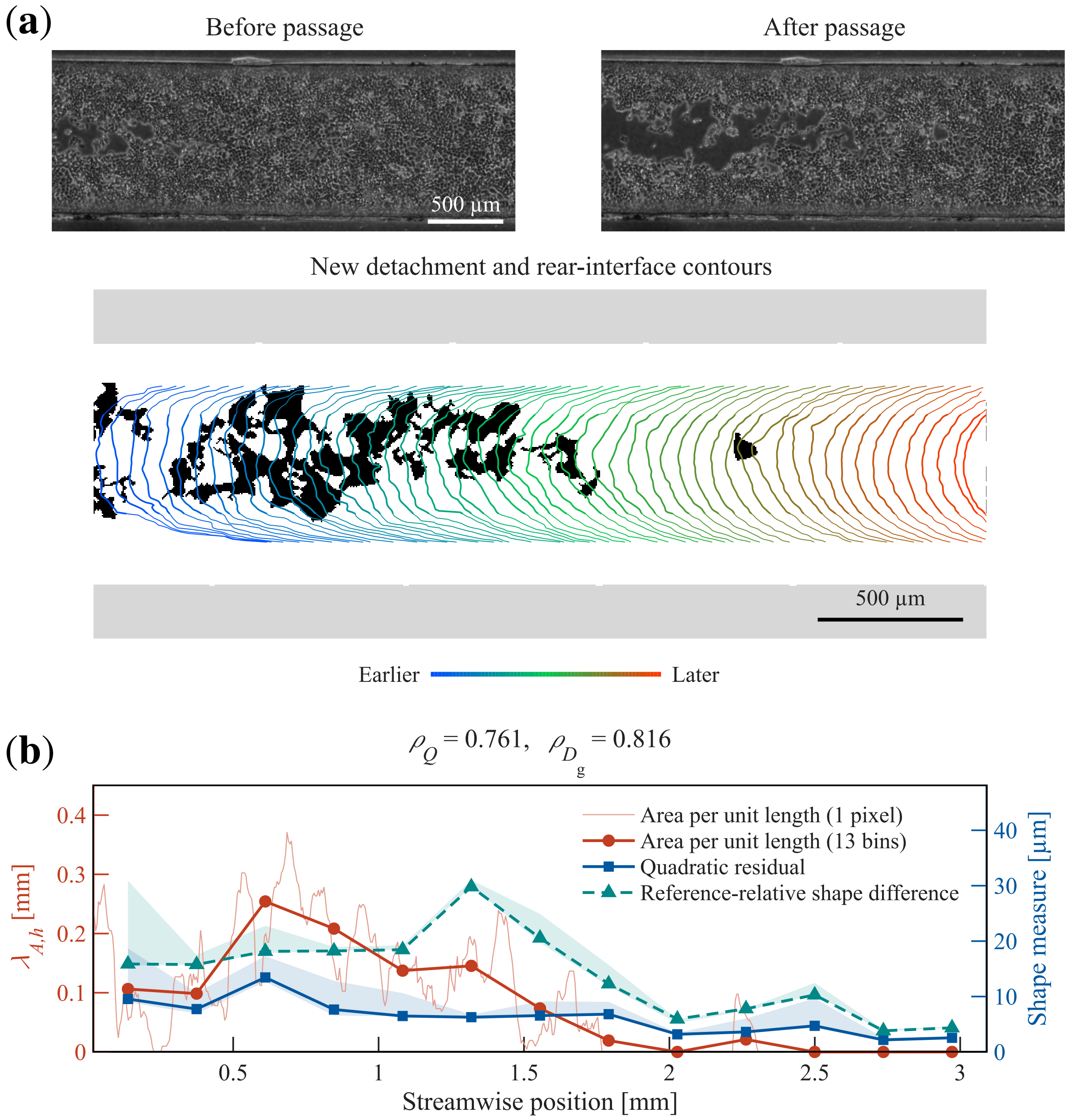
\SIfig{3.pdf}{Spatial correspondence between new detachment and the rear contour during the same bubble passage: $\Ca=5.6\times10^{-5}$, $\Lb=1.9$~mm, seventh bubble. (a) Images before and after passage (top), and new detachment (black) with measured rear contours (bottom); gray denotes regions excluded from analysis. The spatial comparison covers $x=0.02$--3.09~mm with 13 equal bins ($h=0.23615$~mm). Contour colors progress from blue through green to red in passage order. The 55 measured contours are shown with thin outer segments where visible and thick central segments marking the 71-point quantitative range. (b) New-detachment distributions at 1-pixel intervals (thin red) and bin averages (thick red) on the left axis, with $Q$ (solid blue) and $D_g$ (dashed teal) on the right axis. Bands span thresholds 80, 100, and 120 and are not confidence intervals. At the primary threshold of 100, $\rho_Q=0.761$ and $\rho_{D_g}=0.816$. This is the same example as in Fig.~3 of the main text and Video~\ref{video:si:shape}, with the additional reference-relative measure $D_g$.}{fig:si:interface_spatial_examples}

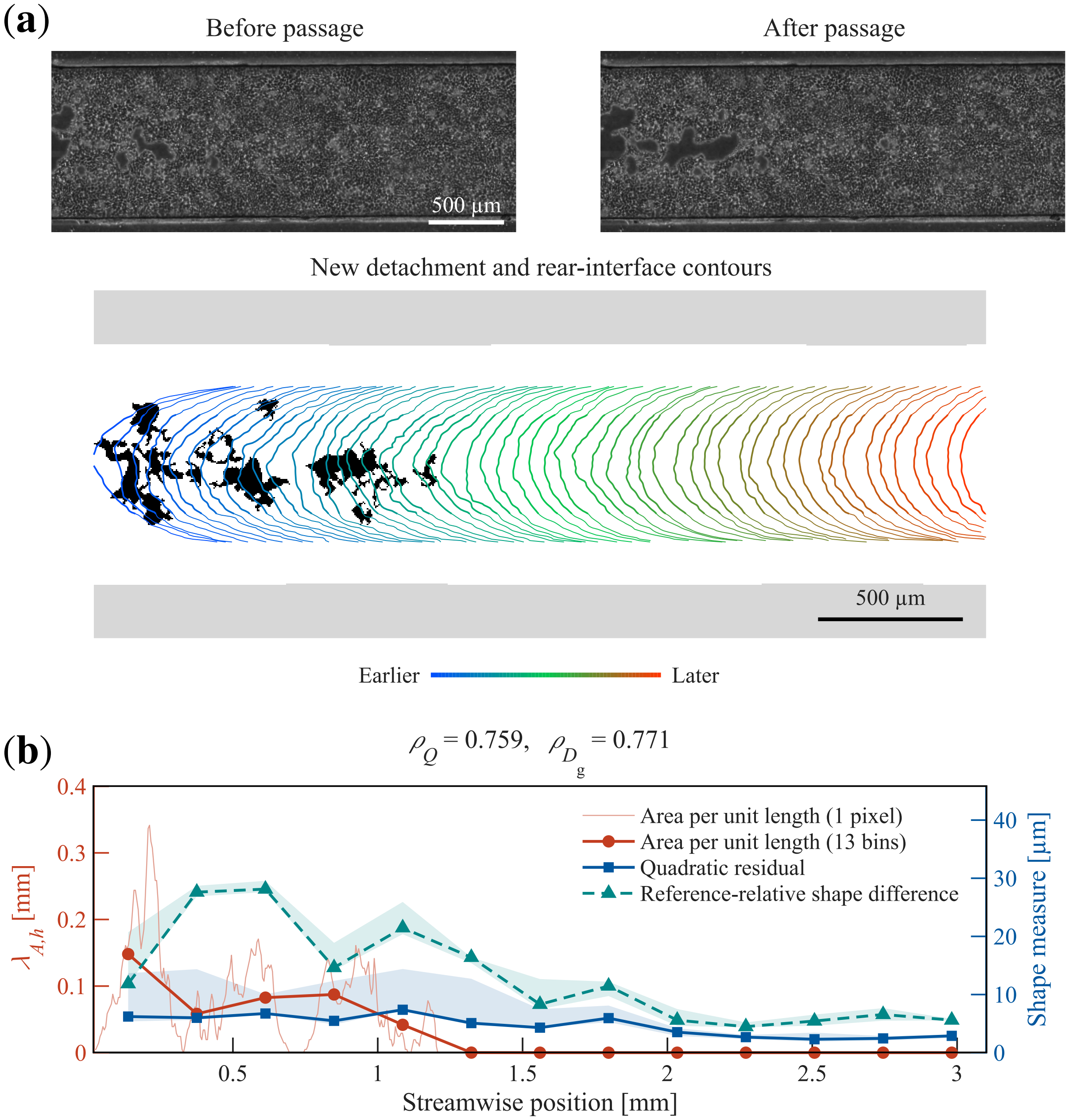
\SIfig{4.pdf}{Spatial correspondence for the seventh bubble: $\Ca=3.9\times10^{-4}$ and $\Lb=1.9$~mm. The analyzed range is $x=0.02$--3.10~mm, divided into 13 equal bins ($h=0.23692$~mm). At threshold 100, $\rho_Q=0.759$ and $\rho_{D_g}=0.771$. Panels, colors, contour display, lines, and threshold-sensitivity bands are defined as in Fig.~\ref{fig:si:interface_spatial_examples}.}{fig:si:interface_spatial_Ca2}

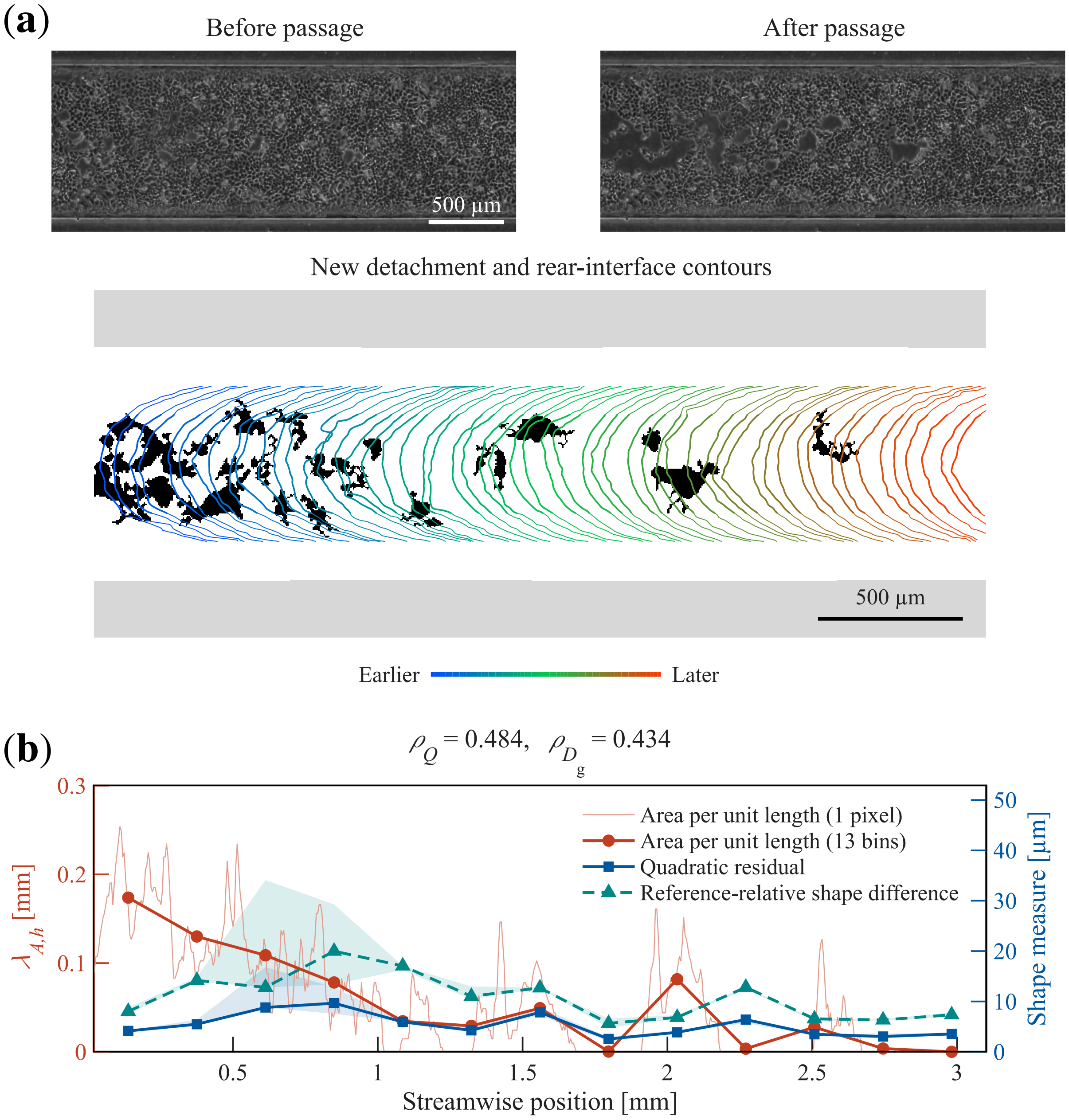
\SIfig{5.pdf}{Spatial correspondence for the fifth bubble: $\Ca=7.2\times10^{-4}$ and $\Lb=1.9$~mm. The analyzed range is $x=0.02$--3.10~mm with 13 equal bins ($h=0.23692$~mm). At threshold 100, $\rho_Q=0.484$ and $\rho_{D_g}=0.434$. Panels, colors, contour display, lines, and threshold-sensitivity bands are defined as in Fig.~\ref{fig:si:interface_spatial_examples}.}{fig:si:interface_spatial_Ca3}

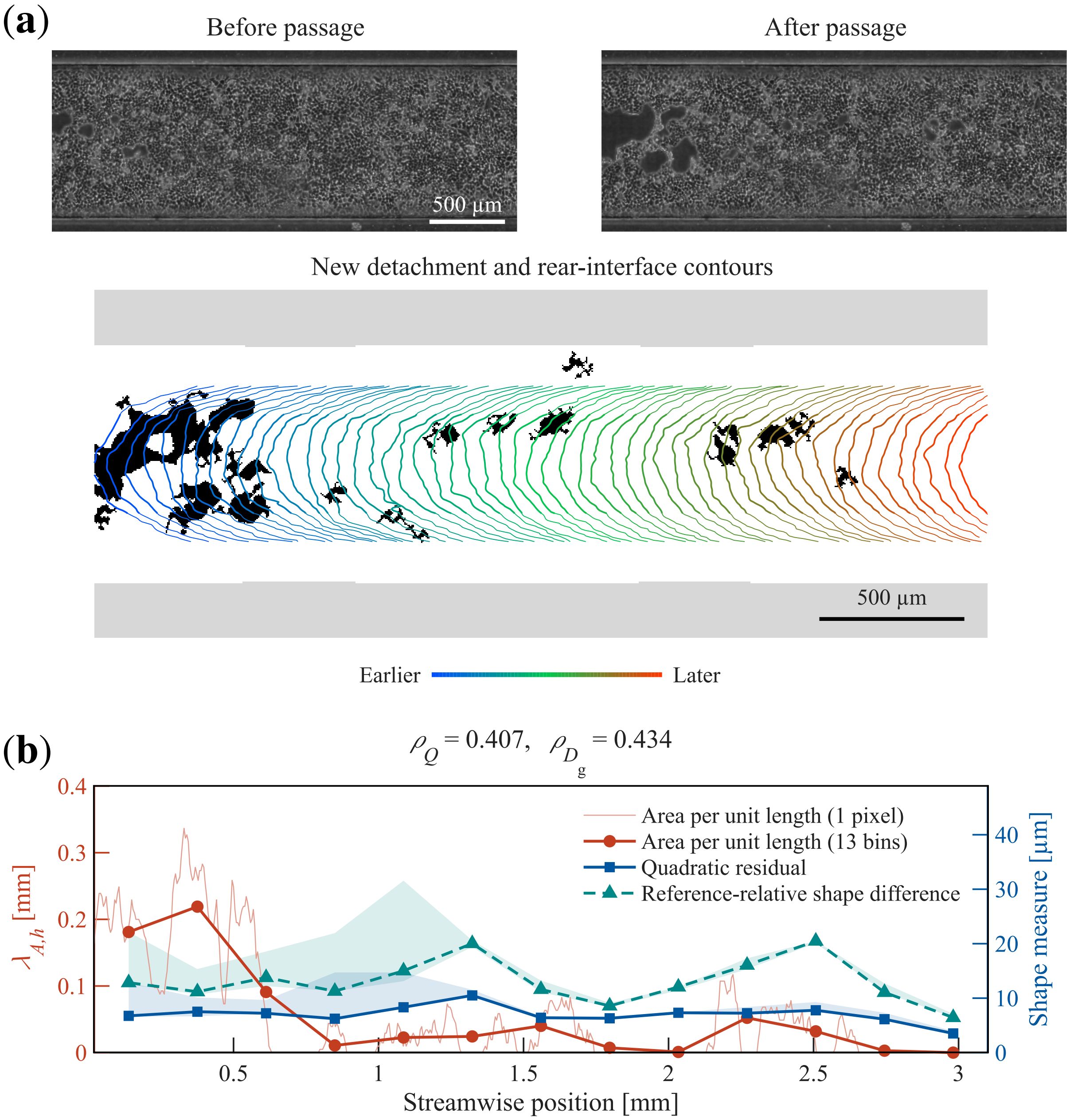
\SIfig{6.pdf}{Spatial correspondence for the eighth bubble: $\Ca=8.8\times10^{-4}$ and $\Lb=1.9$~mm. The analyzed range is $x=0.02$--3.10~mm with 13 equal bins ($h=0.23692$~mm). At threshold 100, $\rho_Q=0.407$ and $\rho_{D_g}=0.434$. Panels, colors, contour display, lines, and threshold-sensitivity bands are defined as in Fig.~\ref{fig:si:interface_spatial_examples}.}{fig:si:interface_spatial_Ca4}

\FloatBarrier

\Needspace{6\baselineskip}
\subsection{Comparison of contour measures and sensitivity to evaluation settings}
\label{sec:si:spatial_sensitivity}
With 13 bins and threshold 100, the median correlations over the same 44 channels were $\rho_Q=0.398$ and $\rho_{D_g}=0.255$; the corresponding means were 0.325 and 0.249 (Fig.~\ref{fig:si:interface_spatial_summary}). Eight channels had negative $\rho_Q$ and nine had negative $\rho_{D_g}$. Thus, the aggregate associations were positive, but neither contour measure tracked detachment equally well in every channel. Negative correlations refer to associations with detachment, not to negative values of $Q$ or $D_g$, which are non-negative by definition.

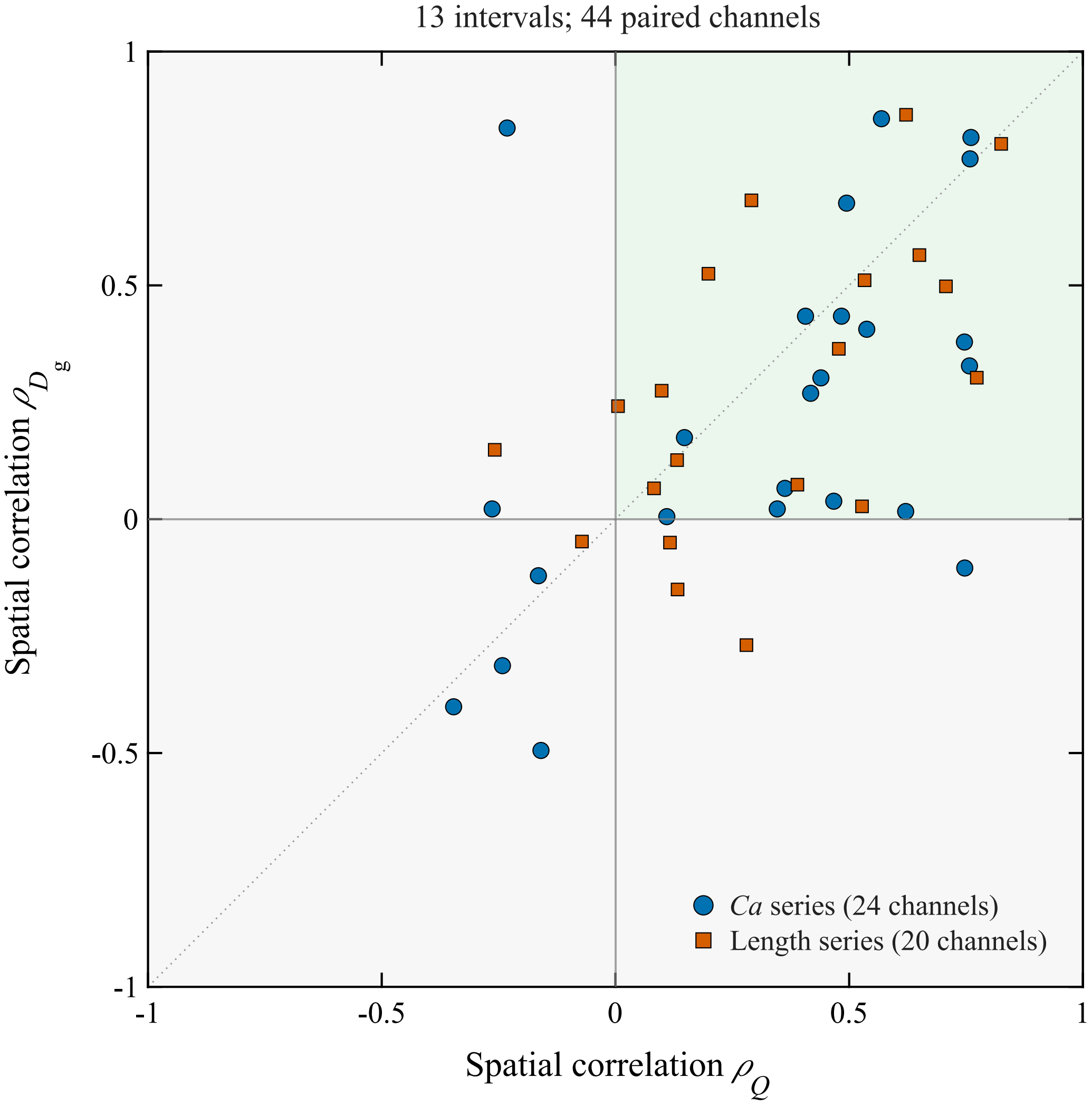
\SIfigsmall{7.pdf}{Comparison of spatial correlations for the same 44 channels using 13 bins and threshold 100. The horizontal axis gives the correlation between new-detachment area per unit length and $Q$, and the vertical axis gives the corresponding correlation for $D_g$. Circles represent 24 channels in the bubble-speed series and squares represent 20 channels in the bubble-length series; all 44 pairs are shown. The diagonal indicates equality, and horizontal and vertical zero lines distinguish correlation signs.}{fig:si:interface_spatial_summary}

The measures $Q$ and $D_g$ quantify different contour components, so their spatial associations need not agree completely. The reference-free measure $Q$, which emphasizes local contour irregularities, was used as the common measure in the main text. Comparisons using $D_g$ also examined the association between new detachment and deviations from the reference contour.

Sensitivity was assessed over the same observation domains using 11, 12, and 13 equal-width bins and thresholds of 80, 100, and 120 (Table~\ref{tab:si:interface_sensitivity}). The detachment masks, primary-threshold frame positions, central 71-point evaluation range, references, and channel population were held fixed. Frames were used when all 71 points were available at both the primary and comparison thresholds. Threshold changes assess optical sensitivity.
Median correlations remained positive for both measures, but their magnitudes depended on threshold and binning. At threshold 100, the mean correlations were largest for 13 bins, whereas the median $\rho_{D_g}$ was largest for 11 bins. The 13-bin condition was adopted as the common spatial aggregation after this comparison.

\begin{table}[htbp]
\centering\small
\caption{Sensitivity to contour threshold and bin count. Both median correlations are calculated over the same 44 channels (24 in the bubble-speed series and 20 in the bubble-length series) in every row. The range of $h$ reflects slight differences in the usable observation widths. The primary condition is threshold 100 with 13 bins.}
\label{tab:si:interface_sensitivity}
\begingroup
\begin{tabular}{cccccc}
\hline
Threshold & Bins & $h$ [mm] & $n_Q/n_{D_g}$ & Median $\rho_Q$ & Median $\rho_{D_g}$\\
\hline
80 & 11 & 0.27636--0.28000 & 44/44 & 0.368 & 0.309\\
100 & 11 & 0.27636--0.28000 & 44/44 & 0.339 & 0.313\\
120 & 11 & 0.27636--0.28000 & 44/44 & 0.382 & 0.373\\
80 & 12 & 0.25333--0.25667 & 44/44 & 0.362 & 0.219\\
100 & 12 & 0.25333--0.25667 & 44/44 & 0.362 & 0.247\\
120 & 12 & 0.25333--0.25667 & 44/44 & 0.378 & 0.353\\
80 & 13 & 0.23385--0.23692 & 44/44 & 0.341 & 0.154\\
100 & 13 & 0.23385--0.23692 & 44/44 & 0.398 & 0.255\\
120 & 13 & 0.23385--0.23692 & 44/44 & 0.374 & 0.242\\
\hline
\end{tabular}
\endgroup
\end{table}

\FloatBarrier

\Needspace{6\baselineskip}
\subsection{Flow characteristics of individual bubbles and contour shape differences}
\label{sec:si:individualflow}
The analysis used 1 bubble from each of the 44 channels included in the reference-contour comparison. The rear-interface speed $U_{\mathrm r}$ was determined over the same rear-interface position range of 200--420~pixels used for shape evaluation. A linear position--time relation was fitted by least squares. Bubble length $\Lb$ was measured as the distance between the front and rear interfaces when both were visible simultaneously. Otherwise, the position--time relations of the two interfaces were used to estimate the length, accounting for acceleration or the local speed near the field-of-view boundary. This correlation analysis used the individual values for the bubble whose shape was evaluated, rather than the representative speed and length of its condition.

Figure~\ref{fig:si:interface_flow} shows the relationship between individual flow characteristics and the shape difference $A_{\mathrm{det}}$ relative to the reference contour. Across 44 channels, the Spearman rank correlations of $A_{\mathrm{det}}$ with $U_{\mathrm r}$ and $\Lb$ were $-0.441$ and $0.690$, respectively.

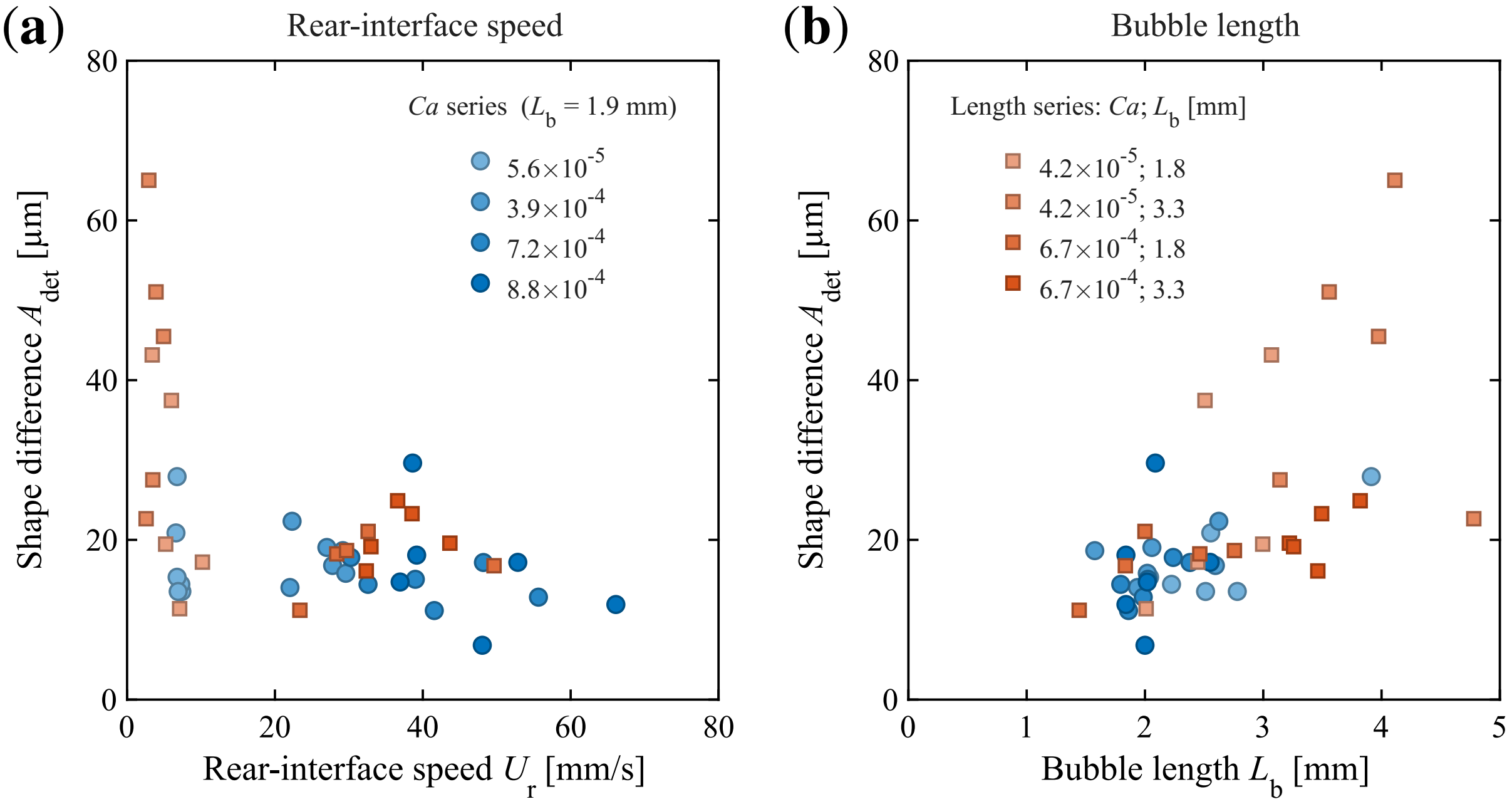
\SIfig{8.pdf}{Individual flow characteristics and rear-contour shape difference for each analyzed bubble. The horizontal axes show (a) rear-interface speed $U_{\mathrm r}$ over the shape-evaluation range and (b) bubble length $\Lb$. The vertical axis shows $A_{\mathrm{det}}$. Circles and squares represent the bubble-speed and bubble-length series, respectively. The comparison includes 1 bubble from each of the same 44 channels used for the reference-to-detachment state comparison. The $\Ca$ and $\Lb$ values in the legend are representative condition values, distinct from the individual values on the horizontal axes.}{fig:si:interface_flow}

Rank-based partial correlations were calculated to account for differences among experimental conditions and the relationship between speed and length. The values of $A_{\mathrm{det}}$, $U_{\mathrm r}$, and $\Lb$ were ranked across all 44 channels, with average ranks assigned to ties. For the speed comparison, each of the two ranks being compared was regressed on the eight experimental conditions and the rank of bubble length; for the length comparison, the same condition indicators and the rank of rear-interface speed were used. Each ordinary least-squares regression included an intercept and seven condition indicators. Pearson correlations between the residuals were $-0.119$ for speed and $0.530$ for length.

The negative association between shape difference and speed weakened after accounting for experimental condition and bubble length. The positive association with bubble length remained after accounting for condition and speed, indicating larger reference-relative shape differences for longer bubbles. Factors not included in the adjustment, such as the state of the cell layer, may also affect this association. A hypothesis concerning interface deformation and interaction time is discussed in Section~\ref{sec:si:deformation_load}.

\FloatBarrier

\Needspace{10\baselineskip}
\section{Interfacial stresses and adhesion resistance}
\label{sec:si:forces}

\Needspace{6\baselineskip}
\subsection{Liquid-film thickness in square channels and cell height}
\label{sec:si:filmthickness}
In a square channel, the gas--liquid interface has different curvatures at the wall center and in the corners. The resulting capillary-pressure gradient drives liquid from the thin film toward the corners. Wong et al.\ showed that the wall-center film thickness scales as $\Ca^{2/3}$ at low $\Ca$, based on the balance between viscous stresses and capillary-pressure gradients at the front meniscus~\citep{SI-Wong1995a}. The prefactor depends on the curvature of the corner meniscus. It therefore cannot be obtained simply by replacing the radius of a circular tube with a channel dimension. In this study, the correlation developed by Magnini et al.\ for rectangular cross-sections~\citep{SI-Magnini2022} was applied to a square cross-section. With the channel half-width defined as $b=\Dh/2$, the flat-film thickness at the wall center, $\delta_{\mathrm c}$, is given by
\begin{equation}
\frac{\delta_{\mathrm c}}{b}=\frac{0.70\Ca^{2/3}}{1+3.35\Ca^{2/3}},
\qquad \Ca=\frac{\mu\Ub}{\sigma}.
\label{eq:si:squarefilm}
\end{equation}
This estimate assumes a clean gas--liquid interface and a smooth wall that is well wetted by the liquid. Here, $b$ is the half-width of the square, not the hydraulic radius $\Dh/4$, which is defined as the cross-sectional area divided by the wetted perimeter.

Representative bubble speeds $\Ub$ and lengths $\Lb$ were used to compare conditions. For $\mu=1.0$~mPa\,s and $\sigma=71.2$~mN/m, $\delta_{\mathrm c}$ was 0.51, 1.8, 2.7, and 3.1~\textmu{}m in the bubble-speed series, in ascending order of $\Ca$. In the bubble-length series, $\delta_{\mathrm c}$ was 0.42~\textmu{}m at $\Ca=4.2\times10^{-5}$ and 2.6~\textmu{}m at $\Ca=6.7\times10^{-4}$. Equation~\eqref{eq:si:squarefilm} gives the same value for short and long bubbles at the same $\Ca$ because it does not include bubble length. In the channel-size series, $\delta_{\mathrm c}$ was 1.4, 3.5, and 7.0~\textmu{}m for $\Dh=0.4,1,2$~mm, respectively (Fig.~\ref{fig:si:film_thickness}).

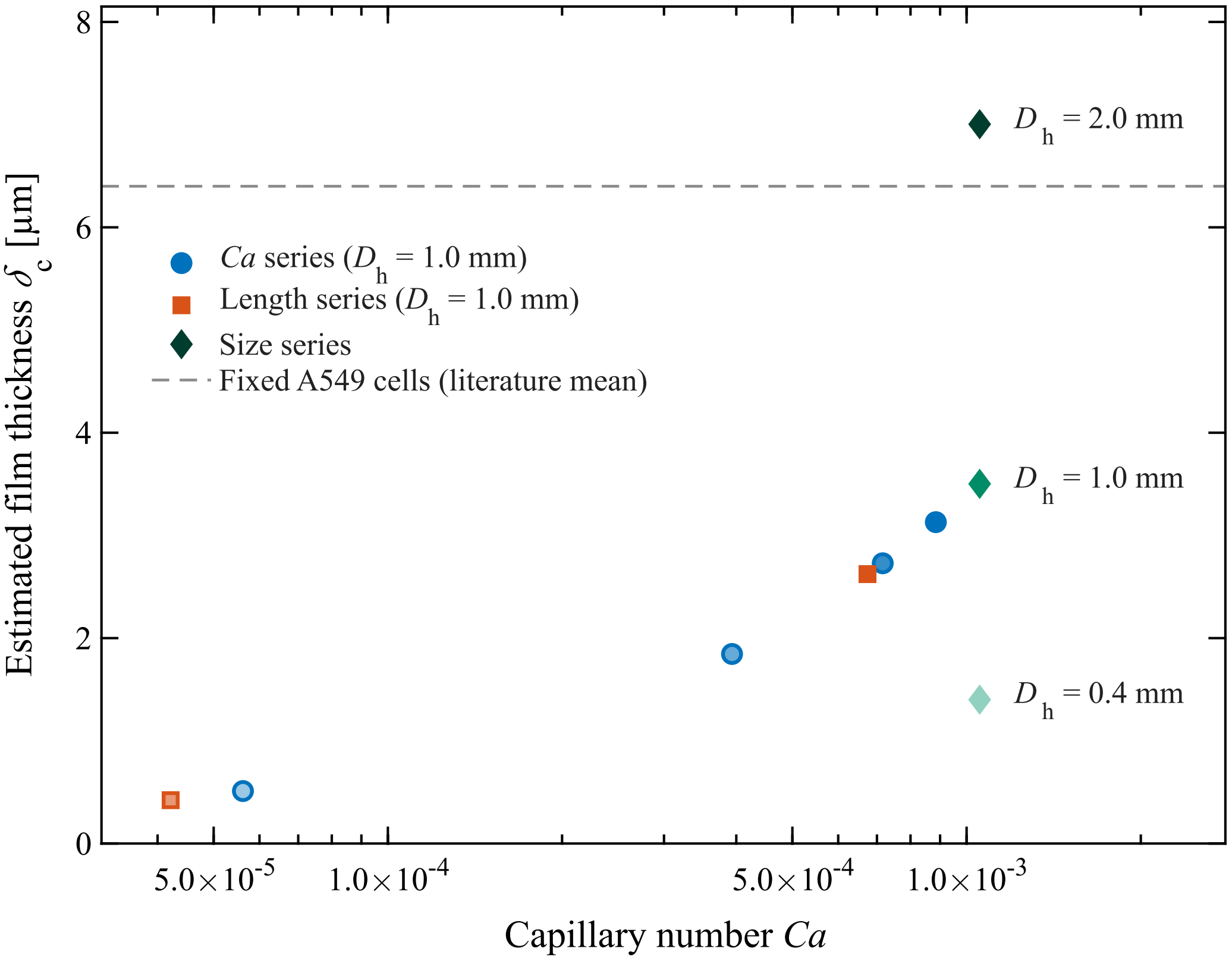
\SIfigsmall{9.pdf}{Estimated wall-center liquid-film thickness in square channels. Estimates were calculated using Eq.~\eqref{eq:si:squarefilm} and $\Ca$ obtained from the representative speed for each condition. Blue circles, orange squares, and green diamonds denote the bubble-speed, bubble-length, and channel-size series, respectively. The bubble-speed and bubble-length series have $\Dh=1.0$~mm; the channel dimensions for the channel-size series are labeled in the figure. Short and long bubbles at the same $\Ca$ and $\Dh$ have identical estimates, so all 11 conditions are represented at nine plotted locations. The gray dashed line indicates the reported mean height of fixed A549 cells cultured on glass, 6.4~\textmu{}m~\citep{SI-Bobade2020}. Symbols show model estimates of the wall-center film thickness; the local minimum film thickness is not included.}{fig:si:film_thickness}

The local minimum film thickness, $\delta_{\min}$, must be distinguished from the wall-center film thickness. Drainage toward the corners creates thin lateral constrictions, whose thickness varies with the distance $s$ from the front interface. The low-$\Ca$ analysis by Wong et al.\ gives a scale of $\delta_{\min}/b=O(\Ca)$ for these constrictions in the intermediate region $1\ll s/b\ll \Ca^{-1}$. The $\Ca^{4/3}$ law instead describes a developed region farther downstream~\citep{SI-Wong1995a}. For the representative conditions in this study, $\Lb/b=3.4$--6.6 and $\Ca\Lb/b=1.5\times10^{-4}$--$4.4\times10^{-3}$. The bubbles therefore did not extend into the latter region. Numerical simulations of square channels have also shown that the lateral minimum film thickness decreases downstream~\citep{SI-Magnini2020}. However, the prefactor and range of validity of this distance-dependent law have not been established for the present conditions. We therefore did not assign a prefactor of unity to the $O(\Ca)$ scale or use a film-thickness ratio at the rear of a bubble in a circular tube to estimate the minimum thickness in a square channel.

A height of $6.4\pm0.35~\text{\textmu}$m (mean $\pm$ standard error) has been reported from confocal observations of fixed A549 cells cultured on glass for 48~h~\citep{SI-Bobade2020}. The estimated wall-center film was thinner than this mean height in the bubble-speed and bubble-length series and in the 0.4 and 1~mm channels. The estimate for the 2~mm channel was comparable to the reported height. The similar scales of film thickness and cell height provide a basis for considering local interface proximity and capillary action. The reported height was not measured for living cells in the collagen-coated channels used here, and the film thickness was estimated from bubble speed. This comparison alone does not establish film rupture or the formation of a three-phase contact line.

\FloatBarrier

\Needspace{6\baselineskip}
\subsection{Cell contact with the gas--liquid interface and surface-tension forces}
\label{sec:si:cellcontact}
Cell hydrophilicity does not imply that the gas--liquid interface exerts no force on the cell. Ramsingh et al.\ introduced bubbles over A549 monolayers in an isotonic solution with a physiological salt composition and reported a reversible decrease of approximately 10--40\% in cell height~\citep{SI-Ramsingh2011}. This observation demonstrates that interfacial stresses can be transmitted to cells. However, the interaction may also occur through a thin liquid film, so the observation does not directly demonstrate contact-line-driven detachment. A surface-tension force along a three-phase contact line requires local loss of the liquid film between the cell surface and the bubble, followed by direct contact. Studies of bacterial removal by a passing gas--liquid interface likewise distinguish approach, film drainage, contact-line formation, and transport to the interface~\citep{SI-GomezSuarez2001}.

Electrolytes in PBS shorten the range of electric-double-layer interactions, but charge alone does not determine film stability. Shi et al.\ showed that a liquid film approximately 7~nm thick persisted between hydrophilic mica and a bubble because of repulsive van der Waals interactions, even when the electric double layer was strongly screened in 500~mM NaCl~\citep{SI-Shi2015}. Although mica is not a cell surface, this result provides a counterexample to the assumption that salt necessarily causes film rupture. Cell-surface wettability and interactions depend on membrane proteins, glycans, surface coatings, and dissolved components. Because contact angles and zeta potentials were not measured here, the use of PBS alone is not taken as evidence of three-phase contact-line formation.

Attachment to a bubble also requires a finite time. For suspended CHO cells, reported attachment times were 50--500~ms without protective additives and 500--1000~ms with 3\% serum~\citep{SI-Michaels1995}. Bubble-passage times calculated from the present representative values, $t_{\mathrm b}=\Lb/\Ub$, were 30--475~ms in the bubble-speed series, 38--1100~ms in the bubble-length series, and 11--52~ms in the channel-size series. Some of these ranges overlap the reported attachment times. However, $t_{\mathrm b}$ characterizes the time for which a bubble covers a fixed wall position, not the local cell--interface contact time. For a local interaction length $\ell_i$, the local contact time depends on $\ell_i/\Ub$. The cell types and liquid compositions also differ. Sufficient time for contact-line formation therefore cannot be assumed under all conditions.

If the gas--liquid interface contacts a cell edge and forms a contact line $C$, the surface-tension force acting along that line, for uniform $\sigma$, is
\begin{equation}
\SIvec F_\sigma=\int_C\sigma\SIvec m\,\dd\ell,
\qquad |\SIvec F_\sigma|\leq\sigma\ell_{\mathrm{cl}}.
\label{eq:si:forceintegral}
\end{equation}
Here, $\SIvec m$ is a unit vector tangent to the gas--liquid interface and perpendicular to the contact line, and $\ell_{\mathrm{cl}}$ is the contact-line length. Assuming $\sigma=71.2$~mN/m and $\ell_{\mathrm{cl}}=10$--100~\textmu{}m gives the force scale
\begin{equation}
F_{\sigma,0}=\sigma\ell_{\mathrm{cl}}
=0.712\text{--}7.12~\text{\textmu}\mathrm N.
\label{eq:si:forceestimate}
\end{equation}
The component in the detachment direction depends on the contact-line orientation and contact angle. A model of a rear meniscus interacting with a wall-adhered particle has likewise shown that the capillary force can act either away from or toward the wall, depending on the local film thickness and interface slope~\citep{SI-Magnini2017a}.

\Needspace{6\baselineskip}
\subsection{Interfacial curvature, pressure, and viscous shear}
Cells near the interface experience pressure normal to the cell surface and viscous shear along that surface. Bilek et al.\ also distinguished pressure gradients from shear stresses when examining damage to pulmonary epithelial cells caused by a moving meniscus~\citep{SI-Bilek2003}. A pressure gradient produces spatially varying normal loads on a cell, whereas shear produces a tangential load.

For an image contour expressed as $x(y)$, the planar curvature is
\begin{equation}
\kappa_{\mathrm{img}}=
\frac{x''(y)}{\{1+x'(y)^2\}^{3/2}}.
\label{eq:si:imagecurvature}
\end{equation}
If the surface tension is uniform and viscous normal stresses are negligible, the gas--liquid pressure difference is given by the two principal curvatures $\kappa_1$ and $\kappa_2$ as
\begin{equation}
\Delta p=\sigma(\kappa_1+\kappa_2).
\label{eq:si:laplacepressure}
\end{equation}
The signs of curvature and pressure difference must follow the same normal-direction convention. If the image contour represents a normal section of the interface, and the curvature in the orthogonal normal section remains unchanged between the states being compared, the pressure change can be related to the change in sectional curvature by $\delta p\simeq\sigma\,\delta\kappa_\parallel$. Pressure therefore depends on the spatial length scale of the shape change as well as its amplitude.

Let $h$ denote the liquid-film thickness and $U_{\mathrm{rel}}$ be the local velocity difference across the film. If this velocity difference occurs over the film thickness, the shear-stress scale is
\begin{equation}
\tau_0\sim\frac{\mu U_{\mathrm{rel}}}{h}.
\label{eq:si:shearscale}
\end{equation}
For a fixed surface area $A_{\mathrm s}$ and orientation, the scales of the change in pressure force and the shear force are $|\delta F_p|\sim|\delta p|A_{\mathrm s}$ and $F_\tau\sim\tau_0A_{\mathrm s}$, respectively. The resultant force is obtained by integrating the stresses over the same cell surface. If a capillary-force expression already combines the surface-tension force along the contact line and the pressure force, the pressure contribution must not be added again.

Equations~\eqref{eq:si:laplacepressure} and~\eqref{eq:si:shearscale} identify the quantities needed to estimate pressure and viscous loading; they are not measurements of forces in this study. A planar optical contour does not determine the second principal curvature. In addition, the velocity profile near a clean interface with low tangential stress need not have a simple linear gradient. Thus, $\mu\Ub/h$ cannot in general be equated with the wall shear stress.

A surface-tension force is not necessarily the dominant mechanism even when a bubble is involved in detachment. Vandereydt et al.\ reported cell removal by lubrication flow and localized shear generated by a bubble moving away from a substrate~\citep{SI-Vandereydt2025}. The bubble-free control and the observed detachment near the rear interface in the present study support localized interfacial loading. They do not, however, isolate the contributions of surface-tension force, pressure, and shear.
The observation of final detachment near the rear interface does not exclude prior effects of the liquid film beneath the bubble body. Increasing bubble length may alter both the interval between passage of the front and rear interfaces and the time available for film evolution.

\Needspace{6\baselineskip}
\subsection{Adhesion resistance between the cell layer and substrate}
\label{sec:si:adhesion}
Ma et al.\ applied micropipette suction for 20~ms to individual A549 cells and measured detachment fractions at applied forces of 3.4, 7.0, 10.2, and 14.0~\textmu{}N~\citep{SI-Ma2021}. The response depended on culture duration and substrate, so these values are not universal detachment thresholds for A549 cells. The 0.71--7.1~\textmu{}N scale in Eq.~\eqref{eq:si:forceestimate} is of the same order of magnitude as some of those applied forces. However, this comparison relates an upper-bound scale based on an assumed contact-line length to suction loading on a single cell. It does not establish that the resistance of the cell layer in this study was exceeded.

Resistance to shear-induced detachment also depends on liquid composition. Using fibroblasts and other cells, Fuhrmann et al.\ showed that divalent cations and the extracellular matrix affect adhesion strength and cell deformation during detachment~\citep{SI-Fuhrmann2014}. Divalent-cation adjustment can also regulate substrate adhesion and cell--cell adhesion separately~\citep{SI-Ohnuma2014}. Thus, PBS may affect cell adhesion resistance as well as interactions with the gas--liquid interface. Comparisons must distinguish single-bond rupture forces, single-cell detachment forces, and the detachment resistance of cohesive cell layers.

When cell-layer detachment is treated as interfacial crack propagation, the energy supplied per unit detached area, $\mathcal G$, is compared with the effective detachment resistance, $\SIGamma$. Both quantities have units of J/m$^2$, and the propagation condition is $\mathcal G\geq\SIGamma$. For a cohesive biological layer, Yan et al.\ used capillary peeling of biofilms to estimate the adhesion energy between the biofilm and its substrate~\citep{SI-Yan2018}. For the cell layer studied here, load direction and the work supplied for detachment are relevant in addition to force magnitude. The present measurements do not establish the relative magnitudes of surface-tension force, shear force, and adhesion resistance.

Cell--substrate adhesion and cohesion within the cell layer must also be distinguished. Sheet-like detachment is consistent with separation from the substrate while some cell--cell connections remain intact; fragmentation may also involve failure within the layer. Because the loading direction and extent differ, the observed morphology alone cannot rank the two failure resistances.
\Needspace{6\baselineskip}
\subsection{Post-detachment transport and changes caused by interfacial coverage}
\label{sec:si:transport}
Tracking the same bubble showed that further detachment became less pronounced downstream after trapped cells accumulated near the rear interface (Video~\ref{video:si:tracking}). Trapped cells interposed between the gas--liquid interface and the remaining attached layer may alter the formation and orientation of contact lines acting directly on that layer. The surface-tension force scale in Section~\ref{sec:si:cellcontact} is $F_{\sigma,0}=\sigma\ell_{\mathrm{cl}}$, whereas the force component in the detachment direction depends on contact-line orientation and contact angle. If changes in contact-line length or orientation reduce that component, direct capillary loading can weaken even at unchanged surface tension. This interposition mechanism does not require Marangoni stresses or film thickening, although force transmission through the trapped cells may remain.

Particle coverage can also change the liquid film. In a suspension of PMMA particles in glycerol flowing through a circular tube, Yu et al.\ observed accumulation near a stagnation ring at the bubble rear, followed by coverage spreading toward the front. The film in the partially covered region was approximately twice as thick as in the clean region and readjusted to approximately $2^{2/3}$ times the clean-film thickness after full coverage~\citep{SI-Yu2017}. Their analysis assumed the same surface tension as in the particle-free liquid and explained thickening through changes in interfacial mobility and film flow. Particle coverage therefore cannot be interpreted solely as a decrease in surface tension, and these thickness ratios cannot be directly transferred to cell layers in square channels.

Adsorption of soluble biological components is distinct from the physical interposition of trapped cells. Proteins in solution can adsorb at a gas--liquid interface and form a film~\citep{SI-Han2021}; in bovine serum albumin (BSA) solutions, the adsorbed layer, pH, and bubble history affect film drainage and stability~\citep{SI-Gawel2021}. If adsorption decreases surface tension, the surface-tension force scale decreases for a fixed contact-line length and orientation. This effect differs from Marangoni stresses caused by spatial gradients in surface tension. These studies do not establish the presence of soluble components at the same compositions or concentrations in the PBS used here.

A nonuniform concentration of adsorbed molecules can generate a tangential surface-tension gradient. For distance $s$ along the interface, the Marangoni stress scales as
\begin{equation}
\tau_{\mathrm M}=\left|\frac{\partial\sigma}{\partial s}\right|
\sim\frac{|\Delta\sigma|}{\ell_s},
\qquad
\frac{\tau_{\mathrm M}}{\tau_0}\sim
\frac{|\Delta\sigma|h}{\mu U_{\mathrm{rel}}\ell_s},
\label{eq:si:marangoni}
\end{equation}
where $\ell_s$ is the distance over which surface tension varies and $\tau_0$ is the viscous stress scale in Eq.~\eqref{eq:si:shearscale}. Interfacial mobility depends on the nonuniformity and spatial scale of adsorption, not only on coverage. In a 200~\textmu{}m square channel, Mori et al.\ reported surfactant accumulation toward the rear and film-thickness changes across the boundary between clean and low-mobility regions~\citep{SI-Mori2024}. In the same system, rear curvature depended strongly on coverage~\citep{SI-Igarashi2025}. Simulations in circular tubes have shown Marangoni-induced film thickening and suppression of rear undulations at high Reynolds numbers~\citep{SI-Olgac2013,SI-Batchvarov2020}.

Film thickening or delayed rupture may reduce opportunities for the interface to contact and hold cell edges in the remaining attached layer, weakening the capillary action discussed in Section~\ref{sec:si:cellcontact}. Conversely, reduced interfacial mobility can increase velocity gradients within the film and strengthen viscous loading. Interfacial coverage therefore does not necessarily suppress detachment.

A connected detachment boundary can also form by coalescence of isolated detachment regions, and slower progression may reflect adhesion resistance or boundary geometry. Because coverage, dynamic surface tension, and tangential interfacial velocity were not measured, cessation of progression cannot be attributed solely to coverage or Marangoni stresses. The relation between these changes in loading and detachment progression is discussed in Section~\ref{sec:si:deformation_load}.

Coverage developing during the motion of one bubble must be distinguished from repeated loading by subsequent bubbles. Subsequent bubbles act on the remaining cell layer and detachment boundaries modified by earlier passages; these changes may contribute to the response to successive bubbles (Section~3.5 of the main text).
\Needspace{6\baselineskip}
\subsection{Interface deformation, interaction time, and detachment progression}
\label{sec:si:deformation_load}
The preceding discussion motivates a qualitative interpretation of rear-interface deformation and loading of the cell layer. For small deformations, the capillary restoring force of a gas--liquid interface can sometimes be approximated by an effective spring~\citep{SI-Tang2018}. Consider quasi-static deformation near a reference state, with approximately fixed geometry and deformation mode. If $\delta x$ and $\Delta F_{\mathrm{cap}}$ denote the magnitudes of the displacement and corresponding restoring-force increment, respectively, then
\begin{equation}
\Delta F_{\mathrm{cap}}\simeq k_{\mathrm{cap}}\delta x.
\label{eq:si:capillary_spring}
\end{equation}
The effective stiffness $k_{\mathrm{cap}}$ depends on surface tension, interface geometry, and boundary conditions; it is not the stiffness of a cell. Interface deformation and force are coupled even in noncontact interactions through a liquid film~\citep{SI-Bertin2021}. In the present system, resistance from the cell layer may deform the interface, while the restoring response may contribute to the load transmitted to the layer.

Loading duration may also influence detachment. Under steady shear, the detached fraction of cells has been reported to increase with time and approach a plateau even at constant stress~\citep{SI-Decave2002}. In bubble-induced particle removal, the time required for film drainage and three-phase contact formation has also been discussed~\citep{SI-GomezSuarez2001Particles}. Conversely, conditions have been reported in which these processes were not rate limiting and film thickness contributed to the speed dependence~\citep{SI-Aramrak2011}.

Here, a time-based hypothesis is considered for a stage in which interface deformation accumulates. Let $\ell$ be the streamwise extent of an effective interaction region moving with the bubble at speed $U$. The duration of its action at a fixed cell-layer position is approximated as $\Delta t\simeq\ell/U$. Assuming a constant deformation rate $v_{\mathrm{def}}$ during this interval gives
\begin{equation}
\delta x\simeq v_{\mathrm{def}}\frac{\ell}{U},
\qquad
\Delta F_{\mathrm{cap}}\simeq k_{\mathrm{cap}}v_{\mathrm{def}}\frac{\ell}{U}.
\label{eq:si:interaction_time}
\end{equation}
Here, $v_{\mathrm{def}}$ describes shape change after removal of interface translation and differs from the rear-interface speed $U_{\mathrm r}$ in Section~\ref{sec:si:individualflow}. If changes in $v_{\mathrm{def}}$ and $k_{\mathrm{cap}}$ between conditions can be neglected, decreasing speed at fixed $\ell$, or increasing $\ell$ at fixed speed, increases deformation and the corresponding restoring-force increment.

For the bubble-length effect, the streamwise film evolution described in Section~\ref{sec:si:filmthickness}~\citep{SI-Magnini2020} motivates the possibility that longer bubbles provide a larger effective interaction region $\ell$. This is an additional assumption: $\ell$ is not the full bubble length $\Lb$. The positive length--shape association in Section~\ref{sec:si:individualflow} is qualitatively consistent with this hypothesis, whereas the speed association weakened after adjustment for other conditions. A simple $1/U$ dependence is therefore not established.

As discussed in Section~\ref{sec:si:transport}, trapped cells and changes in the interfacial state may alter contact with and retention of cell edges, as well as the direction and distribution of transmitted loads. Progression of the main detachment region may cease if the local load becomes insufficient to sustain detachment. This interpretation concerns changes in the load effectively transmitted to the remaining attached layer and does not require a decrease in $k_{\mathrm{cap}}$ or surface tension. Neither $\ell$, $v_{\mathrm{def}}$, $k_{\mathrm{cap}}$, nor their changes with coverage were determined here, and the relation between $A_{\mathrm{det}}$ and $\delta x$ was not calibrated. Equations~\eqref{eq:si:capillary_spring}--\eqref{eq:si:interaction_time} therefore provide a qualitative hypothesis linking interface deformation and detachment progression, not an estimate of the total detachment force.

\FloatBarrier
\Needspace{10\baselineskip}
\section{Local efficiency and spatial morphology}
\label{sec:si:spatial}
\Needspace{6\baselineskip}
\subsection{Definitions of local detachment efficiency and connected regions}
Let $A_{\mathrm{adh},0}$ denote the initial area occupied by adherent cells and $A_{\mathrm{adh},N}$ denote the area after $N$ bubble passages. The local detachment efficiency was calculated as
\begin{equation}
\eta_N=100\frac{A_{\mathrm{adh},0}-A_{\mathrm{adh},N}}{A_{\mathrm{adh},0}}.
\label{eq:si:efficiency}
\end{equation}
Figures~\ref{fig:si:roi_velocity} and \ref{fig:si:roi_length} show the evolution of this quantity for all conditions in the bubble-speed and bubble-length series. Detachment onset varied among channels, so individual values are overlaid on the condition means. Efficiency expresses the detached area as a percentage of the initial adherent-cell area within the local field of view. Its measurement domain differs from that of the main detachment area, $\Aenv$, obtained from wide-field images.

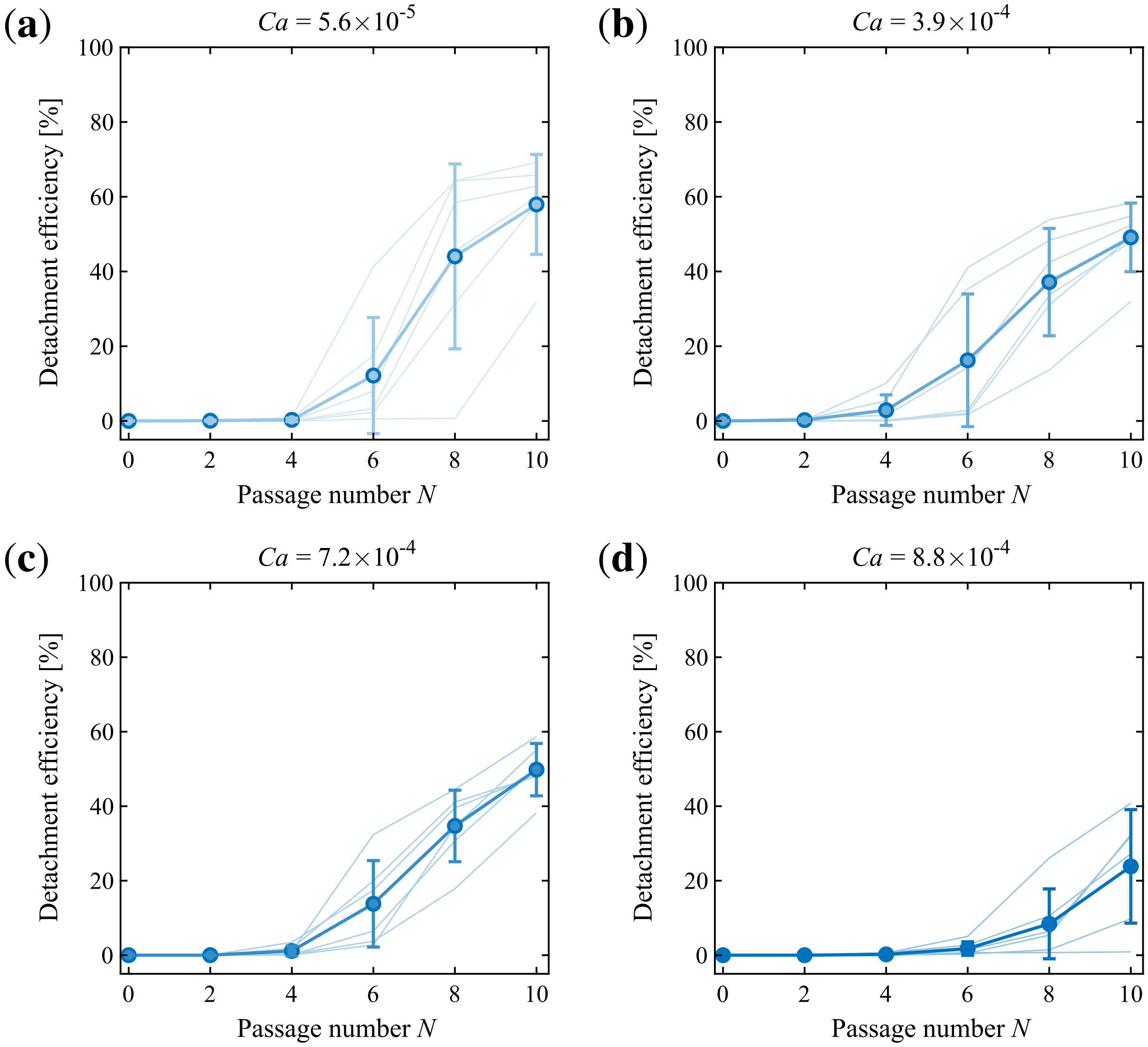
\SIfig{10.pdf}{Local detachment efficiency for all four conditions in the bubble-speed series: (a) $\Ca=5.6\times10^{-5}$, (b) $3.9\times10^{-4}$, (c) $7.2\times10^{-4}$, and (d) $8.8\times10^{-4}$. $\Dh=1$~mm and $\Lb=1.9$~mm, with $n=6$ independent channels per condition. Thin lines represent individual channels, thick lines and symbols indicate means, and bars indicate standard deviations. Lines connect the measurements at $N=0,2,4,6,8,10$.}{fig:si:roi_velocity}
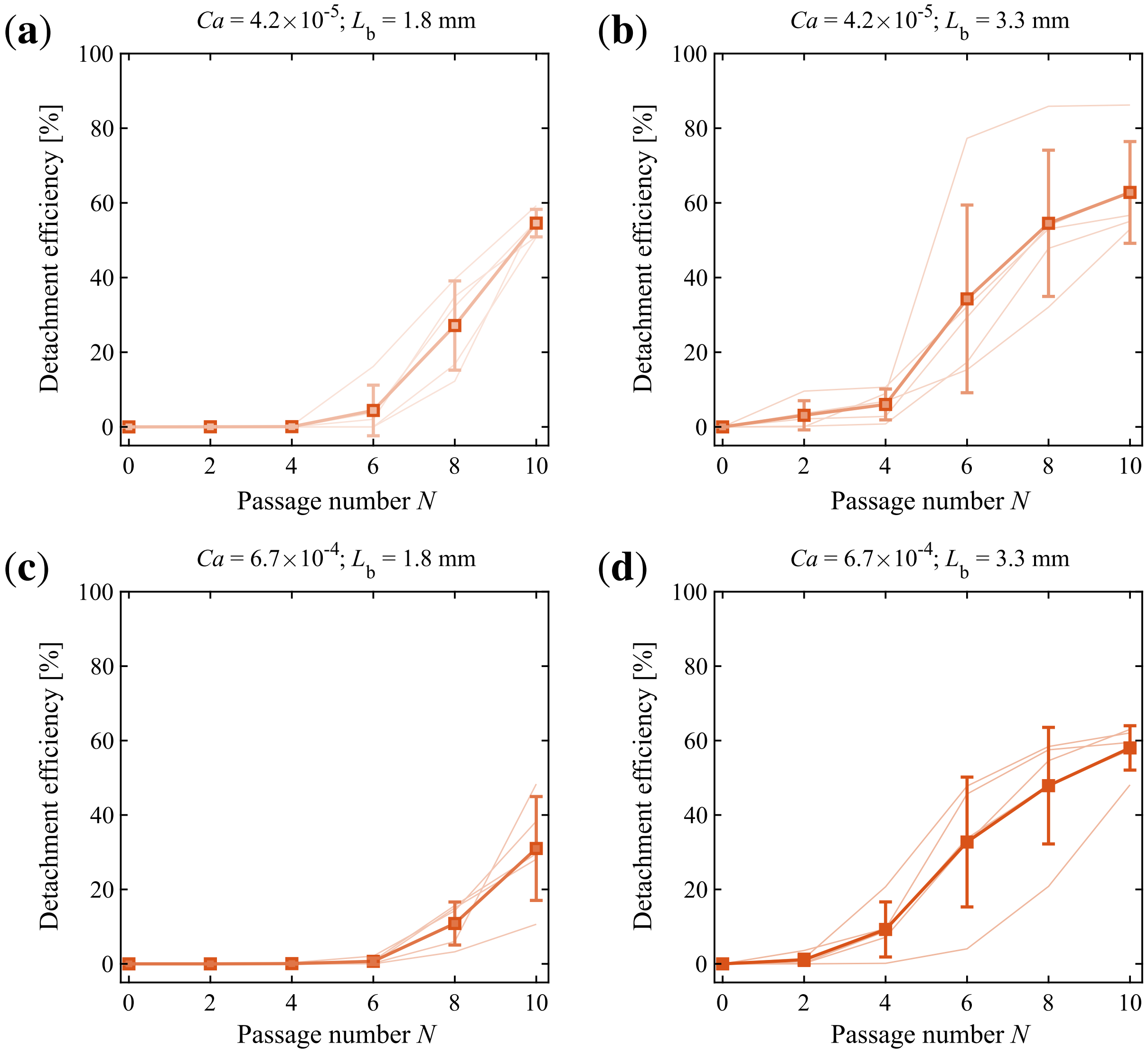
\SIfig{11.pdf}{Local detachment efficiency for all four conditions in the bubble-length series. The upper (a, b) and lower (c, d) rows correspond to $\Ca=4.2\times10^{-5}$ and $\Ca=6.7\times10^{-4}$, respectively. The left (a, c) and right (b, d) columns correspond to $\Lb=1.8$ and 3.3~mm, respectively, with $n=5$ independent channels per condition. Lines, symbols, and bars are defined as in Fig.~\ref{fig:si:roi_velocity}.}{fig:si:roi_length}

At $N=10$, the efficiencies in the bubble-speed series were $57.9\pm13.4\%$, $49.1\pm9.2\%$, $49.8\pm7.0\%$, and $23.8\pm15.2\%$ in ascending order of $\Ca$. The mean efficiency was lower at the highest $\Ca$, whereas the means for the two intermediate conditions were similar. In the bubble-length series, efficiencies for the short and long bubbles were $54.6\pm3.7\%$ and $62.8\pm13.6\%$ at low $\Ca$, and $31.0\pm14.0\%$ and $58.0\pm6.0\%$ at high $\Ca$. Mean efficiency was higher for longer bubbles at both $\Ca$ values, with a larger difference between short and long bubbles at high $\Ca$.

Isolated detachment regions were counted by applying eight-neighbor connectivity to the detachment mask and excluding components smaller than 30~pixels (approximately 714~\textmu{}m$^2$) and the largest connected component. Local detachment efficiency was calculated from the area before removal of the small components. In Fig.~5(a, c) of the main text, the mean region count and its standard deviation for each condition were divided by the maximum mean count for that condition. The count changes with the appearance, growth, and coalescence of detached regions and therefore does not directly quantify detached area. Because the largest component is excluded, a count of zero does not imply the absence of a detached region.

The efficiency increment $\Delta\eta$ and conditional detachment fraction $\Delta r$ over a two-bubble interval follow the definitions in Section~2.3 of the main text and were plotted at the interval start, $N$. The quantity $\Delta r$ is undefined when $\eta_N=100\%$.

\FloatBarrier

\Needspace{6\baselineskip}
\subsection{Length, equivalent width, and aspect ratio}
The streamwise distance between the two ends of the main detachment region in the wide-field images was denoted by $\Dend$. Equivalent width and aspect ratio were calculated as
\begin{equation}
\Weq=\frac{\Aenv}{\Dend},\qquad
\mathrm{AR}=\frac{\Dend}{\Weq}.
\label{eq:si:morphology}
\end{equation}
The equivalent width is an average width defined by area and length. These metrics were calculated separately for each channel before the condition means and standard deviations were obtained. Equivalent width and aspect ratio are undefined when $\Dend=0$. Figure~\ref{fig:si:morphology} shows the results at $N=10$, when a main detachment region had formed under all eight conditions.

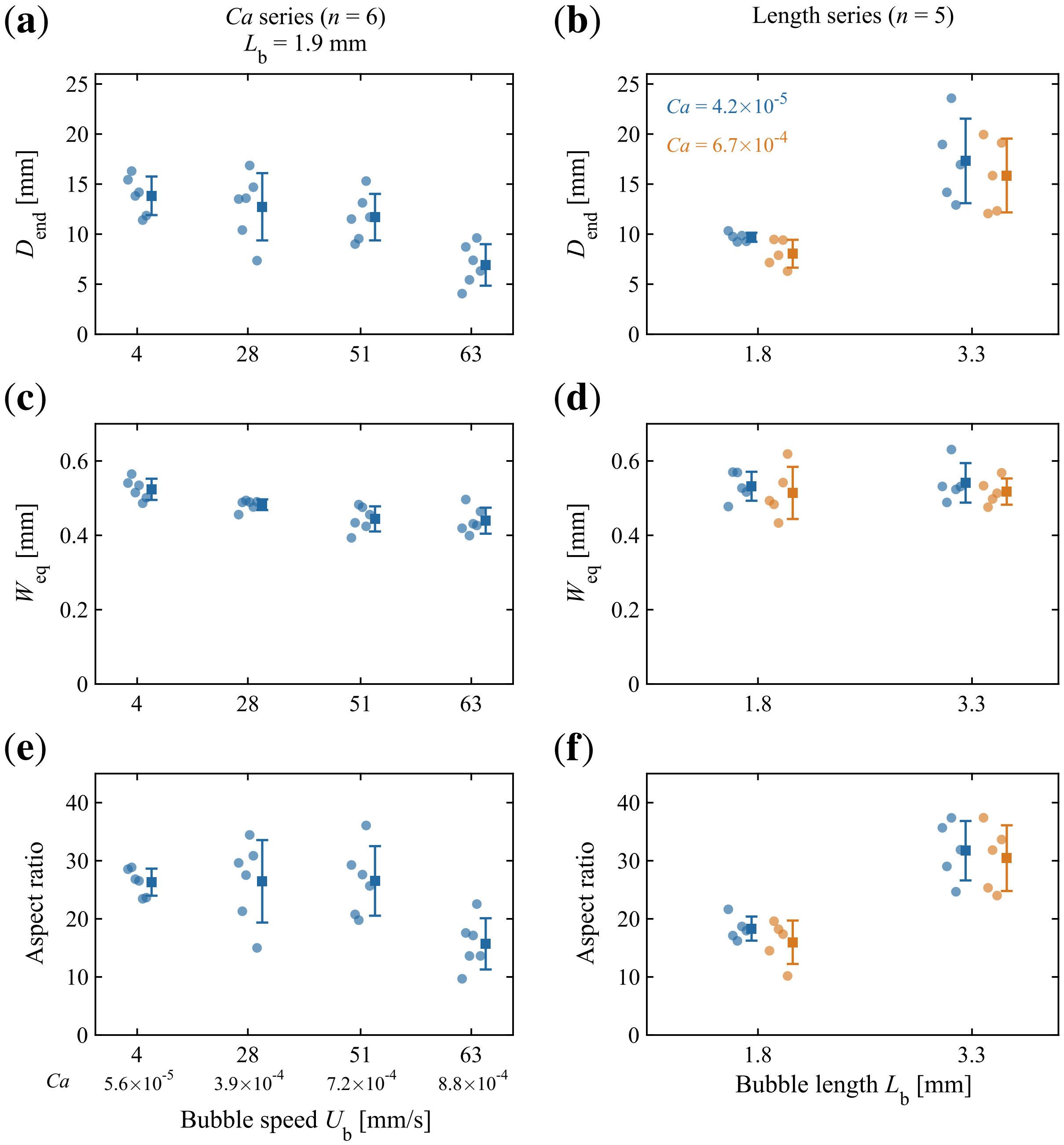
\SIfig{12.pdf}{Morphology of the main detachment region at $N=10$. The left (a, c, e) and right (b, d, f) columns show the bubble-speed series ($n=6$ independent channels per condition) and bubble-length series ($n=5$ per condition), respectively. The rows show (a, b) main detachment length, (c, d) equivalent width, and (e, f) aspect ratio. Small points represent individual channels; large symbols and bars indicate means $\pm$ standard deviations. Aspect ratios were also calculated for each channel before averaging.}{fig:si:morphology}

In the bubble-speed series, mean length decreased from 11.70 to 6.92~mm as $\Ca$ increased from $7.2\times10^{-4}$ to $8.8\times10^{-4}$. The aspect ratio decreased from 26.53 to 15.69. In contrast, the corresponding mean equivalent widths were similar, at 0.444 and 0.439~mm. Equivalent width also decreased between the lowest and highest $\Ca$, but the difference between the highest $\Ca$ and the next lower condition appeared mainly in length and aspect ratio.

In the bubble-length series, as bubble length increased from 1.8 to 3.3~mm, the main detachment length increased from 9.69 to 17.31~mm at low $\Ca$ and from 8.04 to 15.86~mm at high $\Ca$. The corresponding mean equivalent widths were 0.532 and 0.541~mm at low $\Ca$, and 0.514 and 0.518~mm at high $\Ca$. In this comparison, the larger detached area observed with longer bubbles was associated more strongly with streamwise elongation than with widening.

\FloatBarrier

\Needspace{6\baselineskip}
\subsection{Spatial width profiles and area centroids}
Let $x_{\min}$ and $x_{\max}$ denote the most upstream and downstream positions of the main detachment region, and let $w(x)$ denote its width at position $x$. The coordinates and widths were normalized as
\begin{equation}
\xi=\frac{x-x_{\min}}{x_{\max}-x_{\min}},\qquad
\omega(\xi)=\frac{w(x)}{W}.
\label{eq:si:widthprofile}
\end{equation}
Here, $W$ is the channel width, which was 1~mm in the bubble-speed and bubble-length series. The coordinates $\xi=0$ and 1 correspond to the upstream and downstream ends, respectively. Each channel profile was linearly interpolated onto 201 common normalized positions, and the mean and standard deviation were calculated at each position.

Figures~\ref{fig:si:profiles_velocity} and \ref{fig:si:profiles_length} show the profiles at $N=5,10$. Normalized coordinates were not defined for channels in which a main detachment region had not yet formed. The number of included channels is shown in each figure. At $N=5$, the numbers were 6, 6, 5, and 4 in ascending order of $\Ca$ for the bubble-speed series. In the bubble-length series, they were 5, 5, 3, and 4 for short and long bubbles at low $\Ca$, followed by short and long bubbles at high $\Ca$. All 44 channels were included at $N=10$.

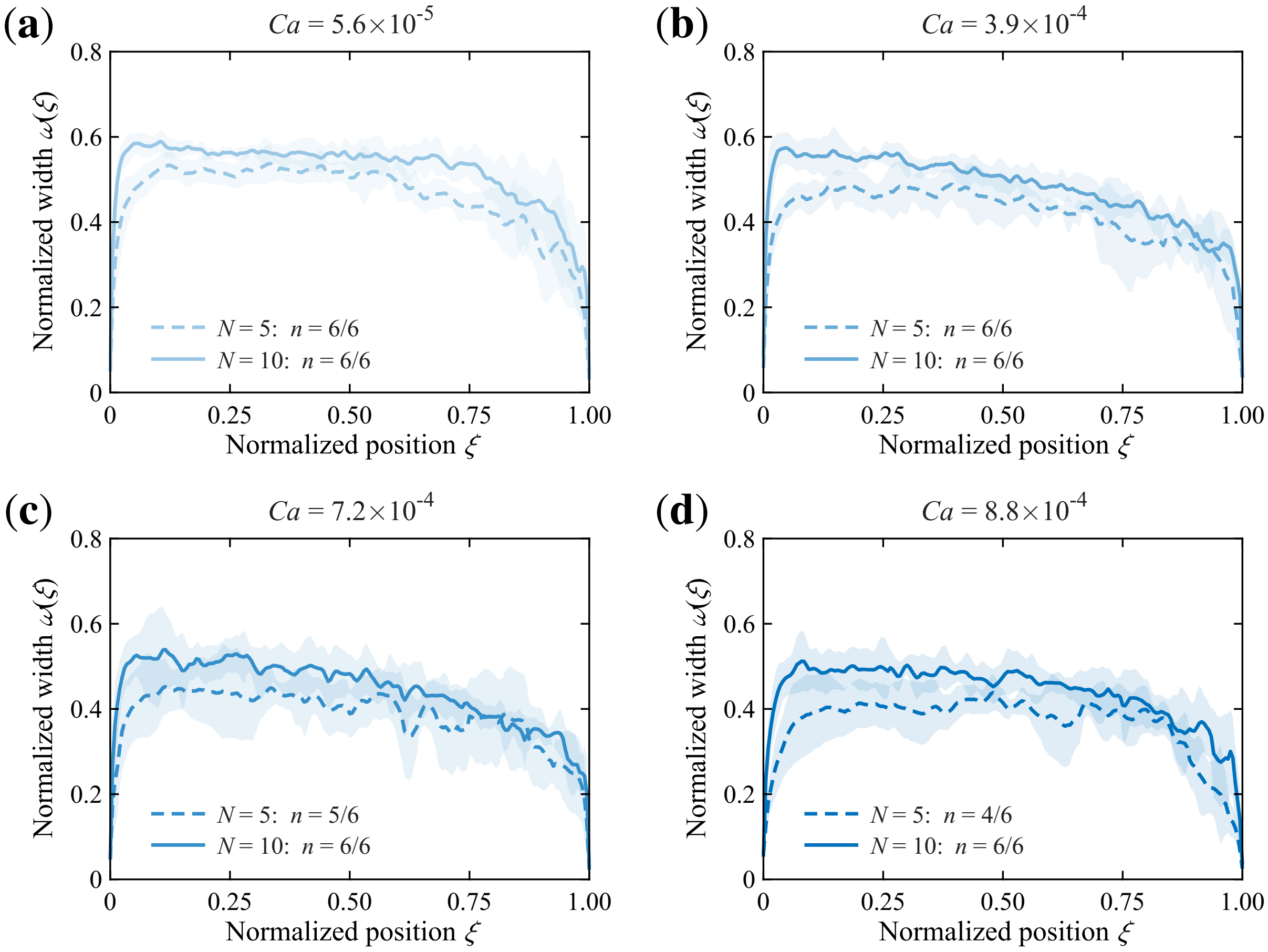
\SIfig{13.pdf}{Normalized width profiles for all four conditions in the bubble-speed series, comparing the main detachment region at $N=5,10$. Lines and shaded bands indicate the mean and standard deviation, respectively. In the legend, $n$ gives the number of channels with a definable main detachment region relative to the total number of channels. For some conditions, the number of included channels differs between $N=5$ and $N=10$.}{fig:si:profiles_velocity}
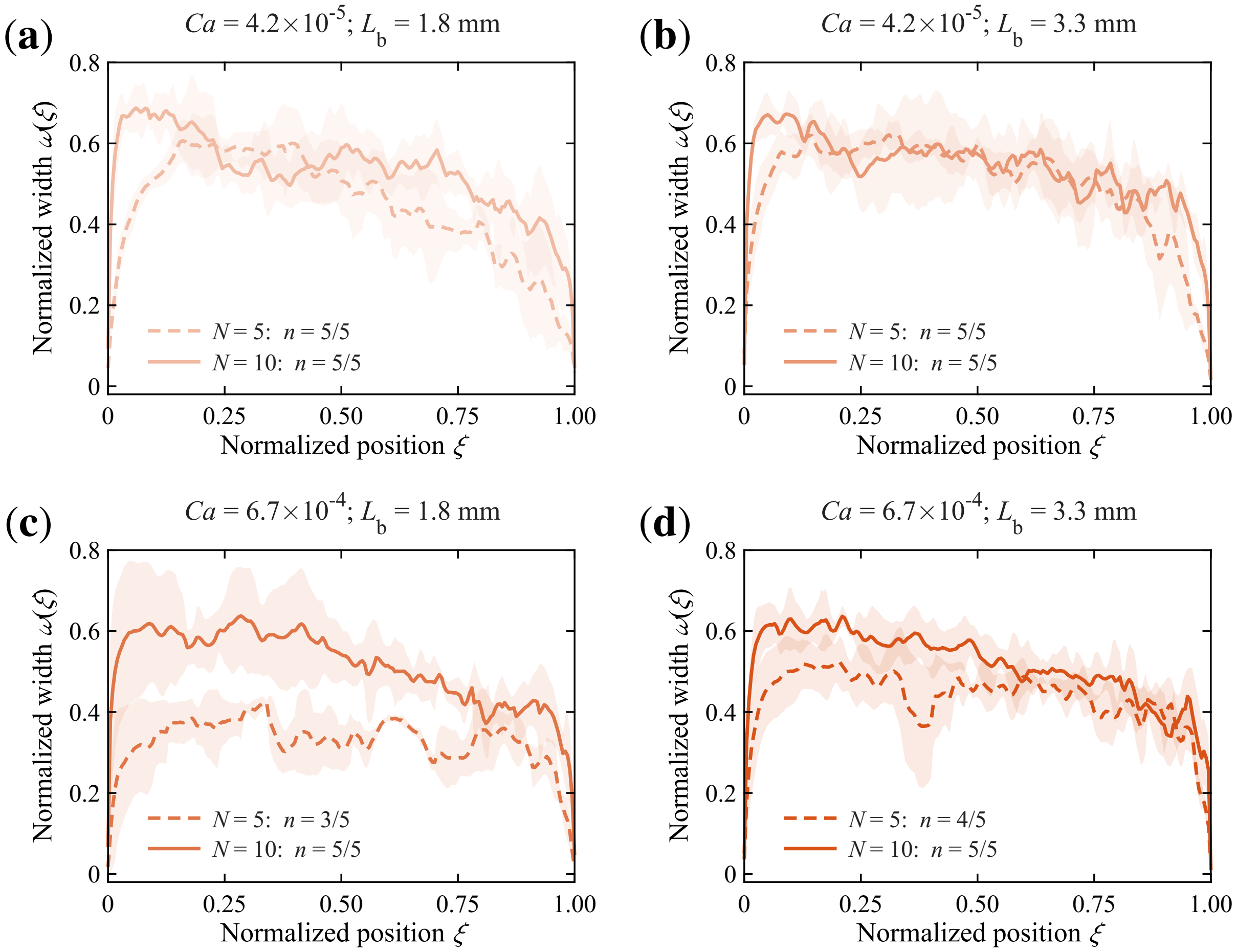
\SIfig{14.pdf}{Normalized width profiles for all four conditions in the bubble-length series. The upper and lower rows correspond to $\Ca=4.2\times10^{-5}$ and $\Ca=6.7\times10^{-4}$, respectively. The left and right columns show short and long bubbles, respectively. Lines, bands, and channel counts are defined as in Fig.~\ref{fig:si:profiles_velocity}.}{fig:si:profiles_length}

At $N=10$, the main detachment regions under all eight conditions tended to be wider upstream and to taper toward the downstream end. In the bubble-length series, normalized width profiles were broadly similar for short and long bubbles.

The area centroid summarizes whether the area is concentrated toward the upstream or downstream end of each region. Using the same normalized coordinate as the width profiles, its discrete value was calculated before profile interpolation as
\begin{equation}
\bar\xi=\frac{\sum_i\xi_i n_i}{\sum_i n_i},\qquad
\xi_i=\frac{i}{L_{\mathrm{px}}-1},\quad i=0,\ldots,L_{\mathrm{px}}-1,
\label{eq:si:centroid}
\end{equation}
where $n_i$ is the number of detached pixels in column $i$ and $L_{\mathrm{px}}$ is the number of columns from the upstream to downstream endpoint, inclusive. This normalization uses the endpoint separation rather than the column count. Figure~\ref{fig:si:centroid} summarizes the normalized area centroids.

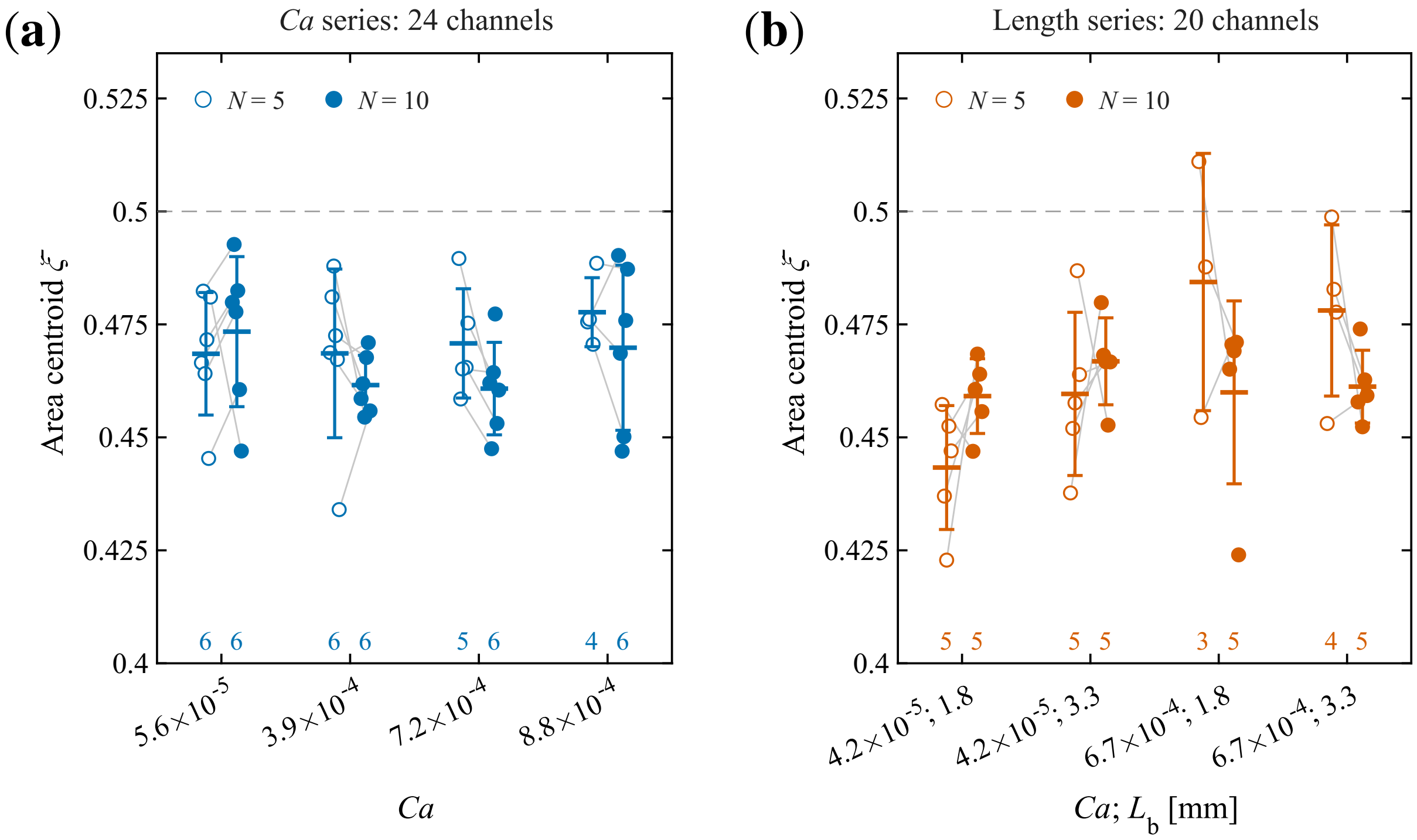
\SIfig{15.pdf}{Normalized area centroids of the main detachment region in (a) the bubble-speed series and (b) the bubble-length series. Open and filled circles denote $N=5$ and $N=10$, respectively; thin lines pair measurements from the same channel. Circles show individual channels; thick horizontal ticks and vertical bars indicate means and standard deviations, respectively. The horizontal line at $\bar\xi=0.5$ denotes the midpoint between the two region endpoints. All 24 bubble-speed-series and 20 bubble-length-series channels are shown at $N=10$; only the 21 and 17 channels with a formed region have defined centroids at $N=5$. The six unpaired $N=10$ measurements are not zero-valued $N=5$ centroids.}{fig:si:centroid}

At $N=10$, $\bar\xi$ ranged from 0.424 to 0.493 across all 44 channels, indicating upstream-biased area in agreement with the width profiles. At $N=5$, a centroid could be defined for 21 of 24 bubble-speed-series channels and 17 of 20 bubble-length-series channels; the other six channels were retained as unformed regions, not assigned a zero centroid. Among the 38 paired channels, $\bar\xi$ increased in 18 and decreased in 20. These increases and decreases describe changes in the relative area distribution within coordinates normalized by each region's endpoints at each passage number, rather than centroid displacement in laboratory coordinates. A centroid below 0.5 does not imply that width decreases monotonically at every position or that the upstream endpoint is fixed.

\FloatBarrier

\Needspace{10\baselineskip}
\section{Changes during repeated bubble passages}
\label{sec:si:history}
For the main detachment area and length, the increments over the early interval ($N=0$--5) and the late interval ($N=5$--10) were each divided by 5 to obtain interval-averaged increments per bubble. The increments themselves, rather than their ratios, were compared so that channels with zero early increments could be included (Fig.~\ref{fig:si:history}). All 24 bubble-speed-series, 20 bubble-length-series, and 18 channel-size-series channels were included. For all 11 conditions across the bubble-speed, bubble-length, and channel-size series, the mean increments in both area and length were larger in the late interval than in the early interval.

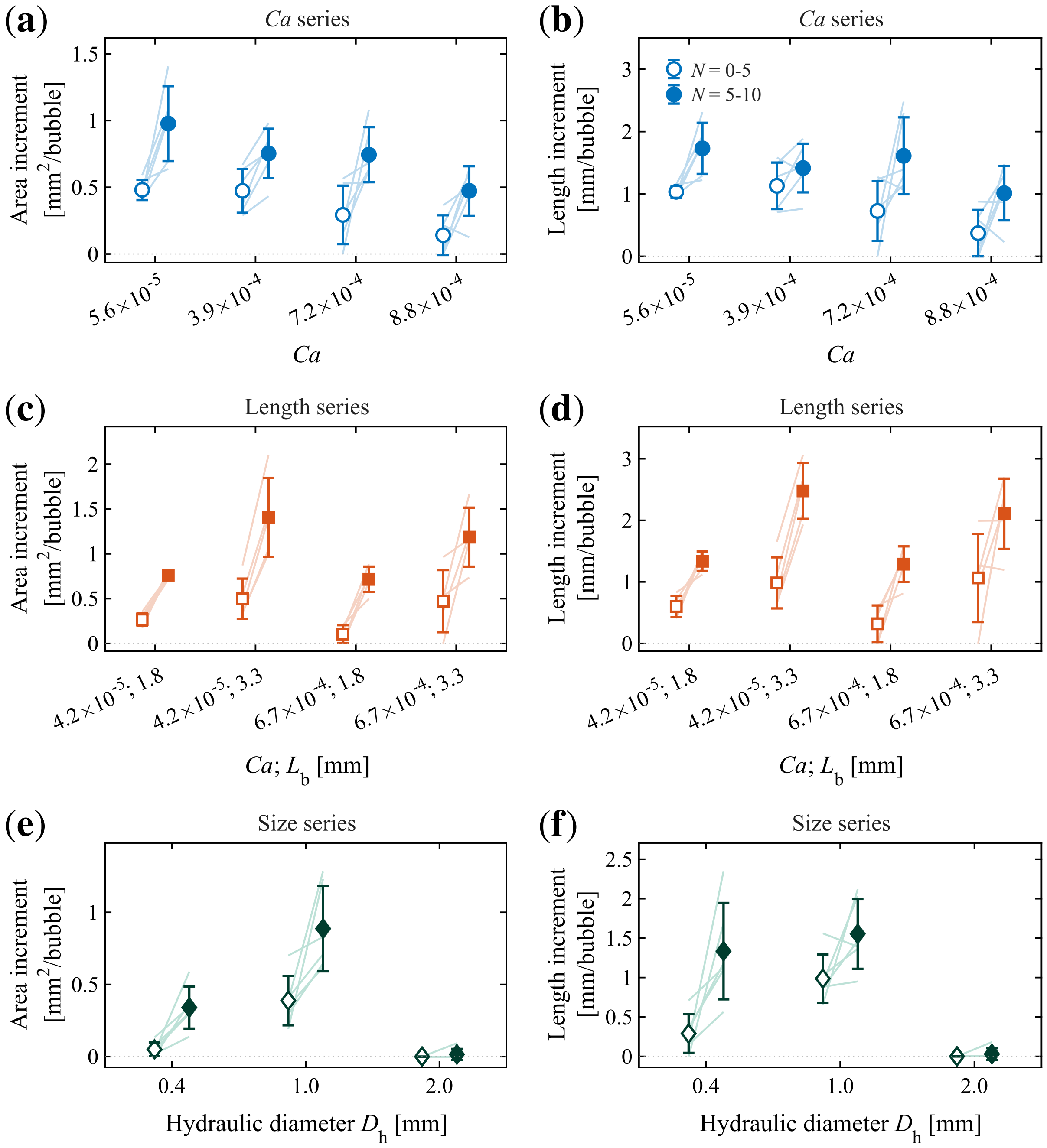
\SIfig{16.pdf}{Early- and late-interval detachment increments for each condition. The left and right columns show interval-averaged increments per bubble in area and length, respectively. Rows show the bubble-speed, bubble-length, and channel-size series, from top to bottom. Open symbols represent $N=0$--5 and filled symbols represent $N=5$--10. Thin lines connect values from the same channel. Large symbols and bars indicate means $\pm$ standard deviations. There were $n=6$ independent channels per condition in the bubble-speed and channel-size series and $n=5$ per condition in the bubble-length series. Means include zero increments.}{fig:si:history}

These interval increments combine the formation of the main detachment region with its subsequent propagation. For any one condition and passage number, the mean length can be decomposed as
\begin{equation}
\langle\Dend\rangle=P(\Dend>0)\,\langle\Dend\mid\Dend>0\rangle.
\label{eq:si:formation}
\end{equation}
This identity expresses the overall mean as the product of the fraction of channels with a formed main region and the mean length among those channels. When no region has formed, the overall mean is zero and the conditional mean is undefined. As an additional check, restricting the interval comparison to regions already formed at $N=5$, the late length increment exceeded the early increment in 17 of 21 bubble-speed-series channels, 16 of 17 bubble-length-series channels, and 10 of 11 channel-size-series channels. Thus, the tendency toward larger late-interval length increments was not attributable solely to channels in which a main region first appeared after $N=5$.

To express the area-increment decomposition in Section~3.5 of the main text using the two endpoint values, let $A_j=\Aenv(N_j),D_j=\Dend(N_j),W_j=\Weq(N_j)$ ($j=1,2$) denote the main detachment area, length, and equivalent width at each endpoint. For $D_j>0$, $A_j=D_jW_j$, giving
\begin{align}
\Delta A_{\mathrm{env}}&=D_2W_2-D_1W_1\notag\\
&=\underbrace{\frac{W_1+W_2}{2}(D_2-D_1)}_{\text{length-change component}}
+\underbrace{\frac{D_1+D_2}{2}(W_2-W_1)}_{\text{equivalent-width-change component}}.
\label{eq:si:decomposition}
\end{align}
Setting $N_1=5,N_2=10$ and dividing each component by 5 gives the per-bubble components in Fig.~6(c) of the main text. These geometric increments may include both boundary advance and changes caused by previously isolated detachment regions becoming connected to the main region. For channels with $D_j>0$ at both endpoints and $\Delta A_{\mathrm{env}}>0$---21 of 24 in the bubble-speed series, 17 of 20 in the bubble-length series, and 11 of 18 in the channel-size series (49 in total)---the median fraction of the area increment assigned to the length-change component was 84.0\%. If width decreases, the width-change component is negative, and the length-change fraction can exceed 100\%.

\FloatBarrier
\Needspace{10\baselineskip}
\section{Selection and interpretation of scaling variables}
\label{sec:si:combinations}
\Needspace{6\baselineskip}
\subsection{Combinations of input variables and prediction errors}
\label{sec:si:input_combinations}
The cumulative input is defined as $\SIPi_N=Nr^a\Ca^c$, where $r=\Lb/\Dh$ is the relative bubble length. Seven combinations of $N,r,\Ca$ were compared: three single-variable inputs, three two-variable inputs, and one three-variable input. This comparison examined how the number of bubble passages, relative bubble length, and ratio of viscous to capillary effects contribute to the description of the response. The analysis covered 44 independent channels under 8 conditions in the bubble-speed and bubble-length series. For efficiency, 40 condition means at $N=2,4,6,8,10$ were used. For dimensionless length, 16 condition means at $N=5,10$ were used. Individual zero values were included in the condition means.

Each candidate input was expressed as a product of powers. A Weibull-type function was fitted to efficiency, and a power law was fitted to length. Each condition mean was equally weighted. The sum of squared residuals was minimized on the original scale for efficiency and on the logarithmic scale for length. For candidates containing $N$, the exponent of $N$ was fixed at 1. For candidates without $N$, the exponent of the first included variable in the order $r,\Ca$ was fixed at 1. This normalization removed the scale ambiguity between the input exponents and the response exponent. The signs of the exponents were not constrained in this comparison. A decreasing response was also allowed for the $\Ca$-only candidate.

\begin{figure}[htbp]
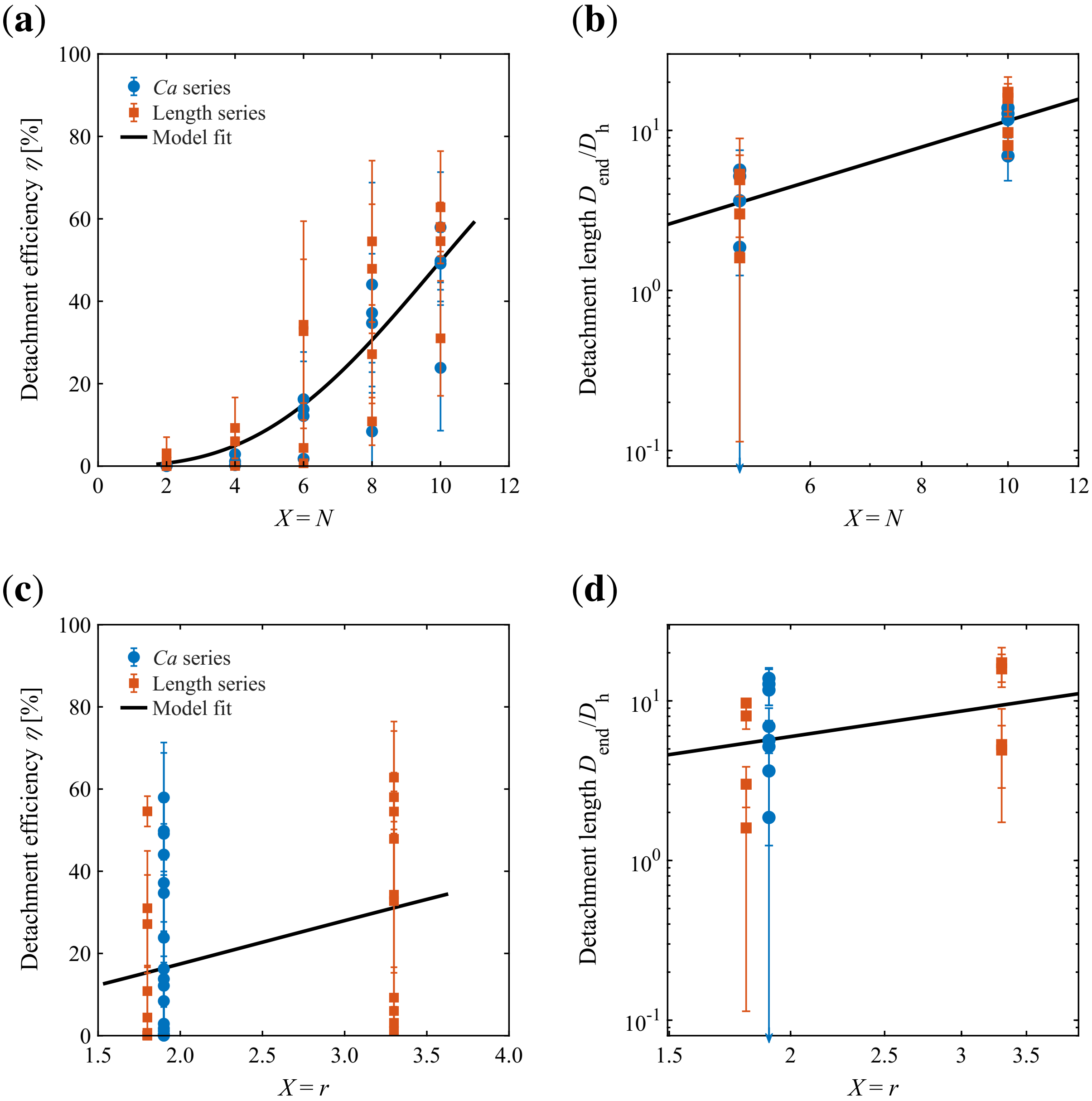
\centering
\SIGraphic[width=\linewidth]{17.pdf}
\caption{Responses described by single-variable inputs: (a, b)~passage number $N$ and (c, d)~length ratio $r$. The left and right columns show efficiency and dimensionless length, respectively. Blue circles and orange squares denote condition means for the bubble-speed and bubble-length series, respectively. Error bars show the standard deviation among independent channels ($n=6,5$ per condition, respectively). Curves were fitted independently to each response, using 40 efficiency means and 16 length means. The length panels use logarithmic axes. Downward arrows indicate lower error-bar endpoints that cannot be displayed because the mean minus the standard deviation is zero or negative.}
\label{fig:si:combo_single}
\end{figure}

\begin{figure}[htbp]
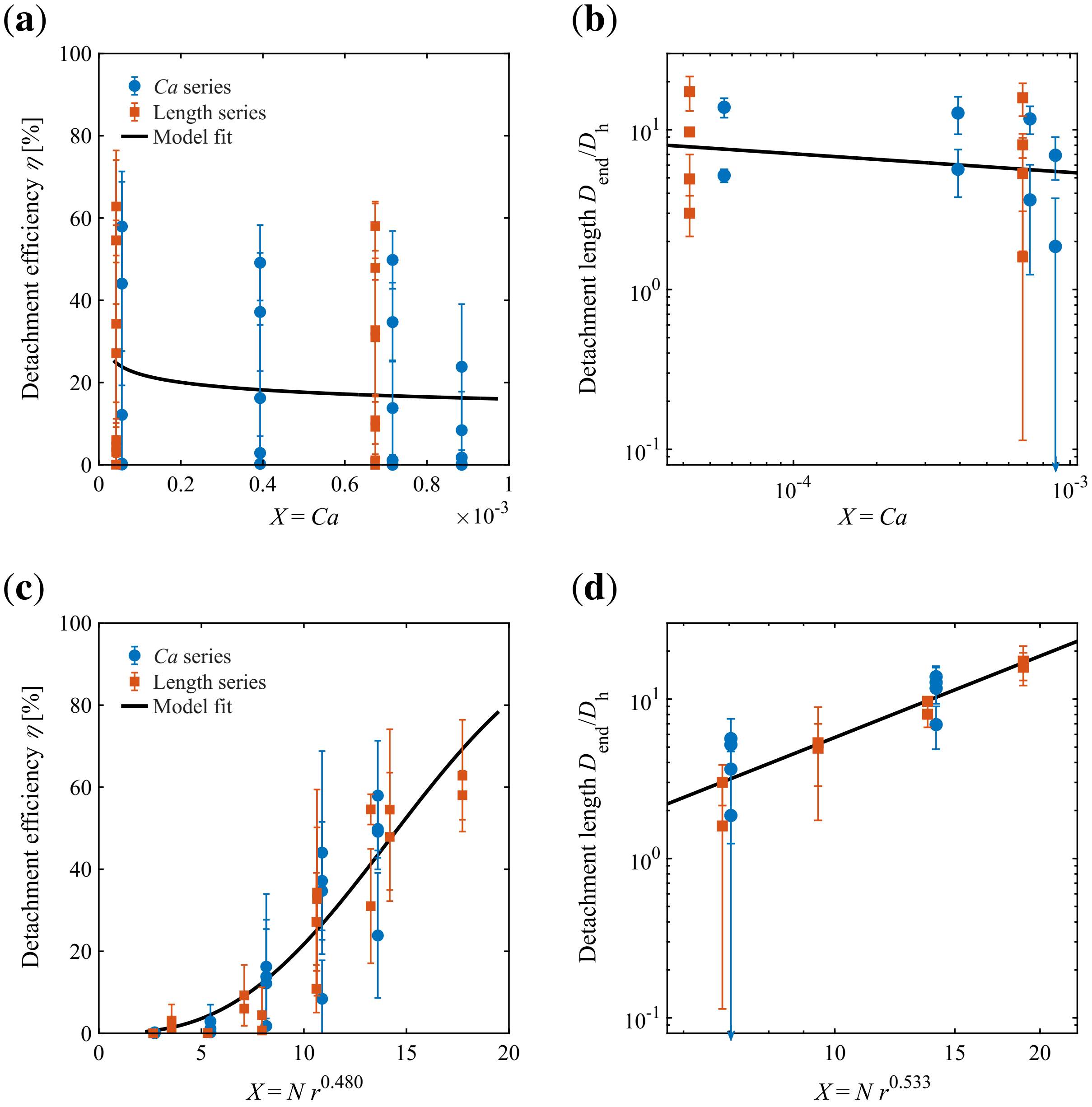
\centering
\SIGraphic[width=\linewidth]{18.pdf}
\caption{Comparison of input variables: (a, b)~$\Ca$ and (c, d)~passage number $N$ combined with length ratio $r$. The left and right columns show efficiency and dimensionless length, respectively. Input exponents were estimated independently for efficiency and length. For the $N,r$ input, the estimated exponents of $r$ were 0.480 and 0.533, respectively. Symbols, error bars, and logarithmic-axis conventions are as in Fig.~\ref{fig:si:combo_single}.}
\label{fig:si:combo_ca_nr}
\end{figure}

\begin{figure}[htbp]
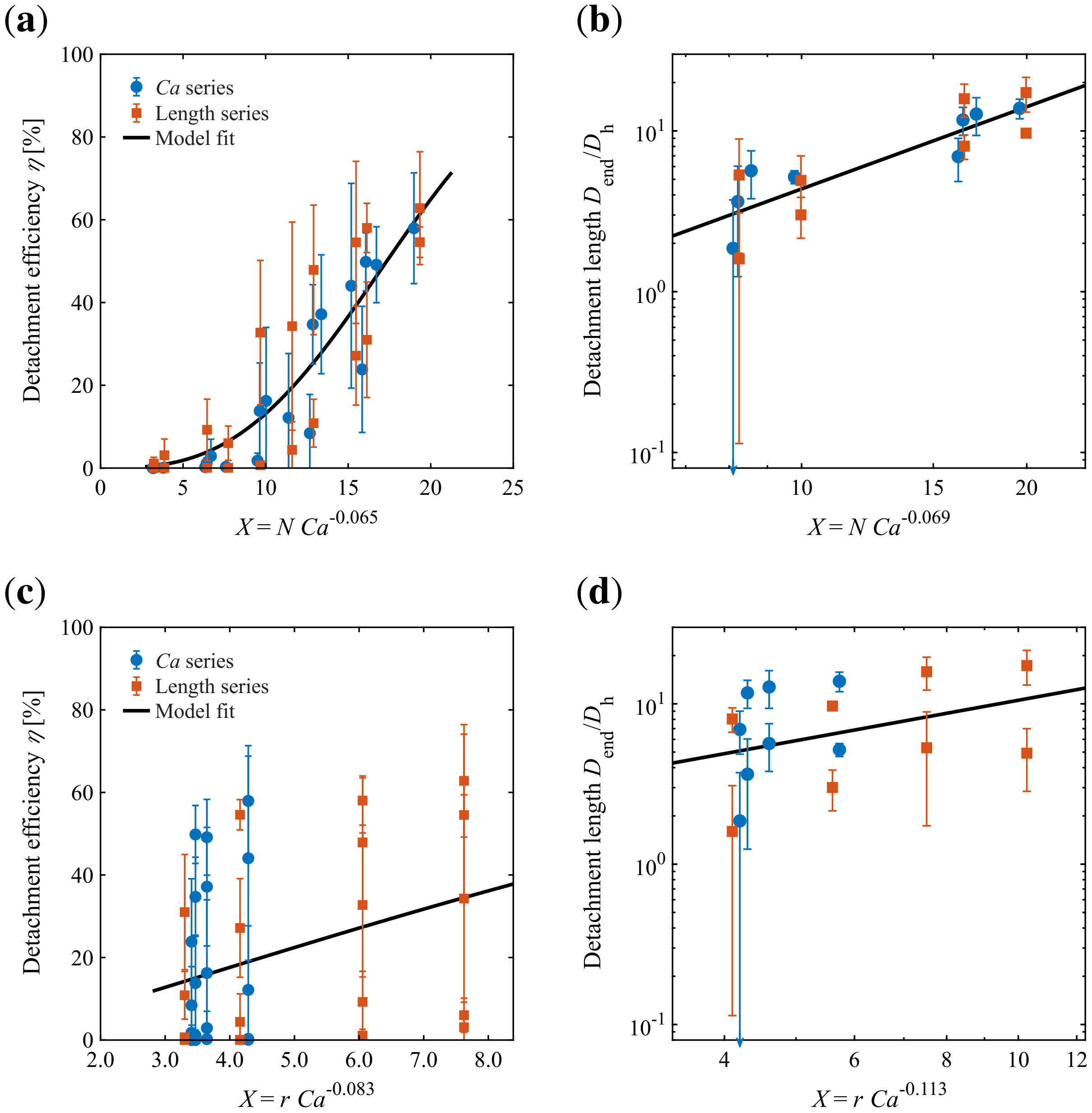
\centering
\SIGraphic[width=\linewidth]{19.pdf}
\caption{Comparison of two-variable inputs: (a, b)~passage number $N$ combined with $\Ca$ and (c, d)~length ratio $r$ combined with $\Ca$. The left and right columns show efficiency and dimensionless length, respectively. In (c, d), the exponent of $r$ was fixed at 1. Even with both flow variables included, omitting $N$ places measurements at different passage numbers under a given flow condition at the same horizontal coordinate. Symbols, error bars, and logarithmic-axis conventions are as in Fig.~\ref{fig:si:combo_single}.}
\label{fig:si:combo_two}
\end{figure}

Input exponents were estimated separately for efficiency and length (Figs.~\ref{fig:si:combo_single}--\ref{fig:si:combo_three}). The common-input model in the main text, which applies the efficiency-derived input exponents to length without changing them, is evaluated in Section~\ref{sec:si:parameter_estimation}.

The resulting fits and predictions were assessed using the mean absolute error (MAE):
\begin{equation}
\mathrm{MAE}=\frac{1}{M}\sum_{j=1}^{M}|\widehat y_j-y_j|.
\label{eq:si:mae}
\end{equation}
Here, $M$ is the number of condition means evaluated, $y_j$ is the observed condition mean, and $\widehat y_j$ is the corresponding model value. The MAE for efficiency is expressed in percentage points, whereas the MAE for dimensionless length is dimensionless. Regression minimized the sum of squared residuals; MAE was then used to compare the resulting fits.

In addition to evaluating the fit to all conditions, leave-one-condition-out cross-validation was performed. Measurements at all passage numbers for one condition were withheld together, the input exponents and response parameters were re-estimated from the remaining 7 conditions, and the withheld condition was predicted. This procedure was repeated for all 8 conditions.

\FloatBarrier

Candidates without $N$ could not represent changes with passage number under fixed flow conditions and produced larger MAEs. Adding $r$ to $N$ reduced the MAEs for both responses. The three-variable expression gave the lowest fitting MAE for efficiency, whereas the two-variable expression containing $N,r$ gave the lowest cross-validation MAE for both responses. The three-variable expression was adopted to organize the differences associated with bubble speed, bubble length, and passage number described in Sections~3.3--3.5 of the main text using a common dimensionless input containing $N,r,\Ca$.

\begin{figure}[htbp]\centering
\begingroup\small
\captionof{table}{Input-variable combinations and MAE. Input exponents were estimated separately for each response. ``Fit'' denotes the MAE evaluated on all points used for parameter estimation. ``Held out'' denotes the MAE from leave-one-condition-out cross-validation.}
\label{tab:si:models}
\begin{tabular}{@{}lrrrr@{}}\toprule
&\multicolumn{2}{c}{Efficiency MAE [percentage points]}&\multicolumn{2}{c}{Length MAE [--]}\\
Input&Fit&Held out&Fit&Held out\\\midrule
$N$&7.70&8.71&2.18&2.50\\
$r$&17.62&17.81&4.06&4.10\\
$\Ca$&18.71&19.44&4.06&4.10\\
$N,r$&6.22&7.23&1.39&1.67\\
$N,\Ca$&7.21&9.22&2.04&2.81\\
$r,\Ca$&17.53&18.15&4.08&4.14\\
$N,r,\Ca$&5.74&7.65&1.54&2.81\\\bottomrule
\end{tabular}
\endgroup
\par\bigskip
\SIGraphic[width=\linewidth]{20.pdf}
\caption{Comparison using the three variables $N,r,\Ca$. The estimated input exponents were (a) $a=0.423,c=-0.0538$ for efficiency and (b) $a=0.493,c=-0.0556$ for length. Both panels use the same candidate variables, but the input exponents are not shared. Symbols, error bars, and logarithmic-axis conventions are as in Fig.~\ref{fig:si:combo_single}.}\label{fig:si:combo_three}
\end{figure}

\FloatBarrier
\FloatBarrier
\Needspace{6\baselineskip}
\subsection{Film redistribution and physical interpretation of the scaling exponents}
\label{sec:si:physical_scaling}

For the cumulative index $\SIPi_N=Nr^a\Ca^c$ used in the main text, let $r=\Lb/\Dh$ and let $q=r^a\Ca^c$ denote the empirical effective input per bubble. The logarithmic differential
\begin{equation}
\dd\ln q=a\,\dd\ln r+c\,\dd\ln\Ca
\label{eq:si:sensitivity}
\end{equation}
expresses the sensitivity of the input to relative changes in each variable. With the estimated values $a=0.423426$ and $c=-0.053826$, doubling $r$ increases $q$ by a factor of approximately 1.34, whereas doubling $\Ca$ changes $q$ by a factor of approximately 0.963, with other conditions fixed. Starting from established thin-film models, the following analysis identifies the assumptions needed to relate film evolution to this positive length dependence and weak negative $\Ca$ dependence.

\paragraph{Established thin-film conservation law and time scales.}
For long bubbles in square channels, liquid moves from the thin film near the wall center toward the corners, causing film thickness to vary with distance from the front interface~\citep{SI-Magnini2020}. Following the established model, consider a thin-film region away from the front and rear ends, with transverse coordinate $y$, wall-normal coordinate $z$, and film thickness $h(y,t)$. The film is assumed to be thin, interfacial slopes small, and flow viscosity-dominated, with no slip at the wall and zero tangential stress at a clean gas--liquid interface. Variations in flux driven by axial capillary-pressure gradients are neglected relative to transverse variations. Surface tension $\sigma$ and gas pressure $p_{\mathrm g}$ are taken as constant, and gravity and pressure contributions from intermolecular forces are neglected.

The transverse velocity $v$ and liquid pressure $p$ satisfy
\begin{equation}
\mu v_{zz}=p_y,\qquad v(0)=0,\qquad v_z(h)=0.
\label{eq:si:film_velocity}
\end{equation}
Integration gives the transverse volume flux per unit streamwise length, $Q_y$, and volume conservation as
\begin{equation}
Q_y=\int_0^h v\,\dd z=-\frac{h^3}{3\mu}p_y,\qquad
h_t+\partial_yQ_y=0.
\label{eq:si:film_flux}
\end{equation}
Substituting the capillary pressure based on transverse curvature, $p=p_{\mathrm g}-\sigma h_{yy}$, yields
\begin{equation}
\frac{\partial h}{\partial t}
+\frac{\sigma}{3\mu}\frac{\partial}{\partial y}
\left(h^3\frac{\partial^3h}{\partial y^3}\right)=0.
\label{eq:si:film}
\end{equation}
This conservation equation describes film-thickness evolution driven by transverse capillary flow. The resulting thickness distribution depends on the initial profile and the boundary conditions at the corners.

Let $h_0$ be the initial film-thickness scale and $\ell_\perp$ the characteristic transverse length over which film thickness varies. Scaling Eq.~\eqref{eq:si:film} gives a characteristic capillary-redistribution time,
\[
t_{\mathrm d}\sim\frac{3\mu\ell_\perp^4}{\sigma h_0^3}.
\]
For a bubble translating at constant speed $\Ub$ without changing shape, the time $t$ elapsed since the front interface passed a fixed wall position corresponds to that position's distance $s$ behind the bubble front through $t=s/\Ub$. Here, the front-to-rear passage interval $t_{\mathrm b}=\Lb/\Ub$ is used as a representative time available for film evolution. This approximation uses the full bubble length, including the end regions.

Defining the dimensionless time $\SITheta$ as the ratio of the passage interval to the film-evolution time scale gives
\begin{equation}
\SITheta=\frac{t_{\mathrm b}}{t_{\mathrm d}}
\sim\frac{r}{3\Ca}
\left(\frac{h_0}{\Dh}\right)^3
\left(\frac{\Dh}{\ell_\perp}\right)^4.
\label{eq:si:filmtime}
\end{equation}
Under the same initial and boundary conditions, a larger $\SITheta$ provides more time for film evolution relative to its characteristic time scale. At fixed speed, a longer bubble gives a longer passage interval, whereas a change in speed affects both this interval and the film thickness deposited by the front interface.

\paragraph{Assumptions of the present model and their relation to the empirical exponents.}
Magnini and Matar~\citep{SI-Magnini2020} described the decrease in local minimum film thickness within a developed thin-film region using a power law of distance from the bubble front and compared it with an asymptotic law having a thinning exponent of $1/2$ at sufficiently large dimensionless distances. Motivated by this result, the present model uses scaling laws for the initial film and subsequent thinning and additionally assumes that a thinner film gives a larger effective input. Letting $h_{\min}$ denote the local minimum film thickness and $h_{\mathrm c}$ a representative cell-layer height, we assume
\begin{equation}
\frac{h_0}{\Dh}\propto\Ca^\beta,\qquad
\frac{h_{\min}}{h_0}\propto\SITheta^{-\nu},\qquad
q\propto\left(\frac{h_{\mathrm c}}{h_{\min}}\right)^\zeta.
\label{eq:si:film_hypotheses}
\end{equation}
Here, $\beta$ is the $\Ca$ exponent of the initial film thickness, $\nu>0$ is the temporal thinning exponent, and $\zeta>0$ links inverse film thickness to effective input. The analysis below concerns channels of the same size, with $h_{\mathrm c}/\Dh$ and $\ell_\perp/\Dh$ held constant. Differences in the dimensionless initial film profile and corner boundary conditions are neglected, and all proportionality coefficients are taken as constant. A developed thin-film region was not verified in these experiments; Eq.~\eqref{eq:si:film_hypotheses} is therefore used as a hypothesis for interpreting the empirical exponents.

Equations~\eqref{eq:si:filmtime} and \eqref{eq:si:film_hypotheses} give
\begin{equation}
\frac{h_{\min}}{\Dh}
\propto r^{-\nu}\Ca^{\beta-\nu(3\beta-1)}.
\label{eq:si:hmin_scaling}
\end{equation}
Matching this result to $q=r^a\Ca^c$ yields
\begin{equation}
a=\nu\zeta,\qquad
c=\zeta\{\nu(3\beta-1)-\beta\}.
\label{eq:si:filmexponents}
\end{equation}
For the initial film-thickness scale, we adopt the low-$\Ca$ wall-center film law used in Section~\ref{sec:si:filmthickness}~\citep{SI-Wong1995a,SI-Magnini2022} and set $\beta=2/3$. Wall-center thickness and local minimum thickness are different quantities; linking them through the common thinning law in Eq.~\eqref{eq:si:film_hypotheses} is also an assumption of this model. It follows that
\begin{equation}
\frac{c}{a}=1-\frac{2}{3\nu}.
\label{eq:si:filmratio}
\end{equation}
Thus, $0<\nu<2/3$ gives positive $a$ and negative $c$.

This speed dependence involves both the passage interval and the initial film thickness. At fixed channel size, fluid properties, and characteristic transverse length, setting $\beta=2/3$ gives
\[
t_{\mathrm d}\propto\Ca^{-2},\qquad
t_{\mathrm b}\propto r\Ca^{-1},\qquad
\SITheta\propto r\Ca.
\]
At a fixed bubble length, a lower speed increases the passage interval, but the film-evolution time scale increases even more strongly. Relative thinning therefore cannot be inferred from passage time alone. Meanwhile, Eq.~\eqref{eq:si:hmin_scaling} becomes
\[
\frac{h_{\min}}{\Dh}\propto r^{-\nu}\Ca^{2/3-\nu},
\]
so that lower $\Ca$ gives a smaller minimum film thickness when $0<\nu<2/3$. This reflects competition between a thinner initial film deposited at lower speed and less subsequent relative thinning. Within this scaling model, the positive length dependence and weak negative $\Ca$ dependence can be interpreted through the combined effects of initial film thickness and film development.

Fixing $\nu=1/2$ at the reported asymptotic value gives $c=-a/3=-0.1411$, whose magnitude is approximately 2.62 times that of the estimated value. Matching the estimated $a,c$ instead gives $\nu\simeq0.5915$ and $\zeta\simeq0.7159$. These are values inferred from the observed exponents, not independent measurements or predictions of film evolution or its action on the cell layer. The hypothesis that input depends only on dimensionless passage time, $q\propto(r/\Ca)^a$, would require $c=-a$, which is not satisfied by the estimated exponents. Thus, this hypothesis linking passage time alone to input through a power law does not reproduce the estimated exponents.

\paragraph{Relation to interface shape.}
The qualitative relation between interface deformation and load was discussed in Section~\ref{sec:si:deformation_load}. Here, we identify the conditions needed to relate the dependence of shape on experimental conditions to the empirical input $q$. Let $S$ denote a consistently defined shape-difference measure with dimensions of length. If $S/\Dh=C_Sr^b\Ca^d$ describes its condition dependence and $q\propto(S/\Dh)^\lambda$ is additionally assumed, with $\lambda>0$, then
\begin{equation}
a=\lambda b,\qquad c=\lambda d,\qquad
\frac{d}{b}=\frac{c}{a}\simeq-0.1271
\label{eq:si:shape_input_exponents}
\end{equation}
must hold. Here, $C_S$ is a proportionality coefficient, and $b,d$ describe the condition dependence of shape. Comparing independently determined $b,d$ with this relation could test the hypothesis of an input mediated by shape. These exponents are slopes on logarithmic axes.

Adding the effective inputs from individual passages and approximating the per-bubble input under a fixed condition by a common $q$ leads to the cumulative index $\SIPi_N=Nq$ used in the main text. Mathematically, this additive form does not distinguish the order of conditions, but the experiments involved repeated passages under fixed conditions and did not test the effect of applying different bubble conditions in different orders.

\FloatBarrier

\Needspace{10\baselineskip}
\section{Response functions and parameter uncertainty}
\label{sec:si:uncertainty}
\Needspace{6\baselineskip}
\subsection{Response function for local efficiency and rationale for its selection}
Let $X=\SIPi_N$ denote the cumulative index and $f=\eta/100$ be the detached area fraction. Reattachment and cell inflow into the region of interest are neglected. The increase in detached area fraction per unit input is assumed to be proportional to the remaining attached fraction:
\begin{equation}
\frac{\dd f}{\dd X}=k(X)(1-f),\qquad f(0)=0 .
\label{eq:si:remaining}
\end{equation}
The coefficient $k(X)$ is the response per unit input, normalized by the remaining attached fraction. Assuming a power-law dependence,
\begin{equation}
k(X)=\frac{m}{\SIPi_{\mathrm c}}\left(\frac{X}{\SIPi_{\mathrm c}}\right)^{m-1},
\qquad \SIPi_{\mathrm c}>0,\quad m>0,
\label{eq:si:hazard}
\end{equation}
and integrating gives
\begin{equation}
-\ln[1-f(X)]=(X/\SIPi_{\mathrm c})^m,\qquad
\eta_{\mathrm W}(X)=100\{1-\exp[-(X/\SIPi_{\mathrm c})^m]\}.
\label{eq:si:weibull}
\end{equation}
This Weibull-type function can also be interpreted as a phenomenological approximation of heterogeneity in local effective detachment thresholds. The response here is the detached area as a fraction of the initial adherent-cell area.

The scale $\SIPi_{\mathrm c}$ is the input at which efficiency reaches $100(1-\mathrm{e}^{-1})\simeq63.2\%$. For $m>1$, the response rises gradually at small input, while the response coefficient $k(X)$ increases with $X$. For $X\ll\SIPi_{\mathrm c}$, $f\simeq(X/\SIPi_{\mathrm c})^m$. The function therefore describes a continuous transition from a power-law response at small input toward the upper bound of 100\% efficiency.

The rise in efficiency is described not only by the coefficient $k(X)$ per unit remaining area but also by the response slope relative to the initial area. With $z=X/\SIPi_{\mathrm c}$,
\begin{equation}
\frac{\dd f}{\dd X}=\frac{m}{\SIPi_{\mathrm c}}z^{m-1}\exp(-z^m),
\qquad
X_*=\SIPi_{\mathrm c}\left(\frac{m-1}{m}\right)^{1/m}\quad(m>1).
\label{eq:si:weibullrise}
\end{equation}
Even while $k(X)$ increases, $\dd f/\dd X$ increases only up to $X_*$ and then decreases as the remaining area diminishes. The fitted coefficients give $X_*\simeq21.3$. This is the inflection point of the empirical response function, not a first-detachment threshold or a transition point determined directly from observation. Under fixed conditions, setting $X=Nq$ relates this form to the mean response as a function of bubble passage number. The slope of the continuous function is not an instantaneous detachment rate measured between discrete bubble passages.

The response changes during repeated passages discussed in Section~3.5 of the main text provide a possible basis for this nonlinear rise. However, a Weibull-type fit alone cannot distinguish static heterogeneity in effective thresholds from changes in cell-layer state during repeated passages. The asymptote of 100\% is an assumption based on the upper bound in the definition of efficiency.

For comparison, a Hill-type function with the same lower and upper bounds was used:
\begin{equation}
\eta_{\mathrm H}(X)=100\frac{X^h}{X_{50}^h+X^h},\qquad h>0.
\label{eq:si:hill}
\end{equation}
Here, $X_{50}$ is the input scale for a 50\% response, and $h$ determines the curve shape. The Hill-type function can also be expressed through Eq.~\eqref{eq:si:remaining}, with $k_{\mathrm H}(X)=hX^{h-1}/(X_{50}^h+X^h)$. The two functions share the origin and upper bound but differ in their approach to that bound at high input.

The response scale and shape were estimated separately for the two functions, with the same input exponents $a,c$ and an upper bound of 100\%. For the Weibull-type function, the efficiency MAE was 5.74 percentage points for fitting and 7.65 percentage points for leave-one-condition-out cross-validation. The corresponding values for the Hill-type function were 5.28 and 7.16 percentage points (Fig.~\ref{fig:si:response}). The Hill-type estimates were $X_{50}=21.57$ and $h=3.614$. During cross-validation, the Weibull-based input exponents were re-estimated from the 7 retained conditions and then used for both response functions.

This comparison evaluates differences between response functions while retaining a common input. Although the Hill-type function gave smaller errors, the Weibull-type function was adopted as the primary description on the assumption that the response coefficient per unit remaining adherent area, $k(X)$, follows a simple power law of input.

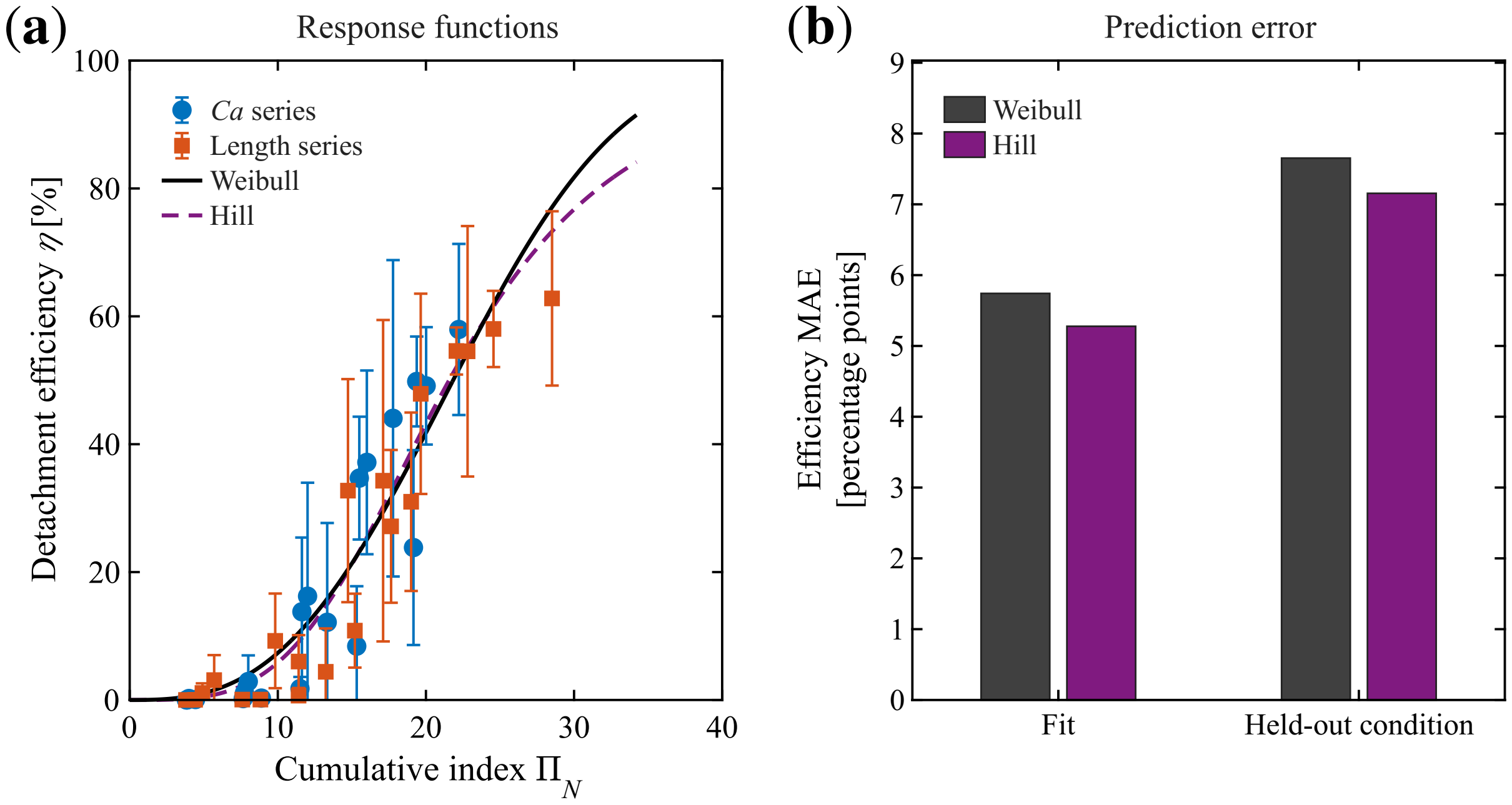
\SIfig{21.pdf}{Comparison of Weibull- and Hill-type functions with a common input. (a) Response curves, condition means, and standard deviations among channels. (b) Efficiency MAE for fitting and leave-one-condition-out cross-validation, in percentage points. Both functions share the input exponents and the upper bound of 100\%; the scale and shape of each function were estimated separately.}{fig:si:response}

\FloatBarrier
\Needspace{6\baselineskip}
\subsection{Description of detachment length using the common input}
The length response in Section~3.6 of the main text follows by assuming a constant logarithmic sensitivity $\dd\ln Y/\dd\ln X=p$ of the positive condition-mean dimensionless main detachment length $Y$ to the common input $X=\SIPi_N$:
\begin{equation}
Y=C_DX^p,\qquad C_D>0.
\label{eq:si:power}
\end{equation}
The input exponents $a,c$ obtained from efficiency were fixed, and $C_D,p$ were estimated for length. The coefficient $C_D$ sets the scale of the length response, and $p$ is its logarithmic sensitivity to the common input. The estimate $p=1.724$ indicates that the length increment per unit input increases with input over the fitted range. These coefficients approximate the mean response over the observed range.

\Needspace{6\baselineskip}
\subsection{Parameter estimation and uncertainty assessment}
\label{sec:si:parameter_estimation}
The Weibull-type parameters were obtained by nonlinear least-squares fitting using 40 efficiency means from 8 conditions. For numerical estimation, the response was written as
\begin{align}
z={}&b_0+b_N\ln(N/5)+b_r\ln(r/2)
+b_{\Ca}\ln[\Ca/(5.0\times10^{-4})],\\
\eta_{\mathrm{pred}}={}&100\{1-\exp[-\exp(z)]\},
\label{eq:si:fitparameterization}
\end{align}
where $\eta_{\mathrm{pred}}$ is the predicted local detachment efficiency expressed as a percentage. The sum of squared efficiency residuals was minimized. The original coefficients were recovered as $m=b_N$, $a=b_r/b_N$, $c=b_{\Ca}/b_N$, and
\[
\SIPi_{\mathrm c}=5\times2^a(5.0\times10^{-4})^c\exp(-b_0/b_N).
\]
The reference values in the logarithmic inputs served only to center the numerical calculation; they did not change the definition of $\SIPi_N$. The case $N=0$ was treated as a zero-response boundary condition and was excluded from the regression because logarithmic inputs were used. Initial parameter values were obtained from a linear approximation of the transformed response. Optimization was started from three sets of initial parameter values, with intercept shifts of 0, $-0.5$, and $+0.5$. The solution with the smallest sum of squared residuals was retained.

With $a,c$ fixed, $\ln Y=\ln C_D+p\ln\SIPi_N$ was then fitted by linear least squares to the 16 length means at $N=5,10$. All 16 means were positive, although individual zero values were included when calculating them. With the common exponents, the length MAE was 1.53 for fitting and 2.37 for cross-validation. In this validation, the held-out condition was excluded from both the estimation of the efficiency input exponents and the estimation of the length parameters. Whereas Section~\ref{sec:si:input_combinations} estimated input exponents separately for efficiency and length, the present analysis applied the efficiency-derived input exponents $a,c$ to the length response without changing them.

Variation in measurements among channels was distinguished from uncertainty in the regression parameters. The standard deviations shown in the figures describe differences in observed values among channels under the same condition. Standard uncertainties of the parameters were estimated using a condition-stratified, delete-one-channel jackknife. Each of the 44 channels was omitted in turn together with its measurements at all passage numbers; condition means and efficiency parameters were re-estimated, and the resulting input exponents were then used to re-estimate the length parameters.

Let $n_j$ be the number of channels under condition $j$, $\SIvec\theta_{(-i,j)}$ the parameter vector obtained after omitting channel $i$ from condition $j$, and $\overline{\SIvec\theta}_{(-\cdot,j)}$ the mean of these deletion estimates for that condition. The covariance matrix was estimated as
\begin{equation}
\SIvec C_\theta=
\sum_{j=1}^{8}\frac{n_j-1}{n_j}
\sum_{i=1}^{n_j}
[\SIvec\theta_{(-i,j)}-\overline{\SIvec\theta}_{(-\cdot,j)}]
[\SIvec\theta_{(-i,j)}-\overline{\SIvec\theta}_{(-\cdot,j)}]^{\mathsf T}.
\label{eq:si:jackknife}
\end{equation}
The square roots of its diagonal entries are reported in Table~\ref{tab:si:parameters} as standard uncertainties arising from channel sampling variability.
\begin{table}[htbp]\centering
\caption{Estimated parameters and standard uncertainties of the common-input model. Uncertainties were obtained using a condition-stratified, delete-one-channel jackknife. Unrounded coefficients were used in numerical calculations.}
\label{tab:si:parameters}
\begin{tabular}{@{}lrr@{}}\toprule
Parameter&Estimate&Standard uncertainty\\\midrule
$a$&0.423&0.126\\
$c$&$-0.0538$&0.0196\\
$\SIPi_{\mathrm c}$&24.86&4.91\\
$m$&2.823&0.165\\
$C_D$&0.0578&0.0308\\
$p$&1.724&0.138\\\bottomrule
\end{tabular}
\end{table}

The leave-one-condition-out estimates ranged from 0.288 to 0.536 for $a$ and from $-0.0727$ to $-0.0352$ for $c$. Unlike the deletion of a single channel, this evaluation indicates sensitivity to the inclusion of a particular input condition. For each fixed pair of $a,c$ values in Fig.~\ref{fig:si:uncertainty}(a), the scale and shape of the efficiency response were re-estimated, and the mean squared error in efficiency was calculated. The contours show the relative increase from the minimum error and identify ranges of exponents with similar fit quality.

\begin{samepage}
Sensitivity to the assumed upper bound was assessed by fixing the efficiency upper bound at 75, 80, 90, and 100\%. The corresponding values of $a$ were 0.501, 0.477, 0.444, and 0.423, and those of $c$ were $-0.0591$, $-0.0580$, $-0.0556$, and $-0.0538$. Both exponents retained their signs across the tested bounds, although their numerical values depended on the selected upper bound.\par
\end{samepage}

The parameter standard uncertainties in the table do not include common image-calibration errors or uncertainty associated with the choice of model form.

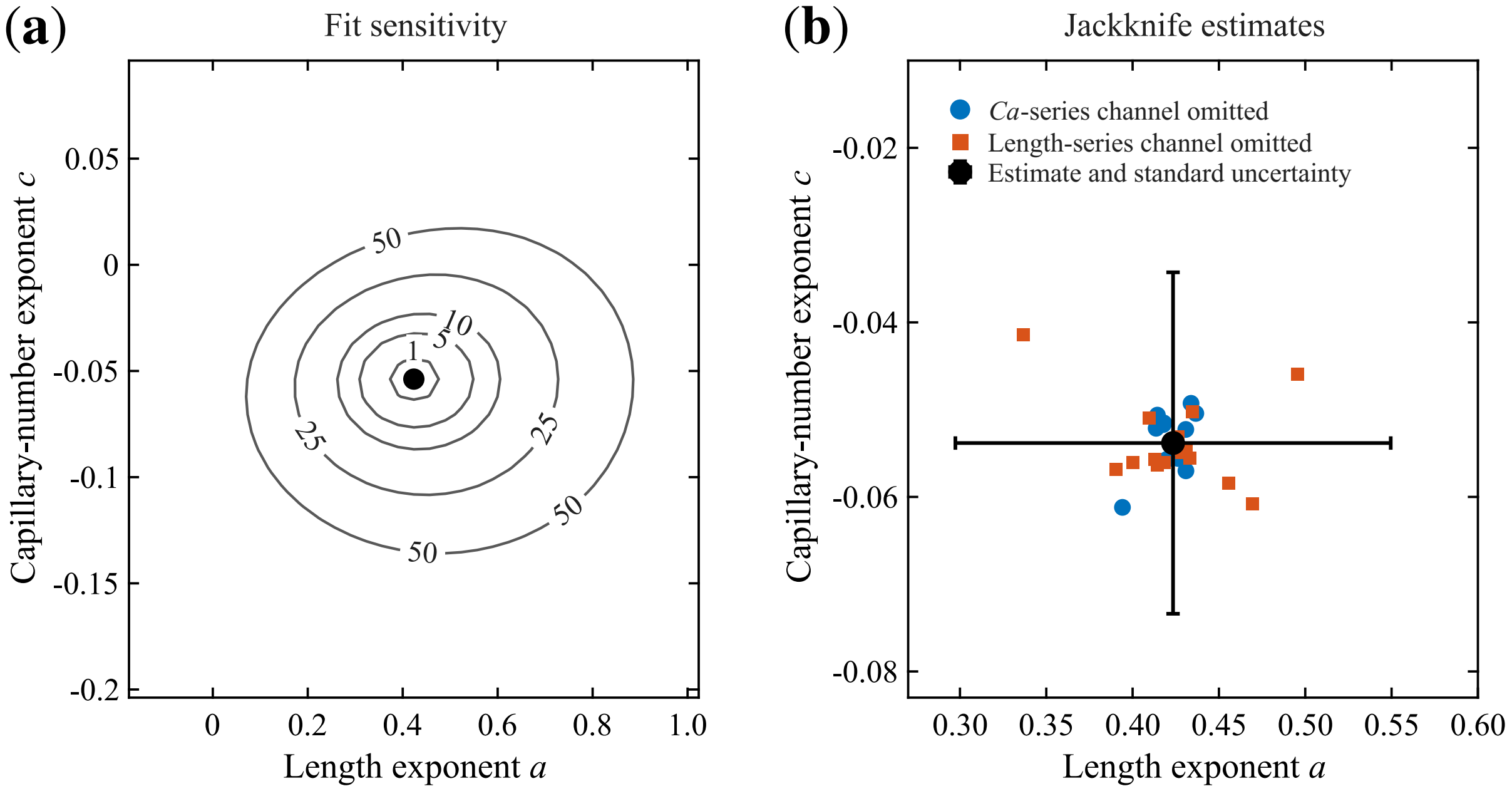
\SIfig{22.pdf}{Uncertainty and sensitivity in the estimated input exponents. (a) Relative increase in the mean squared error in efficiency from its minimum (1, 5, 10, 25, and 50\%), with the efficiency response scale and shape re-estimated for each fixed pair of $a,c$ values. (b) Estimates obtained by omitting one channel at a time, together with the standard uncertainties in Table~\ref{tab:si:parameters}. Contours indicate changes in error; bars indicate standard uncertainties of the parameters.}{fig:si:uncertainty}

\FloatBarrier

\Needspace{10\baselineskip}
\section{Supplementary comparisons across experimental series}
\label{sec:si:applicability}
\Needspace{6\baselineskip}
\subsection[Application of the common-input model to the channel-size series]{Application of the common-input model to the channel-size series}
\begin{figure}[htbp]
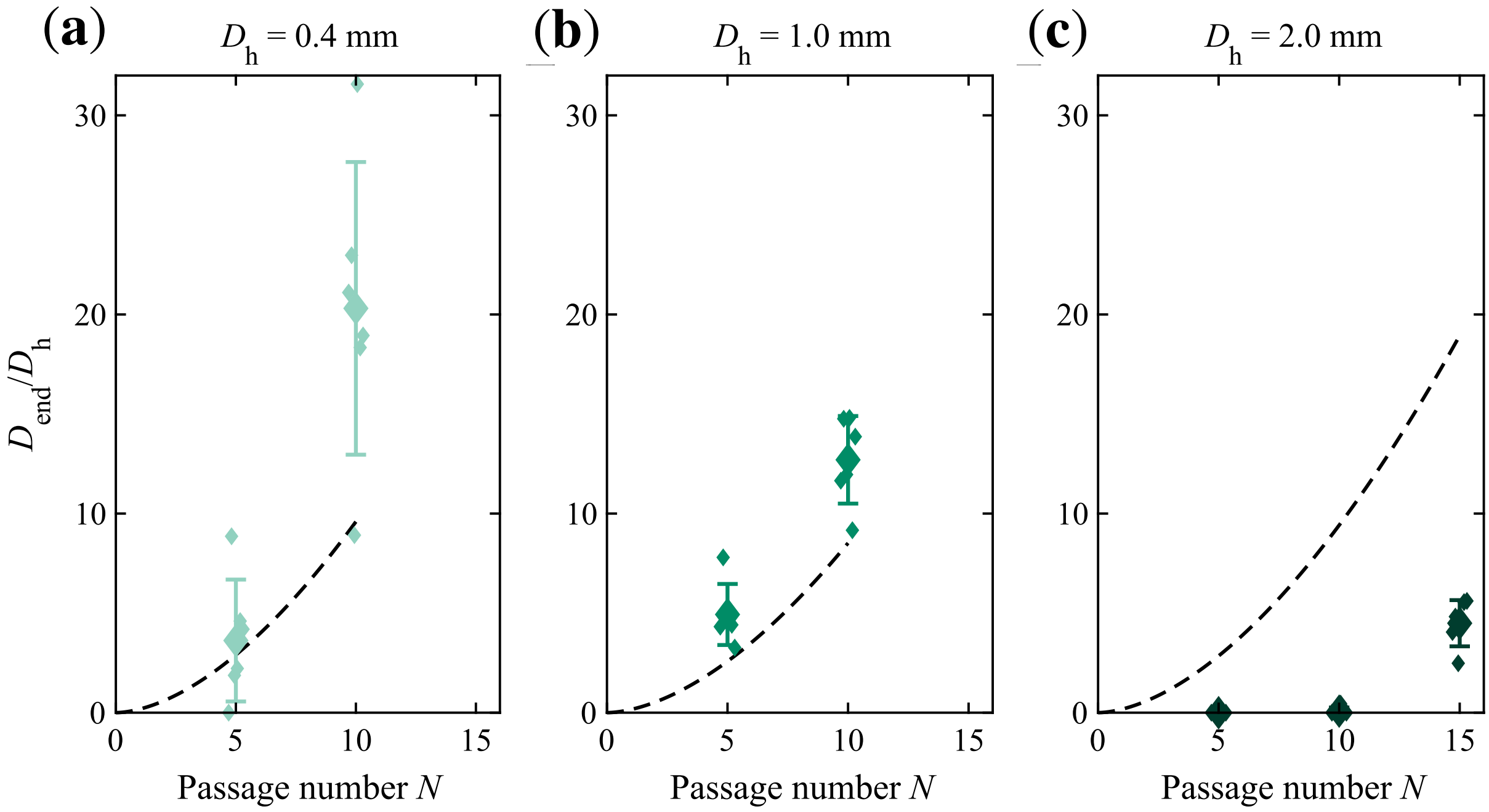
\centering
\SIGraphic[width=\linewidth]{23.pdf}
\caption{Comparison of dimensionless main detachment length with the common-input model in the channel-size series: (a) $\Dh=0.4$~mm, (b) $\Dh=1.0$~mm, and (c) $\Dh=2.0$~mm. Small points represent individual channels. Large symbols and bars show the mean $\pm$ standard deviation ($n=6$ independent channels per condition). Dashed lines show predictions from the common-input model with fixed parameters. All panels use the same vertical-axis range. Zero values are included in the means.}
\label{fig:si:size_transfer}
\end{figure}

The common-input model was applied to the channel-size series with 0.4, 1, and 2~mm channels, without changing the parameters obtained from the bubble-speed and bubble-length series. The representative bubble lengths were 0.8, 1.7, and 3.9~mm, respectively, and the representative $\Ca$ was $1.1\times10^{-3}$. Figure~\ref{fig:si:size_transfer} shows measurements at $N=5,10$ for all channel sizes and the additional measurements at $N=15$ for the 2~mm channels. Linear axes are used to display zero values and the distribution of measurements among channels.

At $N=10$, the mean $\Dend/\Dh$ values for the 0.4, 1, and 2~mm channels were $20.31\pm7.35$, $12.70\pm2.20$, and $0.076\pm0.185$, respectively. The corresponding values from the common model were 9.59, 8.52, and 9.42. Thus, the measured means were above the model predictions for the 0.4 and 1~mm channels and below the prediction for the 2~mm channels. In the 2~mm channels, the main detachment length was zero in all 6 channels at $N=5$ and in 5 of the 6 channels at $N=10$. At $N=15$, a main detachment region was observed in every channel, with a mean $\Dend/\Dh$ of $4.49\pm1.16$.

The $\Ca$ in the channel-size series was above the range used for parameter estimation in the 1~mm channels (maximum $\Ca=8.8\times10^{-4}$). This application therefore involves changes in both channel size and the $\Ca$ range. The zero values and the observations after additional passages indicate that main detachment regions formed at different stages of repeated bubble passage across the channel-size conditions.
\FloatBarrier

\Needspace{6\baselineskip}
\subsection{Comparison of independent experimental groups with similar flow conditions}
\begin{figure}[htbp]
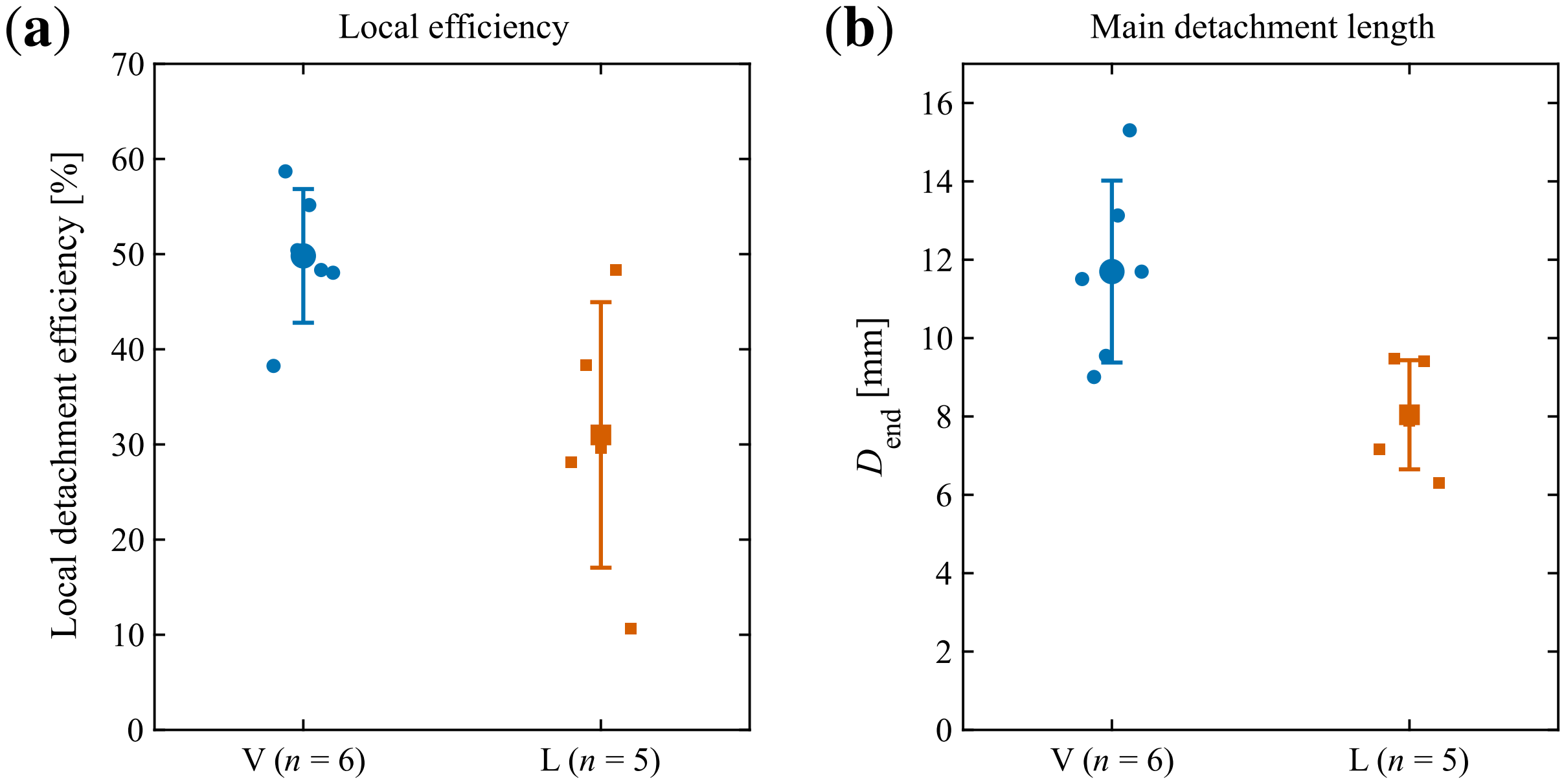
\centering
\SIGraphic[width=\linewidth]{24.pdf}
\caption{Responses at $N=10$ in independent experimental groups with similar representative flow conditions: (a) local detachment efficiency and (b) main detachment length. V and L denote groups from the bubble-speed and bubble-length series, respectively. Small points represent individual channels. Large symbols and bars show the mean $\pm$ standard deviation.}
\label{fig:si:between_series}
\end{figure}

One condition from the bubble-speed series (V) and one from the bubble-length series (L), with similar flow conditions in the same 1.0~mm channel geometry, were compared (Fig.~\ref{fig:si:between_series}). Group V had $\Ca=7.2\times10^{-4}$ and $\Lb=1.9$~mm ($n=6$), whereas group L had $\Ca=6.7\times10^{-4}$ and $\Lb=1.8$~mm ($n=5$). These were independent experimental groups studied on different days.

\begin{samepage}
At $N=10$, efficiency was $49.8\pm7.0\%$ in V and $31.0\pm14.0\%$ in L. The corresponding main detachment lengths were $11.70\pm2.32$ and $8.04\pm1.39$~mm. Differences in cell-layer adhesion may have contributed to the response difference between these independent groups, although adhesion strength was not measured directly.\par
\end{samepage}
\FloatBarrier

\FloatBarrier
\Needspace{10\baselineskip}
\FloatBarrier
\section*{Supplementary video captions}
\phantomsection
\addcontentsline{toc}{section}{Supplementary video captions}
The supplementary videos show representative examples of cell detachment. Displayed times are physical times, with $t=0$ defined as the first recorded frame in which the front gas--liquid interface enters the left boundary of the displayed field of view. Frames before entry have negative times. The acquisition rate was 10,000~frames/s; playback rates differ from the acquisition rate.

\Needspace{10\baselineskip}
\SIvideo{video:si:rear}
\textbf{Bubble passage and detachment in the recording used for Fig.~2(a).}
$\Dh=1.0$~mm, $\Ca=1.1\times10^{-3}$, and $\Lb=1.7$~mm. The video shows the same recording as Fig.~2(a) of the main text, illustrating rear-interface passage and the associated expansion of detached regions.

\Needspace{10\baselineskip}
\SIvideo{video:si:shape}
\textbf{Rear-interface shape and the streamwise distribution of new detachment.}
$\Dh=1.0$~mm, $\Ca=5.6\times10^{-5}$, and $\Lb=1.9$~mm. The seventh bubble in the bubble-speed-series channel used for Fig.~3 of the main text is shown. The current measured contour is emphasized, and 55 measured contours are retained progressively in color, including their observable upper and lower portions. The graph displays new-detachment area per unit length and quadratic residual $Q$ in the 13 spatial bins defined in Section~\ref{sec:si:spatial_contour}. The moving line indicates the corresponding streamwise position.

\Needspace{10\baselineskip}
\SIvideo{video:si:long}
\textbf{Detachment during passage of a long bubble in a 1.0~mm channel.}
$\Dh=1.0$~mm, $\Ca=4.2\times10^{-5}$, and $\Lb=3.3$~mm. The video shows detachment near the rear interface of a long bubble. It complements the shorter-bubble observations by showing changes in the detached region during a longer front-to-rear passage interval.

\Needspace{10\baselineskip}
\SIvideo{video:si:size04}
\textbf{Cell detachment in a 0.4~mm channel.}
$\Dh=0.4$~mm, $\Ca=1.1\times10^{-3}$, and $\Lb=0.8$~mm. The tenth bubble in the channel-size series illustrates changes in the detached region near the passing rear interface.

\Needspace{10\baselineskip}
\SIvideo{video:si:size20}
\textbf{Local detachment and region expansion in a 2.0~mm channel.}
$\Dh=2.0$~mm, $\Ca=1.1\times10^{-3}$, and $\Lb=3.9$~mm. Separately recorded passages of the 12th, 13th, and 15th bubbles in the same channel are shown in sequence to illustrate local detachment and subsequent region expansion.

\Needspace{10\baselineskip}
\SIvideo{video:si:tracking}
\textbf{Cell capture and detachment progression during tracking of a single bubble.}
$\Dh=1.0$~mm, $\Ca=5.6\times10^{-5}$, and $\Lb=1.9$~mm. The camera follows the same bubble downstream, showing that further detachment becomes less pronounced after trapped cells accumulate at the interface.

\FloatBarrier
\Needspace{10\baselineskip}
\section*{Supplementary references}
\phantomsection
\addcontentsline{toc}{section}{Supplementary references}
\renewcommand{\bibsection}{}
\putbib[references_supplement]

\end{bibunit}
\end{document}